\documentclass[%
 reprint,
 amsmath,amssymb,
 aps,
]{revtex4-2}

\usepackage{graphicx}
\usepackage{dcolumn}
\usepackage{bm}
\usepackage{ragged2e}
\usepackage{epsfig,amsmath,amssymb,color,float,setspace}
\definecolor{myblue}{RGB}{57,0,153}
\definecolor{myred}{RGB}{229,43,79}

\newcommand{\myred}{\color{myred}}
\definecolor{mygreen}{RGB}{36, 153, 29}

\usepackage[
    colorlinks=true,
    linkcolor=blue,
    citecolor=blue,
    urlcolor=blue
]{hyperref}

\begin{document}

\preprint{APS/123-QED}

\title{Unveiling the strain-spin dual-glass state in all-d-metal Heusler alloy Ni$_2$MnTi:%
    \newline A SCAN meta-GGA perspective}

\author{Vladimir~V.~Sokolovskiy}
\author{Ksenia~R.~Erager}
\author{Danil~R.~Baigutlin}
\author{Daniil~V.~Novokreshenov}
\author{Vasiliy~D.~Buchelnikov}

\affiliation{Faculty of Physics, Chelyabinsk State University, 454001 Chelyabinsk, Russian Federation}

\author{Olga~N.~Miroshkina}
\affiliation{University of Duisburg-Essen, 47057 Duisburg, Germany}


\begin{abstract}
The ground state of Ni$_2$MnTi remains a subject of debate: while the density functional theory (DFT) within the generalized gradient approximation (GGA) predicts a martensitic transition to a tetragonal L$1_0$ phase, experiments reveal no such transition and instead point to a strain glass state with nanoscale lattice distortions. 
Here we address this discrepancy by systematically comparing the GGA-PBE with the meta-GGA SCAN functional for the cubic L$2_1$ phase and its tetragonally distorted, nanotwinned, and partially disordered derivatives, including ferromagnetic (FM) and several antiferromagnetic (AFM) orderings. 
PBE yields a deep energy minimum for the tetragonal phase, with an energy gain of 80~meV/atom relative to L$2_1$, and predicts a dynamical instability of the L2$_1$ phase. 
In contrast, SCAN remains its stability and produces a remarkably flat energy landscape in which tetragonally distorted, nanotwinned, and cubic configurations compete within only 5--18~meV/atom, while the FM and AFM energy profiles become nearly degenerate over a wide range of $c/a$. 
In addition, a thermodynamic decomposition analysis shows that SCAN highlights the chemical stability of Ni$_2$MnTi against the decomposition processes into binary intermetallics.
By interpolating between two functionals, we establish that the enhanced tetragonal stabilization within GGA-PBE is caused by a more pronounced energetic preference for the redistribution of transition-metal $d$-states upon structural distortion, which SCAN systematically weakens.
Our results suggest that the experimentally observed strain-spin dual-glass state of Ni$_2$MnTi originates from an intrinsically flat energy landscape with competing structural and magnetic orders.
\end{abstract}

\maketitle

\section{\label{sec:level1}Introduction}

Ferromagnetic (FM) $X_2YZ$ Heusler shape memory alloys, particularly the Ni$_2$Mn$Z$ family, have attracted significant attention for their remarkable multifunctional properties, including shape memory, magnetocaloric, and elastocaloric effects~\cite{graf2011simple,planes2009magnetocaloric,manosa2013advanced,qu2019outstanding,yan2022recent,ma2023toughening}. 
These properties make them promising candidates for energy-efficient solid-state cooling technologies. 
The instability driving their functional first-order martensitic transformation is primarily attributed to the covalent hybridization between $d-$ ($X$ or $Y$) and $p$-element ($Z$). 
Unfortunately, this hybridization mechanism is a primary source of the inherent brittleness observed in Heuslers, reducing their mechanical reliability and hindering their practical application in cyclic devices.

Efforts to improve ductility through microstructural engineering, such as the introduction of a second-phase or grain boundary strengthening, have seen only partial success, as they do not fundamentally alter the underlying $p-d$ covalent bonding character. 
This limitation has stimulated the exploration of a new material paradigm:
Heusler compounds consisting of $d$-metals only~\cite{wei2016magnetostructural,dePaula2021all,bachagha2023all,zhang2022magneto,ahn2024ni,fortunato2024high}. 
In all-$d$ systems, a transition metal substitutes the main-group $Z$ element, resulting in a bonding character governed by metallic $d-d$ hybridization.
This atomic replacement not only preserves the giant caloric effects, driven by significant volume and magnetization changes during transformation, but also confers excellent mechanical properties, including high tensile strength and strain, overcoming the brittleness of their conventional counterparts.

Over the past decade, a range of all-$d$-metal Ni–Mn–Ti-based compounds~\cite{wei2015realization,wei2016magnetostructural, dePaula2021all,bachagha2023all,zhang2022magneto,ahn2024ni,fortunato2024high}, including alloying with Co, Fe, Cu, and B~\cite{li2020ferromagnetic,de2020thermal,li2021low,guan2023ultrahigh,guan2025realizing}, have been extensively studied because of extraordinary functional properties. 
However, their fundamental characteristics remain less explored. 
Even for the parent stoichiometric Ni$_2$MnTi compound, a clear understanding of its ground-state properties is still lacking.
According to Wei \textit{et al.}~\cite{wei2015realization} and Yan \textit{et al.}~\cite{yan2019giant}, austenitic Ni$_2$MnTi crystallizes in an antiferromagnetic (AFM) B2-type Heusler phase with a lattice constant of 5.93~\AA. 
In this structure, the Mn and Ti atoms are intermixed between $4a$ and $4b$ Wyckoff sites, whereas the $8c$ sites are occupied by Ni atoms.

However, Ren \textit{et al.}~\cite{ren2025observation} recently reported an strain glass in Ni$_2$MnTi featuring varying degrees of lattice distortion.
The XRD pattern showed the characteristic main reflections of a B2 structure, as well as an additional small peak at $26.5^\circ$ corresponding to the (111) plane. 
They attributed this peak to the numerous strip-like nanodomain structures with relatively high degree of lattice distortion via TEM analysis at various temperatures.
Thus, the ground state structure of the Ni$_2$MnTi alloy turned out to be more complex than pure B2 structure, with the presence of the short-range ordered strain glass clusters. 
The magnetic measurements have confirmed the AFM character of the austenitic phase~\cite{wei2015realization,wei2016magnetostructural,ren2025observation} due to the competing FM and AFM exchange interactions between Mn atoms placed at different sublattices. 
Additionally, no martensitic transformation in the temperature range of 50-1000~K was observed. 
Structural transition between magnetically weak austenite and martensite appears in Mn-rich Ni$_2$Mn$_{1+x}$Ti$_{1-x}$  ($0.2\leq x \leq 1$). 

From the theoretical point of view, the situation looks different. 
Density functional theory (DFT) calculations within the generalized gradient approximation (GGA) identify the FM L2$_1$ structure as the ground state for the austenitic phase, which is lower in energy by $\approx21$~meV/atom than the AFM B2-like structure~\cite{guan2021first,wu2020phase}. 
Moreover, the tetragonal distortion of the cubic L2$_1$ structure leads to a global energy minimum at a $c/a$ ratio of 1.4; the position and depth depend on the volume of the L2$_1$ structure. 
This finding suggests a possible martensitic transformation to the L1$_0$ tetragonal structure driven by $d-d$ hybridization~\cite{guan2021first,wu2020phase,li2022dd,li2024anomalous,li2025martensitic,qin2024volume}. 
In contrast, anti-site disorder in the AFM B2-like structure can suppress this martensitic transformation, while the partially disordered L1$_0$ phase becomes unstable~\cite{guan2021first}. 

Recent works by Li \textit{et al}.~\cite{li2024anomalous,li2025martensitic} indicate that atomic diffusion between Mn and Ti atoms within the same crystal layers can stimulate a transformation to a more stable tetragonal structure. 
This phase has a $c/a\approx~1.41$ (the $1\times1\times2$ supercell) and possesses simple tetragonal (ST) symmetry, also referred to as "\textit{fcc}" phase when $c/a = 1$. This structure will be discussed in detail later.
Our previous studies~\cite{entel2018properties,sokolovskiy2019segregation,sokolovskaya2018first,erager2024features} have shown that this tetragonal structure is less stable than the L2$_1$ phase in Ni$_2$Mn(Ga, In, Sn, Al). 
However, it becomes energetically favorable in Mn-excess compounds. 
In addition, for Ni$_2$MnTi, we observed a large energy difference ($\Delta E\approx100$~meV/atom) between the ground state ST structure and B2-like cubic structure~\cite{erager2025phase}. 
This shows that the explanation of the ground state of the cubic phase of Ni$_2$MnTi appears to be difficult within the GGA. 
A fundamental understanding of this issue remains elusive, often complicated by a complex interplay of structural and magnetic disorder for understanding Heusler alloy's functional behavior.

In the given work, we compare the DFT GGA study of Ni$_2$MnTi with meta-GGA to highlight the role of correlation effects in the prediction of ground state properties, including chemical and dynamical stability. 
The paper is organized as follows. 
Section~\ref{sec:level2} describes the technical details of the \textit{ab initio} calculations. 
In Sec.~\ref{sec:level3}, we present and discuss the results of our calculations, with emphasis on the energetic landscape along the tetragonal transformation path (Sec.~\ref{sec:level3_1}), the magnetic competition and its relationship to the cluster spin-glass behavior (Sec.~\ref{sec:level3_2}), and the microscopic origin of the dual-glass state (Sec.~\ref{sec:level3_3}). 
Sections~\ref{sec:level3_4} and~\ref{sec:level3_5} address the thermodynamic stability, decomposition analysis, and phonon stability of the considered phases, including a discussion of why the PBE functional fails to describe the ground state correctly (Sec.~\ref{sec:level3_6}). 
Concluding remarks are given in Sec.~\ref{sec:level4}.

\begin{figure}[t]
    \centering
    \includegraphics[width=\linewidth]{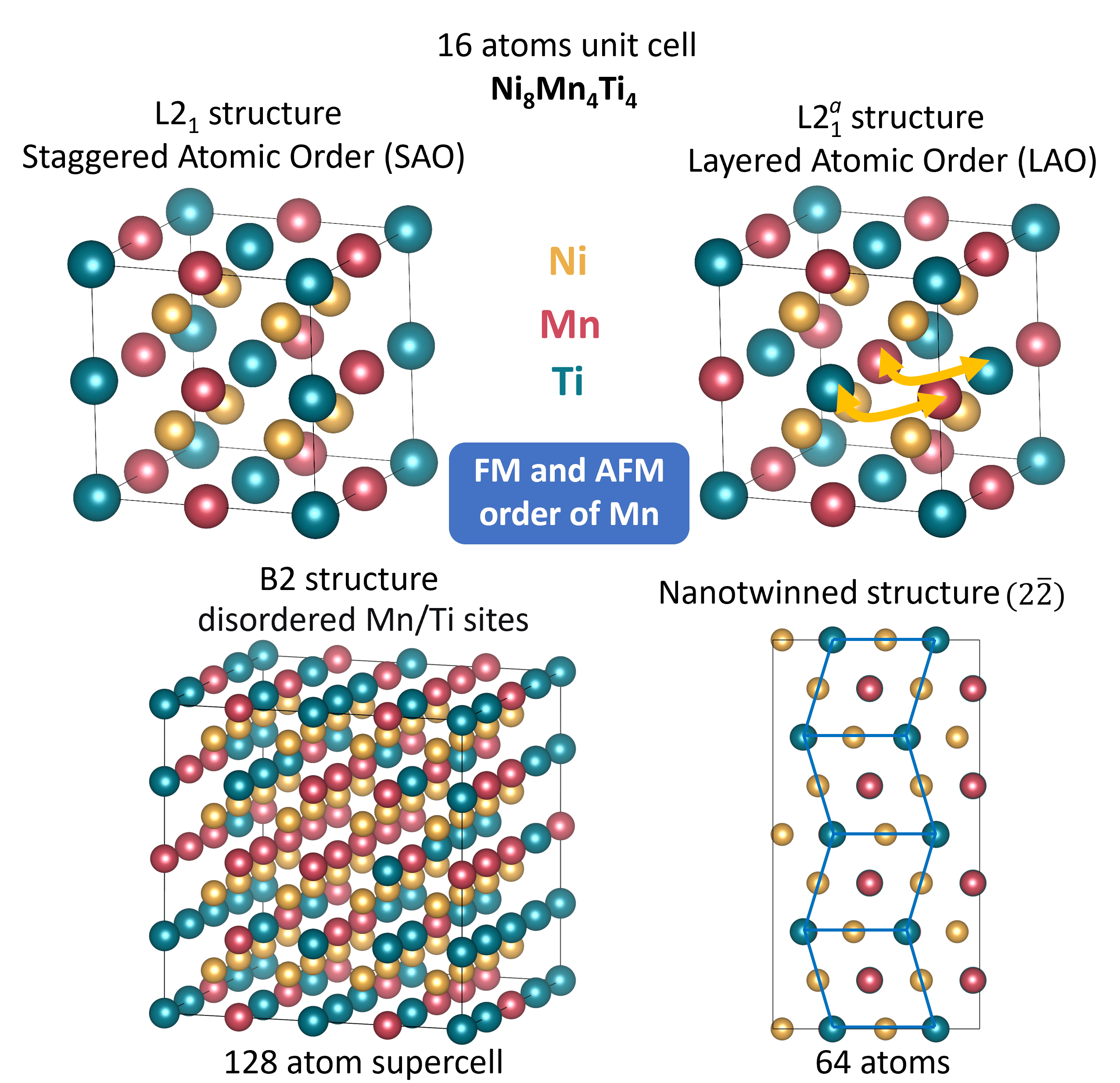}
    \caption{
       (Color online) Crystal structures of Ni$_2$MnTi considered in this work.
        (a) Ordered L$2_1$ structure with staggered atomic order (SAO) of Mn and Ti on the $4b$ and $4c$ Wyckoff sites.
        (b) L$2_1^a$ structure, derived from the parent L$2_1$ structure by swapping of two Mn--Ti pairs (highlighted), with the layered atomic order (LAO).
        (c) Partially disordered B2-type cubic structure generated using the SQS approach, with chemical disorder between the Mn and Ti sublattices.
        (d) Symmetric nanotwinned (2~$\overline{2}$) structure with orthorhombic $4O$ symmetry, consisting of alternating L$1_0$-type tetragonal blocks separated by (101) twin boundaries.
        Ni, Mn, and Ti atoms are shown in orange, red, and blue, respectively.
    }
    \label{fig_lattice}
\end{figure}

\section{\label{sec:level2}Computational details}

First-principles calculations were performed using the projector augmented-wave (PAW) method as implemented in the Vienna \textit{ab initio} simulation package (VASP) \cite{kresse1996a,kresse1996b}. 
The PAW potentials with $3p$ semicore states explicitly included were employed with the following valence electron configurations: Ni ($3p^6 3d^9 4s^1$), Mn ($3p^6 3d^6 4s^1$), and Ti ($3p^6 3d^3 4s^1$).
For the exchange-correlation (XC) functional, both the generalized gradient approximation in the Perdew-Burke-Ernzerhof (PBE) parametrization \cite{perdew1996} and the meta-GGA functionals Strongly Constrained and Appropriately Normed (SCAN) \cite{sun2015} and Regularized-Restored Strongly Constrained and Appropriately Normed ($r^2$SCAN) \cite{furness2020} were employed and systematically compared.

Structural relaxations were performed on a 16-atom cubic supercell corresponding to the L$2_1$ chemical ordering (Ni$_8$Mn$_4$Ti$_4$). 
The Brillouin zone integration was carried out using a $\Gamma$-centered mesh with density per reciprocal atom $\approx$ 21300 for geometrical optimization. 
The plane-wave cutoff energy was set to 550 eV. 
Total energy and ionic force convergence criteria were set to $10^{-6}$ eV and $10^{-3}$ eV/\AA, respectively. 
For each tetragonal deformation $c/a$, the cell volume was fully relaxed while preserving the tetragonal symmetry.

To investigate the influence of atomic ordering on the ground-state properties, four types of crystal structures were considered, as illustrated in Fig.~\ref{fig_lattice}: (i) the ordered L$2_1$ structure with staggered atomic order (SAO) of Mn and Ti on the $4b$ and $4c$ Wyckoff sites; (ii) the L$2_1^a$ structure, derived from the parent L$2_1$ by swapping two Mn--Ti pairs, which results in a layered atomic order (LAO) of Mn and Ti along the [001] direction; (iii) the partially disordered B2-type cubic structure with chemical disorder between the Mn and Ti sublattices; and (iv) nanotwinned modulated structures ($n\overline{m}$).
In each structural configuration, both FM and AFM orderings of Mn magnetic moments were examined. The detailed magnetic configurations are provided in the Supplemental Materials (SM) (see Sec. SI, Figs.~S1 and S2)~\cite{SM}.

For the L$2_1$ structure, three magnetic configurations were considered: FM, AFM1 (alternating $ab$-planes with spin-up and spin-down Mn moments), and AFM2 (alternating spin-up and spin-down Mn moments within the $ab$-plane). 
For the $L2_1^{a}$ structure, both FM and AFM3 configurations were considered. Where the~AFM3 state includes alternating spin-up and spin-down Mn moments along the Mn-atom chains in the [001] direction. 
We considered the AFM3 state because it is 
energetically favorable in the binary Ni--Mn alloy with a 
tetragonal structure ($c/a \approx 1.41$), which can be viewed 
as two \textit{fcc} sublattices stacked along the [001] direction 
(see Sec.~SII and Fig.~S3 in the SM~\cite{SM}).

The B2-type disordered structure was constructed from a $2\times2\times2$ supercell of the 16-atom unit cell, containing 128 atoms. 
To realize random mixing of Mn and Ti on the sublattice (32 Mn and 32 Ti atoms), the special quasirandom structure (SQS) approach \cite{zunger1990} implemented in the ATAT code~\cite{vandeWalle2009ATAT} was employed, with  pair  correlation functions taken into account. 
The AFM state was modeled by aligning Mn moments antiferromagnetically between those occupying the Ti sublattice and those occupying their native Mn sublattice.

Nanotwinned modulated structures were constructed using the geometric principle developed for adaptive martensite in Heusler alloys \cite{siewert2011designing,kundu2017interplay,gruner2018modulations}. 
These structures consist of alternating nanotwins (tetragonal L$1_0$ variants with different orientations of the tetragonal axis) separated by (101)-type twin boundaries. 
The nanotwins are described by supercells $(n\overline{m})$, where $n$ and $\overline{m}$ denote the number of tetragonal blocks (16 atoms each) with different orientations ($n=1,2,3$ and $\overline{m}=1,2,3,4,5$). 
The following symmetric and asymmetric nanotwins were considered: (1~$\overline{1}$) -- 32 atoms, (2~$\overline{1}$) -- 48 atoms, (2~$\overline{2}$) -- 64 atoms, (2~$\overline{3}$) -- 80 atoms, (2~$\overline{4}$) -- 96 atoms, (2~$\overline{5}$) -- 112 atoms, and (3~$\overline{3}$) -- 96 atoms ( see see Sec.~SI and Fig. S2 in the SM~\cite{SM}).
Figure~1(d) shows the (2~$\overline{2}$) structure as a representative example.

To probe the dynamical stability of the cubic L$2_1$ phase, phonon calculations were performed using the finite-displacement method as implemented in the Phonopy code~\cite{togo2015}. 
Two supercell sizes were employed: (i) a $2\times2\times2$ supercell of the 16-atom cubic cell (128 atoms), used for both PBE and SCAN calculations, and (ii) a $4\times4\times4$ supercell of the 4-atom primitive cell (256 atoms), used to cross-check the convergence of the phonon spectrum with respect to supercell size. The k-points density per reciprocal atom was from $\approx$ 7000 to $\approx$ 8000 during the calculation, respectively.
The force constants were calculated from the Hellmann-Feynman forces acting on displaced atoms, using the same convergence criteria as in the structural relaxations.

To evaluate the sensitivity of the phonon spectrum to the finite-displacement magnitude, we systematically varied the atomic displacement amplitude $\delta$ in the range from 0.006 to 0.020~\AA. 
For the 128-atom supercell, the following values were considered: $\delta = 0.006$ and $0.010$~\AA~for PBE, and $\delta = 0.010$, 0.014, 0.015, 0.0154, 0.0156, 0.0157, 0.0158, 0.016, and 0.020~\AA~for SCAN. 
For the 256-atom supercell, the displacements were varied in the range 0.010--0.020~\AA~for PBE and fixed at $\delta = 0.010$~\AA~for SCAN. 
This systematic variation allowed us to determine the critical displacement $\delta_c$ at which the cubic phase becomes dynamically unstable for each functional, as discussed in Sec.~\ref{sec:level3_5}. 

To investigate the dependence of the deformation energy on the XC approximation, a series of mixed PBE-SCAN functionals was constructed using the Libxc library~\cite{lehtola2018recent} interfaced with VASP, which considered in the Sec.~\ref{sec:level3_6}. The exchange and correlation contributions were combined as $E_{xc}^{\lambda}=\lambda(E_x^{\mathrm{PBE}}+E_c^{\mathrm{PBE}})+(1-\lambda)(E_x^{\mathrm{SCAN}}+E_c^{\mathrm{SCAN}})$, where $\lambda=0$ and $\lambda=1$ correspond to pure SCAN and PBE, respectively. The same mixing coefficients were applied to the exchange and correlation components. For each value of $\lambda$, the corresponding XC potential was evaluated from the mixed functional, and the generalized Kohn-Sham equations were solved self-consistently. Thus, the resulting total energies include the electronic relaxation associated with changing the functional, rather than representing a linear interpolation between independently calculated PBE and SCAN energies. The cubic ($c/a=1.0$) and tetragonal ($c/a=1.4$) structures were evaluated at the same fixed volume, with lattice parameters taken from the PBE calculations. 

\section{\label{sec:level3}Results and Discussion}
\subsection{\label{sec:level3_1}Energy landscape: PBE versus SCAN}

We begin by examining the influence of the XC functional on the energy landscape of Ni$_2$MnTi as a function of tetragonal deformation $c/a$ for the cubic L$2_1$ structure with different magnetic orderings.
As noted in the Introduction, determining the ground state of Ni$_2$MnTi is of fundamental interest owing to the possible competition between the cubic L$2_1$ phase and the tetragonal L$1_0$-type phase.
Previous GGA-PBE studies~\cite{guan2021first,wu2020phase,li2022dd,li2024anomalous,li2025martensitic,qin2024volume} indicated an energetically favorable L$1_0$ structure, with strong sensitivity to volume changes, suggesting a martensitic phase transition. 
However, it compression increased the energy difference $\Delta E$ between the  L$2_1$ and L$1_0$ phases, contradicting experimental findings.

\begin{figure}[htb!!!]
    \centering
    \includegraphics[width=0.48\textwidth]{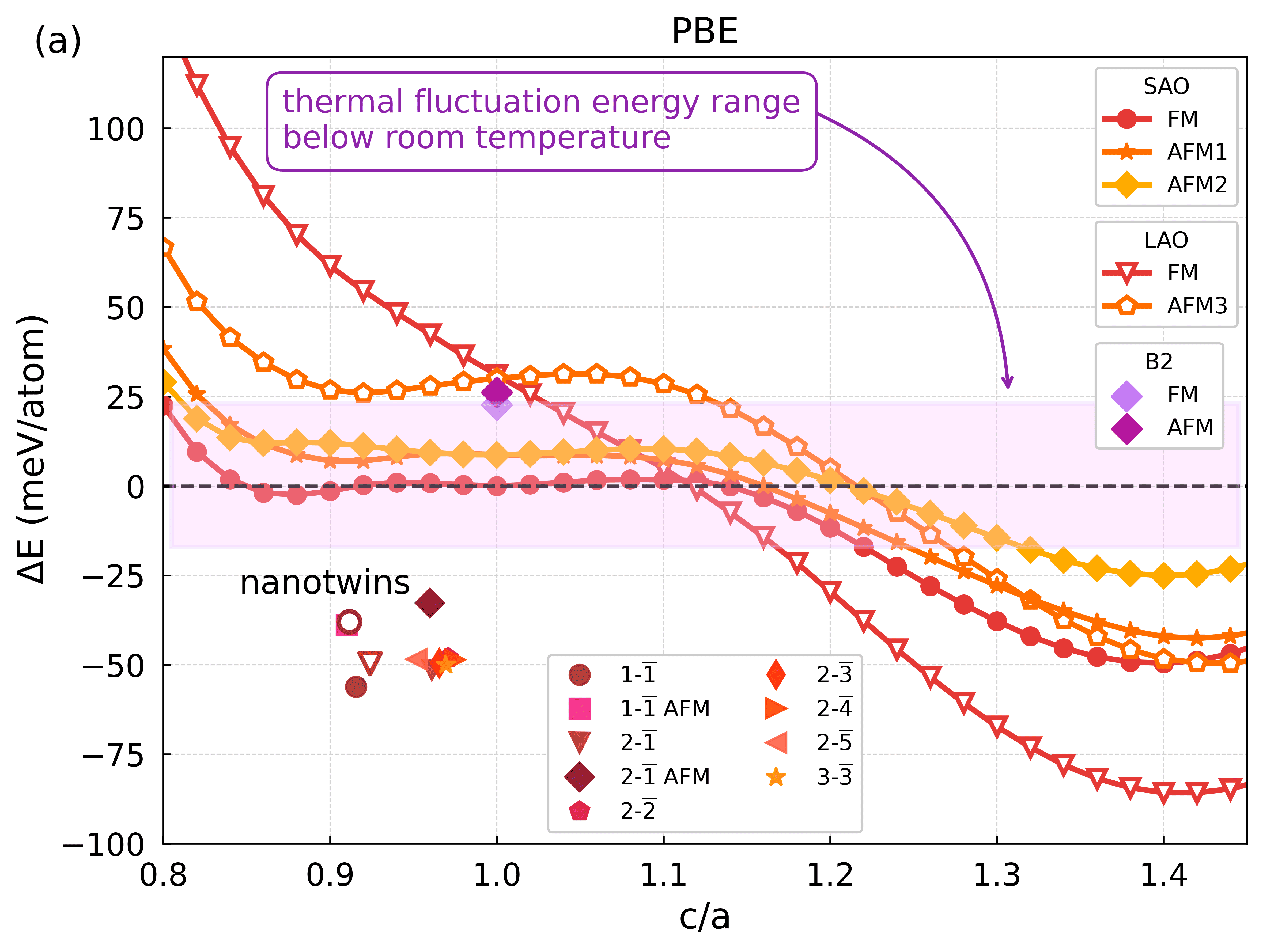}
      \includegraphics[width=0.48\textwidth]{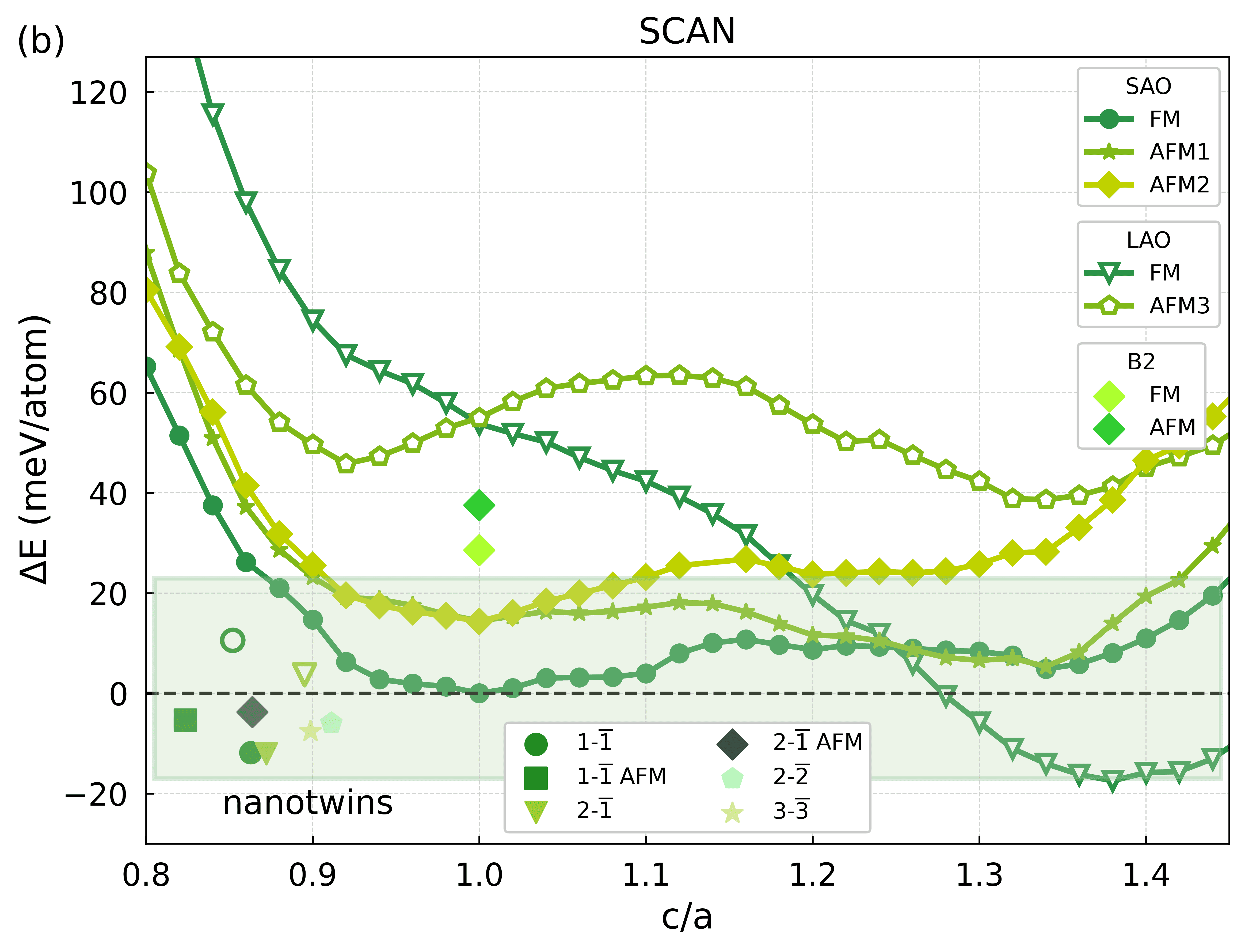}
    \caption{
  (Color online) Energy difference $\Delta E$ versus tetragonal deformation $c/a$ for Ni$_2$MnTi from (a) PBE and (b) SCAN calculations. 
    Results are shown for the L$2_1$ structure with SAO and the L$2_1^a$ structure with LAO, considering ferromagnetic (FM) and antiferromagnetic (AFM1, AFM2, and AFM3) orderings.  Symbols represent nanotwinned $(n\overline{m})$ structures ($n=1,2,3$; $\overline{m}=1,2,3,4,5$) and the B2-SQS disordered structure with FM and AFM orderings. Nanotwins (1$\overline{1}$) and (2$\overline{1}$), marked by open symbols, were generated using the L$1_0^a$ structure as the building block. $\Delta E$ is referenced to the FM L$2_1$ phase.   
    }
    \label{fig_energy}
\end{figure}

Figure~\ref{fig_energy}(a) shows that PBE predicts two energy minima of the $E(c/a)$ profile at $c/a < 1$ and $c/a > 1$, characteristic of martensitic systems.
The FM phase is the ground state for both the L$2_1$ and L$1_0$ ($c/a\approx1.41$) structures. 
The energy difference between them is about 50 meV/atom, which agrees with previously reported values of 52 meV/atom~\cite{wu2020phase}, 37.5 meV/atom~\cite{li2022dd}, and 20~--~42 meV/atom~\cite{li2024anomalous,li2025martensitic}. 
The variation in $\Delta E$ arises from the use of different DFT schemes, namely VASP and EMTO-CPA.
However, all results contradict the experimental finding that Ni$_2$MnTi does not exhibit a martensitic transition \cite{wei2015realization,ren2025observation}.

In the case of FM L$2_1^a$ structure, tetragonal expansion yields a global energy minimum at $c/a \approx 1.41$ (L$1_0^a$ phase), similar to AFM NiMn~\cite{entel2018properties,sokolovskiy2019segregation,erager2025phase}.
The~energy difference between the FM L$2_1$ and L$1_0^a$  is about 80~meV/atom,
which suggests a martensitic transition at a relatively high temperature: 
a rough estimate from $\Delta E \approx k_B T_m$ gives $T_m \approx 930$ K, in stark contrast to the experimental absence of a martensitic phase.

A similar study within the EMTO-PBE method was performed by Li \textit{et al}.~\cite{li2024anomalous}, where the L$1_0^a$ structure was described as a $1\times1\times2$ supercell of two ST structures ($P4/mmm$, No. 123, $c/a_{\mathrm{tetr}} \approx 1.41$), equivalently a $1\times1\times2$ supercell of two \textit{fcc}-like sublattices ($c/a_{\mathrm{fcc}} \approx 1$). 
The ST structure was also found to be significantly more stable than L$2_1$ by about 68 meV/atom. 
Notably, in the classical Ni$_2$MnGa alloy, which exhibits a martensitic transition, the L$1_0^a$ structure is energetically unfavorable by 44 meV/atom 
and 11~--~45 meV/atom, as shown in our previous studies \cite{sokolovskaya2018first,sokolovskiy2019segregation} and recent research by Li \textit{et al.}~\cite{li2024anomalous}, correspondingly. On the other side,  we have previously shown \cite{sokolovskiy2019segregation,sokolovskaya2018first,erager2024features} that in Mn-rich Ni$_2$Mn$_{1+x}Z_{1-x}$ ($Z=$Ga,~Sn,~In,~Al) and NiMn, deviation from stoichiometry leads to a favorable L$1_0^a$ phase compared to the~L$1_0$.

On one hand, the energetic favorability of the near-cubic L$1_0^a$ structure ($c/a_{\mathrm{tetr}}\approx 1.41$, $c/a_{\mathrm{fcc}} \approx 1$) in Ni$_2$MnTi is consistent with the absence of a martensitic phase. 
However, the simplicity of this structure contrasts with the experimental observation of a complex phase state. 
Ren \textit{et al.}~\cite{ren2025observation} recently reported a strain glass state (SGS) featuring nanodomains with local lattice distortions, which directly confirms the coexistence of strain glass and spin glass.

To gain deeper insights into the SGS and its relationship with crystallographic ordering, we performed a theoretical analysis of potential nanotwinned configurations.
Note, (1\(\overline{1}\)) and (2\(\overline{1}\)) configurations with AFM order were generated using the \(L1_{0}^{a}\) as a building block.
For~all twinning structures, the total energies were calculated relative to the ordered \(L2_{1}\) using the PBE functional. 
One~can see from Fig.~\ref{fig_energy}(a),  that all considered nanotwins have similar energies, which are, on average, 50~meV/atom lower than the L$2_1$ structure and comparable in energy with FM L$1_0$ structure.

Additionally, Fig.~\ref{fig_energy}(a) includes energies for the partially disordered B2 structure with FM and AFM orderings, which is experimentally observed at room temperature. 
For~both types of magnetic alignment, energies are about 25~meV/atom higher than that of the L$2_1$ structure. 
However, this energy difference is close to the thermal energy at room temperature ($\sim$25.8 meV/atom), explaining the experimental observation of the B2  under ambient conditions. 
A similar result was reported by Guan \textit{et al.}~\cite{guan2021first} for the pseudo-B2 structure, introduced by swapping between one or two Mn-Ti pairs in a 16-atom cell.

All the evidence mentioned above, namely, the preference for the L$1_0$ and L$1_0^a$ phases and for nanotwinned configurations with respect to the cubic L$2_1$ phase, all of which imply a martensitic transition, indicates that the semilocal PBE functional fails to describe the subtle balance between competing phases that underlies the complex ground state of Ni$_2$MnTi observed experimentally.
To resolve this issue, we now turn to the meta-GGA SCAN functional, which is known to provide a more accurate description of correlation effects in weakly bonded and frustrated systems.

Accounting additional correlation effects/terms in the XC energies within the meta-GGA SCAN functional changes qualitatively the energy landscape (Fig.~\ref{fig_energy}(b)).
In~contrast to PBE, there is no deep minimum at $c/a \approx 1.4$.
Instead, there exists a multitude of nearly degenerate, competing states with $c/a \neq 1$ with both FM and AFM orderings, all of which are energetically close to the FM L$2_1$ structure, with typical $\Delta E$ values of only 5~--~10~meV/atom. 
For instance, in the case of FM solution, $\Delta E$ takes a minimal value of $\sim 3$~meV/atom within the range of $1 < c/a < 1.1$, whereas it emerges onto a plateau at approximately 10~meV/atom for $1.14 < c/a < 1.35$.
In contrast, tetragonal distortion of the FM L$2_1^a$ lattice results in the appearance of an energy minimum corresponding to the $L1_{0}^{a}$ phase ($c/a \approx 1.41$), which is qualitatively similar to the PBE case.
However, the associated energy barrier is significantly reduced by a factor of four, to $\Delta E \approx 18$~meV/atom.
Additionally, the AFM3 alignment within this configuration yields the largest $\Delta E$ relative to the FM solution, highlighting its thermodynamic unfavorability.

The results obtained with the $r^2$SCAN functional are qualitatively similar to those of SCAN and are therefore presented in the SM~\cite{SM} (see Sec. SIII, Fig.~S4). 
The $r^2$SCAN functional predicts an even smaller energy barrier for the L$2_1^a$ structure ($\Delta E \approx 5$~meV/atom) and smoother energy profiles, as it reduces the numerical sensitivity of the original SCAN to the integration grid density~\cite{furness2020}.
A detailed comparison between SCAN and $r^2$SCAN is provided in the SM~\cite{SM} Sec.~SIII.

Consider next the SCAN results for the nanotwinned structures (1$\overline{1}$), (2$\overline{1}$), (2$\overline{2}$), and (3$\overline{3}$) with FM and AFM orderings, which are also given in Fig.~\ref{fig_energy}(b). 
In contrast to PBE, all nanotwins are significantly closer in energy to the reference FM L$2_1$ state, owing to the reduced energy barrier. 
SCAN predicts that all considered FM twin structures are energetically favorable, with $\Delta E$ relative to L$2_1$ ranging from $-18$ to $-3$ meV/atom.
For $r^2$SCAN, all twins exhibit a minimal energy barrier ($\leq 5$ meV/atom) (see the SM~\cite{SM}, Sec. SIII, Fig.~S4). 
Notably, the energies of the twin structures are very close to that of the L$1_0^a$ structure, indicating clear competition between different structural motifs: nanotwins, L$2_1$, and L$1_0^a$.

\subsection{\label{sec:level3_2}Magnetic competition as the origin of cluster spin-glass behavior}

\begin{figure}[b!]
    \centering
    \includegraphics[width=0.47\textwidth]{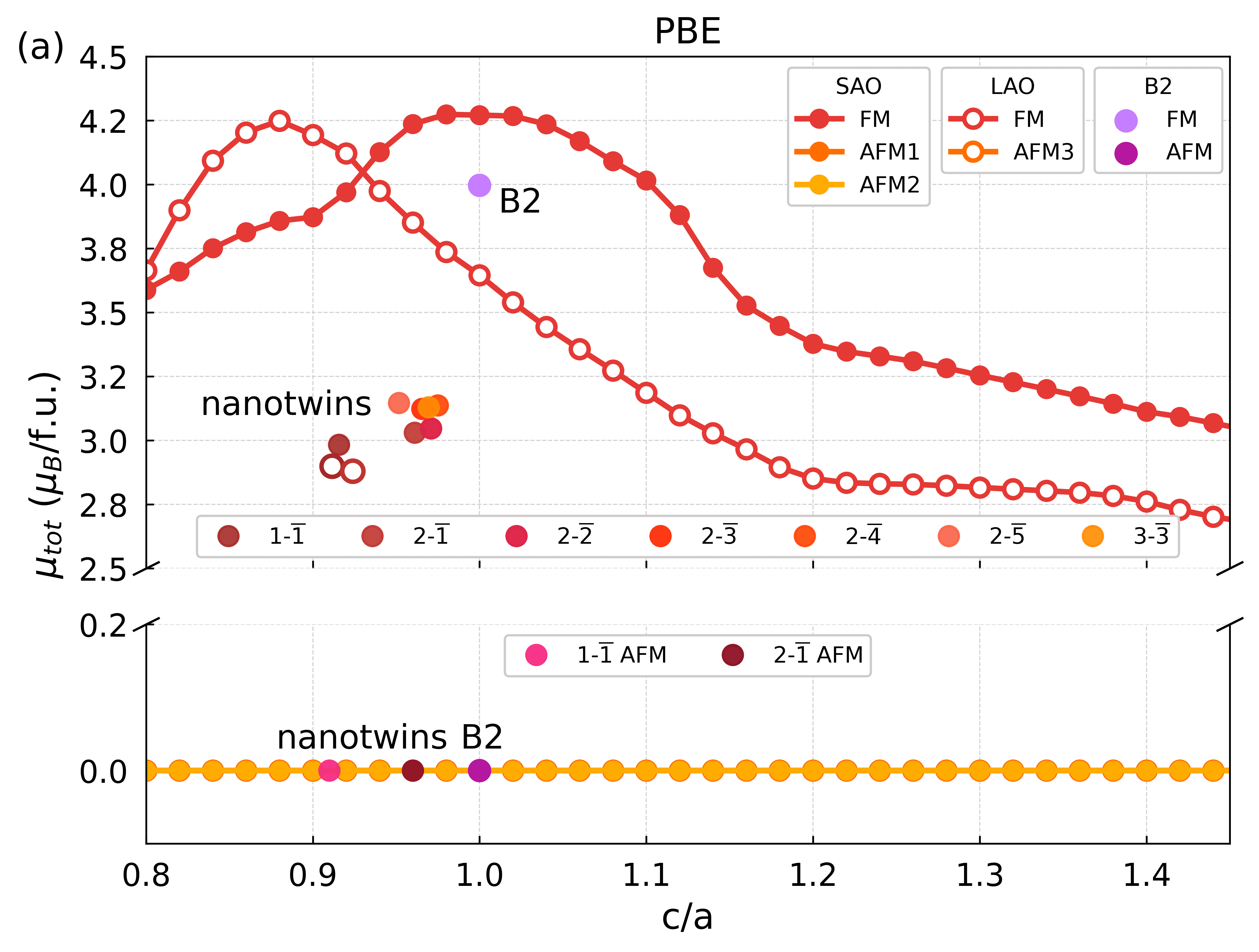}
    \includegraphics[width=0.47\textwidth]{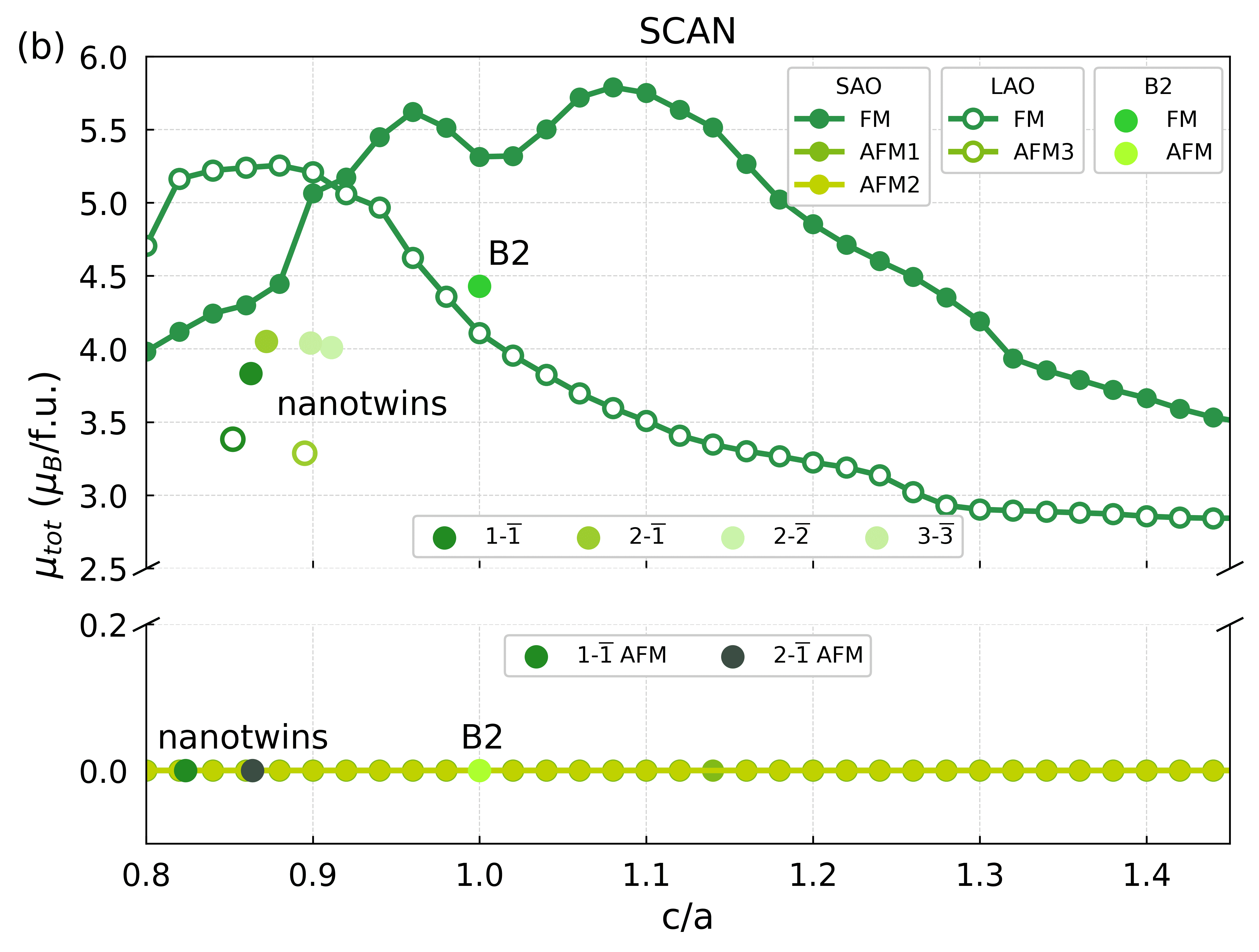}
    \caption{
      (Color online) Total magnetic moment $\mu_{\mathrm{tot}}$ as a function of tetragonal deformation $c/a$ of the cubic L$2_1$ and $L2_1^{a}$ structures calculated with (a) PBE and (b) SCAN functionals. 
        Symbols denote nanotwinned structures $(n\overline{m})$ and the partially disordered B2-type structure. 
        Results are shown for FM and different AFM orderings.
        }
    \label{fig_moments}
\end{figure}

We now examine the evolution of the total magnetic moment $\mu_{\mathrm{tot}}$ as a function of tetragonal distortion $c/a$. 
Figures~\ref{fig_moments}(a) and (b) presents the results obtained with PBE, and SCAN, correspondingly.
For all antiferromagnetic configurations (AFM1, AFM2, and AFM3), $\mu_{\mathrm{tot}}$ remains strictly zero across the entire deformation range, confirming the stability of the AFM order. 
In~contrast, the FM L$2_1$ and $L2_1^{a}$ structures exhibit a pronounced sensitivity of their total magnetization  to lattice distortion.
Both GGA and meta-GGA yield qualitatively similar behavior of $\mu_{\mathrm{tot}}$ for both structures, with the notable difference that SCAN overestimates $\mu_{\mathrm{tot}}$ by approximately 1~--~1.5 $\mu_{\mathrm{B}}$ compared to PBE. 
This is a characteristic feature of SCAN functional, attributed to the larger exchange splitting between the spin-up and spin-down channels, as previously reported in the literature \cite{sun2015,buchelnikov2019correlation,furness2020, baigutlin2020electronic, buchelnikov2021prediction, sokolovskiy2023meta}.

The L$1_0^a$-LAO structure exhibits the largest value of $\mu_{\mathrm{tot}}$ under compressive strain ($c/a \approx 0.9$), whereas tetragonal elongation reduces $\mu_{\mathrm{tot}}$ by about 1 and 2~$\mu_{\mathrm{B}}$ for PBE and SCAN, correspondingly. 
For the perfectly ordered L$2_1$ structure, the $\mu_{\mathrm{tot}}(c/a)$ behavior follows a bell-shaped profile with a broad maximum. 
The magnetic moment begins to increase in the vicinity of $c/a = 0.9$, followed by a plateau region. 
The maximum values are reached near the cubic and weakly distorted phases in the range $c/a \in [1.0; 1.1]$. 
Upon further tetragonal elongation ($c/a > 1.1$), $\mu_{\mathrm{tot}}$ decreases monotonically up to $c/a \approx 1.3$. 
The PBE scheme yields a smooth bell-shaped profile, although it is narrower compared to that of SCAN. 
In the latter case, there is a greater sensitivity of $\mu_{\mathrm{tot}}$ to small lattice distortions, as reflected in the presence of multiple inflections leading to a somewhat roughened bell-shaped profile. 
On the other hand, both functionals consistently indicate that the formation of nanotwins reduces $\mu_{\mathrm{tot}}$  by $\approx 1~\mu_{\mathrm {B}}$ compared to the FM L$2_1$ structure.

Importantly, the $\mu_{\mathrm{tot}}(c/a)$ behavior correlates strongly with the relative volume change $\Delta V/V_A$, where $V_A$ is the volume of the cubic austenitic structure and $\Delta V = V_{c/a \neq 1} - V_A$. 
The corresponding $\Delta V/V_A(c/a)$ curves are provided in the SM~\cite{SM} (see Sec.~SIV, Fig.~S6). 
Here, we highlight  the characteristic features of the $\Delta V/V_A(c/a)$ profiles for each functional. 
For the FM order, SCAN yields a non-monotonic, bell-shaped curve characterized by a broad maximum. 
Starting from $\approx -2\%$ at $c/a = 0.8$, $\Delta V/V_A$ increases to a peak of about $0.6\%$ in the $c/a = 1.05$--$1.15$ range, before decreasing asymmetrically to $-4.5\%$ at $c/a = 1.4$. 
In both cases, the largest values of $\mu_{\mathrm{tot}}$ are observed for slightly tetragonally distorted structures ($1 < c/a < 1.14$), whose volumes exceed that of the L$2_1$ structure. 
In contrast, PBE demonstrates a smooth bell-shaped $\Delta V/V_A(c/a)$ profile, where $V_A$ is maximal, which is consistent with the $\mu_{\mathrm{tot}}(c/a)$ behavior shown in Fig.~\ref{fig_moments}(a). 
For the AFM alignment (AFM1, AFM2, and AFM3), the $\Delta V/V_A(c/a)$ curves demonstrate a tendency similar to the FM order, but feature a smaller $\Delta V/V_A$ near the cubic phase and a larger $\Delta V/V_A$ for tetragonally distorted structures. 

The results obtained with the $r^2$SCAN functional are qualitatively similar to those of SCAN and are therefore presented in the SM~\cite{SM} (see Sec.~SIII, Fig.~S5). 
In brief, $r^2$SCAN overestimates $\mu_{\mathrm{tot}}$ by approximately the same amount as SCAN (1~--~1.5 $\mu_{\mathrm{B}}$ relative to PBE) and yields a similar bell-shaped $\mu_{\mathrm{tot}}(c/a)$ profile. 
The $\Delta V/V_A(c/a)$ curves obtained with $r^2$SCAN are smoother than those of SCAN, which is a consequence of the improved numerical stability of the regularized functional~\cite{furness2020}. 

As noted in the previous section, SCAN yields nearly degenerate energies for tetragonally distorted structures with FM and AFM1 alignments in the range $1.14 < c/a < 1.35$ (see Fig.~\ref{fig_energy}(b)).
From Fig.~\ref{fig_moments}(b), in this deformation range, $\mu_{\mathrm{tot}}$ decreases from 5 to 4 $\mu_{\mathrm{B}}$, which is associated with a volume reduction $\Delta V/V_A$ of about $3\%$. 
Simultaneously, the AFM1 ordering with zero net moment is realized. 
However, the slope of $\Delta V/V_A(c/a)$ in this range is smaller, indicating a clear competition between FM and AFM interactions over a wide range of tetragonal distortions. 
The exchange interaction energy becomes comparable to the deformation energy, and the system cannot uniquely choose a single magnetic ordering. 
This magnetic frustration is the microscopic origin of the cluster SGS phase observed experimentally at low temperatures \cite{ren2025observation}.

\subsection{\label{sec:level3_3}Connection to experiment: microscopic origin of the dual-glass state}

We now compare our SCAN and $r^2$SCAN results for the energy profiles and magnetic moments of cubic Ni$_2$MnTi with the recent experimental findings of Ren \textit{et al.} \cite{ren2025observation}.
Unlike the PBE scheme, which predicts a deep thermodynamic well corresponding to a single global minimum for the L$1_0^a$-LAO phase, both SCAN and $r^2$SCAN reveal a remarkably complex energy landscape.
There is no single global minimum corresponding to either the L$2_1$ or L$1_0$ phase.
Instead, a multitude of nearly degenerate states, corresponding to the tetragonally distorted structures with $\Delta E$ of only 5~--~10 meV/atom relative to the L$2_1$ phase, emerges (see Fig.~\ref{fig_energy}(b) and Fig.~S4~\cite{SM}).
This almost flat energy profile provides a natural explanation for the experimental observation that Ni$_2$MnTi does not undergo a classical martensitic transition to bulk tetragonal martensite, as would be predicted by the PBE approach.
Rather, nanoscale domains with varying degrees of lattice distortion are already present at room temperature \cite{ren2025observation}. 
The system thus prefers a frustrated state with nanodomains over a single uniformly distorted tetragonal phase.

The near-degeneracy of the FM and AFM1 energy profiles in the range $c/a = 1.15$~--~$1.35$, as shown in Fig.~\ref{fig_energy}(b), clearly indicates magnetic frustration, as the exchange and deformation contributions to the total energy become comparable. 
Consequently, the system is unable to uniquely select a single magnetic ordering upon lattice deformation. 
According to Ref.~\cite{ren2025observation}, the SGS phase was observed at low temperatures ($\sim$10 K), with a characteristic relaxation time $\tau^* = 5.45 \times 10^{-6}$~s, indicative of cluster rather than atomic spin-glass behavior. 
This~is a direct consequence of the magnetic competition revealed by our meta-GGA calculations. 
Importantly, this competition exists not only at 0~K but over a wide range of deformations, providing the prerequisite for freezing of random magnetic moments at the interfaces of nanodomains.

The introduction of anti-site defects, modeled via the swapping of two Mn~$\leftrightarrow$~Ti pairs in the cubic L$2_1^a$ structure, stabilizes an energetically favorable FM tetragonal L$1_0^a$ phase with $c/a \approx 1.35$ using both the GGA and meta-GGA schemes.
Important to note that this is not merely ``a few anti-sites'', but a specific permutation that creates L1$_0^a$.
However, SCAN and $r^2$SCAN yield significantly smaller $\Delta E$ between
L$2_1$ and L$1_0^a$ phases ($\approx 18$ and 5 meV/atom, respectively) compared to PBE ($\approx 80$ meV/atom).
This indicates that the local atomic environment is critically important: in regions where the B2 order is violated (i.e., where Mn~$\leftrightarrow$~Ti anti-site defects are not perfectly random but exhibit correlations), local tetragonal distortions can emerge with small energy barriers relative to the L$2_1$ structure. 
However, these distortions do not propagate throughout the entire crystal because the energy gain is too small. 
Thus, the competition between random mixing of Mn and Ti pairs (B2-type ordering) and direct Mn~$\leftrightarrow$~Ti swaps (layered L$1_0^a$ structure) could be a reason of the microscopic mechanism of nanodomain formation observed experimentally in Ni$_2$MnTi (see HR-TEM images in Ref.~\cite{ren2025observation}, where dark and bright regions correspond to more and less distorted nanodomains, respectively).

Furthermore, SCAN and $r^2$SCAN predict that nanotwinned structures are energetically favorable, with a small energy gain of 5~--~10 meV/atom compared to the ideal L$2_1$ structure (see Fig.~\ref{fig_energy}(b) and Fig.~S4~\cite{SM}). 
This provides direct DFT evidence for the SGS existence experimentally observed in Ni$_2$MnTi~\cite{ren2025observation}. The system lowers its energy not through homogeneous deformation (martensite formation) but through the formation of nanoperiodic deformation structures - a classical mechanism for stabilizing glassy states. 
The HR-TEM observations reported by Ren \textit{et al.}~\cite{ren2025observation} revealed characteristic banding patterns and superlattice reflections at approximately 1/4 positions, which likely correspond to modulated structures closely resembling the 
$(n\overline{m})$ nanotwins considered in this work.

In summary, the SCAN and $r^2$SCAN calculations precisely predict the complexity of the Ni$_2$MnTi ground state experimentally observed by Ren \textit{et al.} \cite{ren2025observation}. 
Our results confirm that Ni$_2$MnTi lies near a critical point where structural order, magnetic order, and disorder directly compete.

\subsection{\label{sec:level3_4}Thermodynamic stability and decomposition analysis}

To further understand the phase stability of Ni$_2$MnTi, we performed a comprehensive thermodynamic analysis based on formation energies and decomposition energies. 
For this purpose, 16 stable compounds in the Ni--Mn--Ti ternary system (including binary and ternary intermetallics) were identified from the Materials Project database~\cite{jain2013commentary}. 
Their formation energies were calculated using both PBE and SCAN functionals. 
The corresponding ternary formation energy diagrams are presented in the SM~\cite{SM} (see Sec. SV, Fig.~S7).

\paragraph{Formation energy, $E_{\mathrm{f}}$.}
The formation energies of the pure elements (Ti, Ni, Mn) were set to zero. 
Among the intermetallic phases, the most negative $E_{\mathrm{f}}$, and hence the highest thermodynamic stability, is exhibited by TiNi$_3$, with $E_{\mathrm{f}} = -0.482$ eV/atom (PBE) and $-0.493$ eV/atom (SCAN). 
Slightly less stable is the NiTi phase ($E_{\mathrm{f}} = -0.400$ eV/atom in PBE and $-0.469$ eV/atom in SCAN), which is well known for its shape-memory properties.
Ternary compounds such as Ti$_2$MnNi and Ti$_5$Mn$_4$Ni also exhibit negative $E_{\mathrm{f}}$; however, their values are significantly higher (less negative) compared to the binary NiTi phases, indicating reduced stability.

Notably, the compound Mn$_{28}$Ni exhibits positive formation energies: 0.002 eV/atom (PBE) and 0.244 eV/atom (SCAN), unambiguously indicating its instability with respect to a mixture of pure components at $T=0$ K. 
Similarly, the TiMn$_{28}$ phase shows a positive formation energy within SCAN (0.217 eV/atom), while PBE predicts a small negative value ($-0.06$ eV/atom). 
Consequently, both Mn$_{28}$Ni and TiMn$_{28}$ are excluded from further consideration in the stability analysis of Ni$_2$MnTi.

\paragraph{Decomposition energy, $E_{\mathrm{dec}}$.}
To assess the thermodynamic stability of Ni$_2$MnTi against decomposition (segregation) into the stable compounds of the Ni--Mn--Ti system, a comprehensive set of possible decomposition reactions was generated. 
Specifically, based on the 14 stable binary and ternary compounds with negative formation energies ($E_{\mathrm{f}} < 0$) 111 decomposition reactions with balanced stoichiometric coefficients were constructed under the constraint of mass conservation listed in the SM~\cite{SM} (see Sec. SV, Tables~SI and SII).
For each reaction,  $E_{\mathrm{dec}}$ was evaluated as:

\begin{equation}
E_{\mathrm{dec}} = E_{\mathrm{Ni}_2\mathrm{MnTi}} - \sum_i n_i E_i,
\end{equation}
where $E_{\mathrm{Ni}_2\mathrm{MnTi}}$ is the total energy of Ni$_2$MnTi (either cubic L$2_1$ or tetragonal L$1_0^a$), $n_i$ are the stoichiometric coefficients, and $E_i$ are the total energies of the corresponding decomposition products. 
According to this definition, a negative value ($E_{\mathrm{dec}} < 0$) implies that $E_{\mathrm{Ni}_2\mathrm{MnTi}}$  is lower than that of the product mixture, meaning the alloy is thermodynamically stable against that specific decomposition channel. 
Conversely, a positive value ($E_{\mathrm{dec}} > 0$) indicates a thermodynamic driving force for decomposition, where segregation into the constituent components is energetically favorable.

\begin{figure*}[t]
    \centering   \includegraphics[width=0.85\textwidth]{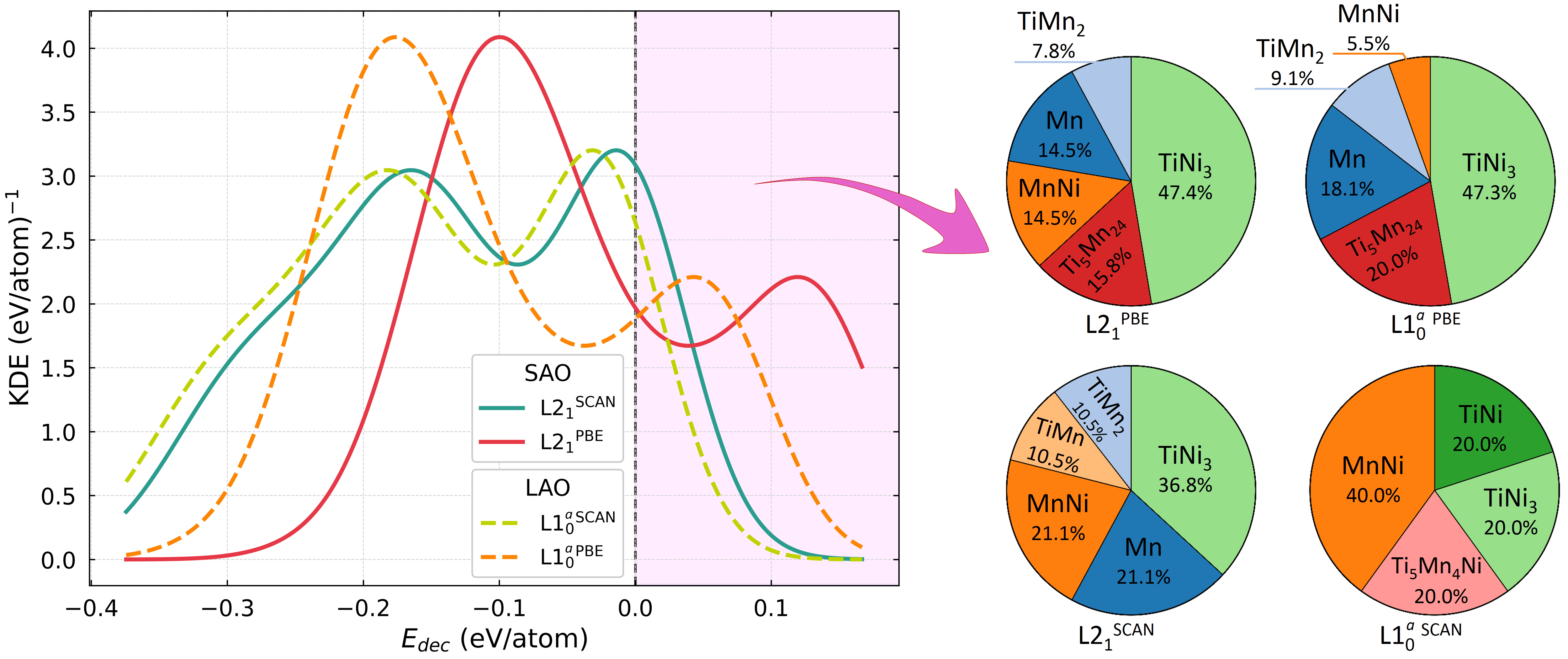}
    \caption{
        (Color online) Left panel: Kernel density estimation (KDE) profiles of the decomposition energy $E_{\mathrm{dec}}$ for the cubic L$2_1$ and tetragonal L$1_0^a$ phases of Ni$_2$MnTi, comparing the PBE and SCAN functionals across 111 reactions. The vertical dashed line at $E_{\mathrm{dec}} = 0$ separates the regions of alloy stability ($E_{\mathrm{dec}} < 0$) and thermodynamic driving force for decomposition ($E_{\mathrm{dec}} > 0$).
 Right panel: Relative distribution (pie charts) of the top five complex decomposition products within the unstable region ($E_{\mathrm{dec}} > 5$~meV/atom). The percentage values are normalized with respect to the total number of driven unstable reactions for each case, namely 39 ($L2_1^{\text{PBE}}$), 26 ($L1_0^{a \;{\text{PBE}}}$), 8 ($L2_1^{\text{SCAN}}$), and 2 ($L1_0^{a \;{\text{SCAN}}}$).} 
    \label{fig_dec}
\end{figure*}

Figure~\ref{fig_dec} illustrates the calculated probability density distributions obtained via kernel density estimation (KDE) of $E_{\mathrm{dec}}$ for both the L$2_1$ and L$1_0^a$ phases, comparing the effectivity of PBE and SCAN. 
A comparative analysis reveals distinct trends in the thermodynamic descriptions provided by the two functionals. 
For the L$2_1$ structure, SCAN predicts 103 reactions with $E_{\mathrm{dec}} < 0$ (stable channels), while PBE yields only 71. 
For the L$1_0^a$ phase, the number of stable channels stands at 105 and 84 for SCAN and PBE, respectively. 
Thus, the PBE KDE profiles are systematically shifted toward more positive energies, indicating that PBE predicts Ni$_2$MnTi to be thermodynamically less stable (more prone to decomposition) than suggested by the more advanced SCAN functional.

Within the PBE scheme, the KDE profiles of the L$2_1$ and L$1_0^a$ phases exhibit well-defined, distinct unimodal major peaks centered at $\approx -0.1$~eV/atom and $-0.18$~eV/atom, respectively. 
This parallel rigid-shift of nearly $80$~meV/atom directly reflects the pronounced $\Delta E$ between the L$1_0^a$ and L$2_1$ phases, as described by PBE. 
In contrast, SCAN predicts a remarkably small energy window between the two phases (about 20 meV/atom). 
As a consequence, the L$2_1$ and L$1_0^a$ KDE profiles under SCAN are nearly close to each other.
Furthermore, the topological features of the KDE profiles highlight a transition from a prominent single-peak behavior in PBE to a pronounced bimodal distribution for SCAN. 

In particular, both SCAN curves display two major peaks located at $\approx-0.17$~eV/atom and $\approx-0.015$~eV/atom, entirely within the stable region. 
This bimodality indicates a clear thermodynamic bifurcation among the 111 reactions, splitting them into two distinct categories based on their product phases. 
 The first peak, located in the deeper energy region (at $\approx-0.17$~eV/atom), corresponds to highly endothermic reactions dominated by the formation of Ni- and Mn-rich phases. 
 Within this energy window, the $L1_2$-MnNi$_3$ phase acts as the absolute dominant product, accompanied by various Ti~--~Mn intermetallics (such as Ti$_2$Mn and Ti$_8$Mn$_3$). 
As $E_{\rm dec}$ approaches the boundary of stability in the second SCAN peak (near $-0.015$~eV/atom), the phase-formation mechanism changes abruptly. Here, the formation of MnNi$_3$ suppresses drastically and retreats to the background. Instead, the distribution becomes entirely dominated by the ordered $D0_{24}$-TiNi$_3$ phase, alongside the appearance of the L$1_0$-NiMn phase. This striking crossover demonstrates that the two peaks in SCAN manifest a physical transition between a MnNi$_3$- and a TiNi$_3$-dominated decomposition landscape.

In contrast, PBE fails to capture this bifurcation, exhibiting a single broad peak centered between the two SCAN maxima (around $-0.11$~eV/atom). 
It indicates that standard GGA overemphasizes a single decomposition pathway, where the $L1_2$-MnNi$_3$ phase remains the unchallenged dominant product across the entire main energy range. 
Consequently, while PBE effectively averages the reaction energetics around a single MnNi$_3$-dominated pathway, SCAN provides a more detailed description of the energy landscape, discerning a competitive group of low-energy decomposition pathways controlled by the $D0_{24}$-TiNi$_3$ and L$1_0$-NiMn phases.

Next, we turn our attention to the positive energy region ($E_{\mathrm{dec}} > 0$), which represents the thermodynamic driving force for the exothermal decomposition of Ni$_2$MnTi. 
To ensure computational rigor and account for potential numerical noise stemming from $k$-point grids and basis-set convergence parameters, we define a narrow energy window of $0 < E_{\mathrm{dec}} \le 5$~meV/atom as a quasi-metastable region. 
Consequently, only reactions with $E_{\mathrm{dec}} > 5$~meV/atom are classified as strictly driven decomposition channels.

\begin{figure*}[htb!]
    \centering
\includegraphics[width=\textwidth]{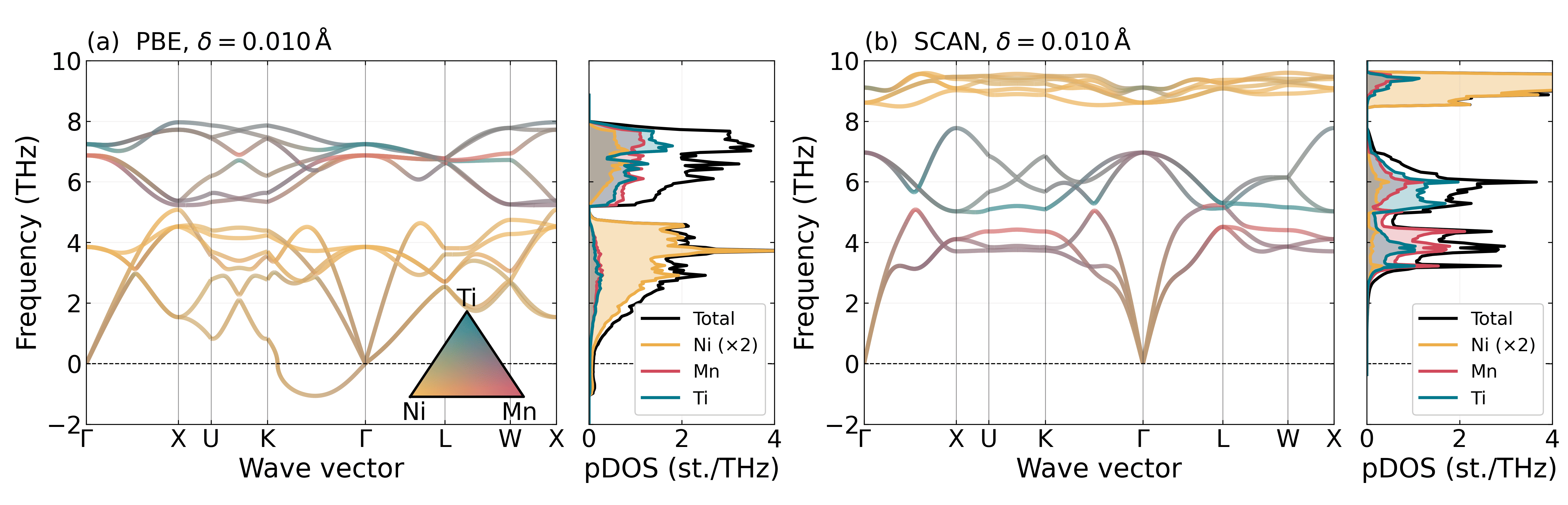}
    \caption{
        (Color online) Phonon stability of the cubic L$2_1$ phase of Ni$_2$MnTi. 
        (a) PBE phonon spectrum and partial phonon density of states (pDOS) for the 128-atom supercell at $\delta = 0.010$~\AA, revealing imaginary frequencies in the TA$_1$ branch along K--$\Gamma$.
        (b) SCAN phonon spectrum and pDOS for the 128-atom supercell at $\delta = 0.010$~\AA, showing full dynamical stability.  }
    \label{fig_phonons_PBE_SCAN_0.010}
\end{figure*}

A quantitative comparison reveals a discrepancy in the stability predictions between the two functionals. 
For PBE, a large number of decomposition channels remain active, with 39 and 26 reactions exceeding the 5~meV/atom threshold for the L$2_1$ and~L$1_0^a$ phases, respectively. 
In contrast, SCAN describes Ni$_2$MnTi as significantly more robust against segregation, identifying only eight active decomposition reactions for the L$2_1$ phase and two reactions for the L$1_0^a$ phase.

To reveal the chemical factors governing the range of  $E_{\mathrm{dec}}>0$, the relative popularity of the top five segregation products within this region is shown in the pie charts of Fig.~\ref{fig_dec}. 
In the case of PBE, the instability landscape for both phases is almost identical, being heavily dominated by the exceptionally stable $D0_{24}$-TiNi$_3$ phase, which accounts for roughly $47~\%$ of the product occurrences. 
The remaining instability is distributed among the Ti$_5$Mn$_{24}$ phase ($\approx 16\%$~--~$20\%$) and pure $\alpha$-Mn. 
This highlights that, within the PBE framework, the propensity of Ni$_2$MnTi to decompose is almost entirely driven by a robust thermodynamic tendency toward the precipitation of the binary TiNi$_3$ matrix.

SCAN completely changes this picture, reflecting the sufficient contraction of the decomposition channels. 
For the L$2_1$ phase, the dominance of TiNi$_3$ is noticeably suppressed (dropping to $\approx 37\%$), while the shares of $\alpha$-Mn and the binary MnNi phase increase significantly to $21~\%$ each. 
The most changes occur in the case of L$1_0^a$ phase under SCAN, where only two reactions overcome the stability threshold. 
Here, the TiNi$_3$ phase loses its dominant role, becoming comparable to the TiNi and Ti$_5$Mn$_4$Ni phases, while the MnNi phase emerges as the primary component of decomposition products. 

This qualitative evolution of the decomposition products demonstrates that SCAN not only reduces the statistical number of unstable channels but also alters the very physics of the phase separation process.
While PBE describes a uniform decomposition mechanism controlled almost solely by TiNi$_3$ formation, SCAN reveals that near the threshold of stability, the thermodynamic driving force is governed by a subtle competition between Ti--Ni phases and Mn-rich secondary phases. 

Together with the energy landscape and magnetic competition discussed above, the decomposition analysis reveals that Ni$_2$MnTi is situated in a region of the phase diagram where the cubic phase is dynamically stable (according to phonons) but thermodynamically metastable with respect to decomposition. 
This combination of dynamic stability and thermodynamic metastability is characteristic of glass-forming systems and provides a unifying picture of the strain-spin dual-glass state observed experimentally~\cite{ren2025observation}.

\subsection{\label{sec:level3_5}Phonon stability and dynamic evidence}

Figure~\ref{fig_phonons_PBE_SCAN_0.010} presents the phonon spectra for the 128-atom supercell of FM L$2_1$-Ni$_2$MnTi, which are calculated within PBE and SCAN, considering $\delta$ of 0.010~\AA.
The PBE functional predicts dynamical instability already at small displacements $\delta = 0.006$ (see Sec. SVI, Fig.~S8 in the SM~\cite{SM})~and 0.010~\AA, as evidenced by imaginary frequencies in the transverse acoustic TA$_1$ branch along the K--$\Gamma$ direction (Fig.~\ref{fig_phonons_PBE_SCAN_0.010}(a)). 
The soft mode appears at $\mathbf{q} \approx [0.40, 0.00, 0.40]$ with frequencies of $\omega_{\rm sm} \approx$-0.84 THz ($\delta = 0.006$~\AA) and $-1.06$ THz ($\delta = 0.010$~\AA). 
This result is consistent with recent PBE-based calculations for the off-stoichiometric Ni$_8$Mn$_5$Ti$_3$ alloy \cite{zhao2025designing}, which also exhibited lattice instability on a 128-atom supercell.

However, when the 256-atom supercell is used, the PBE phonon spectrum at $0.010$~\AA~$\leq \delta < 0.014$~\AA~becomes stable, although the TA$_1$ branch exhibits a pronounced minimum along the K--$\Gamma$ direction - a precursor of acoustic mode softening ( see the SM~\cite{SM}, Sec. SVI, Figs.~S9(a-d)). 
Upon increasing $\delta$ to 0.014~\AA~ and beyond, imaginary frequencies emerge at $\mathbf{q} \approx [0.26, 0.26, 0.53]$, with $\omega_{\rm sm}$ reaching $-0.93$ THz at $\delta = 0.020$~\AA~ (see the SM~\cite{SM}, Sec. SVI,  Figs.~S9(e-g)). 
This indicates that the apparent stability of the PBE phonon spectrum on the larger supercell is sensitive to $\delta$, and the system is only marginally stable. 
The evolution of the lowest acoustic TA$_1$ mode along the K--$\Gamma$ path is given in the SM ~\cite{SM} (Sec. SVI, Fig. S10(a)).

Why does the PBE functional predict stability on the 256-atom supercell at $\delta = 0.010$~\AA~but instability on the 128-atom supercell at the same $\delta$? 
This behavior can be attributed to two factors. 
First, the "\textit{q}-point sampling" differs between the two supercells: the smaller supercell has a coarser Brillouin-zone grid, which may coincidentally place the soft mode instability precisely at a sampled \textit{q}-point. 
In contrast, the larger supercell provides a denser \textit{q}-point mesh, and the soft mode minimum near the K--$\Gamma$ region may be "hidden" between sampled points at small $\delta$. 

Second, the "finite-displacement approximation" itself introduces a dependence on supercell size: in a larger supercell, the same $\delta$ is distributed over more atoms, effectively reducing the local strain and potentially suppressing the instability at a given $\delta$~\cite{buchelnikov2019peculiarities, baigutlin2020electronic}.
This is confirmed by the rapid onset of imaginary frequencies at $\delta \geq 0.014$~\AA~ in the 256-atom supercell, where the soft mode amplitude exceeds the \textit{q}-grid resolution and the local strain becomes sufficient to trigger the instability. 
This sensitivity underscores the importance of both supercell size and displacement magnitude in phonon calculations for frustrated systems.

Crucially, the PBE instability is directly related to the "deep energy minimum" of the tetragonal phase predicted by this functional (see Sec.~\ref{sec:level3_1}). 
PBE yields an energy gain of approximately 60~--~80 meV/atom for the tetragonal L$1_0$ and L$1_0^a$ phases relative to the cubic L$2_1$ structure (Fig.~\ref{fig_energy}(a)). 
This global energy minimum means that the cubic phase sits on a steep slope of the energy landscape, and the phonon spectrum "feels" this slope through the appearance of soft acoustic modes that drive the system toward the tetragonal state. 
In other words, the PBE functional overestimates the favorability of tetragonal distortions, which manifests not only in the energy profile but also in the dynamical instability of the cubic phase.

In contrast, SCAN reveals the dynamical stability of the L$2_1$ phase over a substantially wider range of atomic displacements. 
For the 128-atom supercell, the phonon spectrum at $\delta = 0.010$~\AA~ is fully stable (Fig.~\ref{fig_phonons_PBE_SCAN_0.010}(b)).
As $\delta$ is increased, the TA$_1$ branch along the K--$\Gamma$ path gradually softens, exhibiting an inflection point with positive frequencies up to $\delta = 0.0156$~\AA~ (see the SM~\cite{SM}, Sec. VI, Figs. S11(a-d)). 
At $\delta = 0.0157$~\AA, the TA$_1$ mode becomes imaginary ($\omega_{\rm sm} \approx-0.24$ THz) at $\mathbf{q} \approx [0.38, 0.00, 0.38]$. Further increasing $\delta$ to 0.0158~\AA~ and 0.0160~\AA~ leads to more pronounced instability with $\omega_{\rm sm} \approx -1.52$ THz at $\delta = 0.0160$~\AA. 
At $\delta = 0.020$~\AA, multiple acoustic and optical modes become imaginary, indicating a complete breakdown of lattice stability (see the SM~\cite{SM}, Sec. VI, Figs. S11(e-h)). 
The evolution of the lowest acoustic TA$_1$ mode is given in the {\myred SM ~\cite{SM} (see Sec. VI, Fig.~S10(b)).}
For completeness, we also verified that the SCAN phonon spectrum for the 256-atom supercell at $\delta = 0.010$~\AA~ is stable (see the SM~\cite{SM}, Sec. VI, Fig.~ S12).

\begin{figure}[t!]
    \centering
\includegraphics[width=\linewidth]{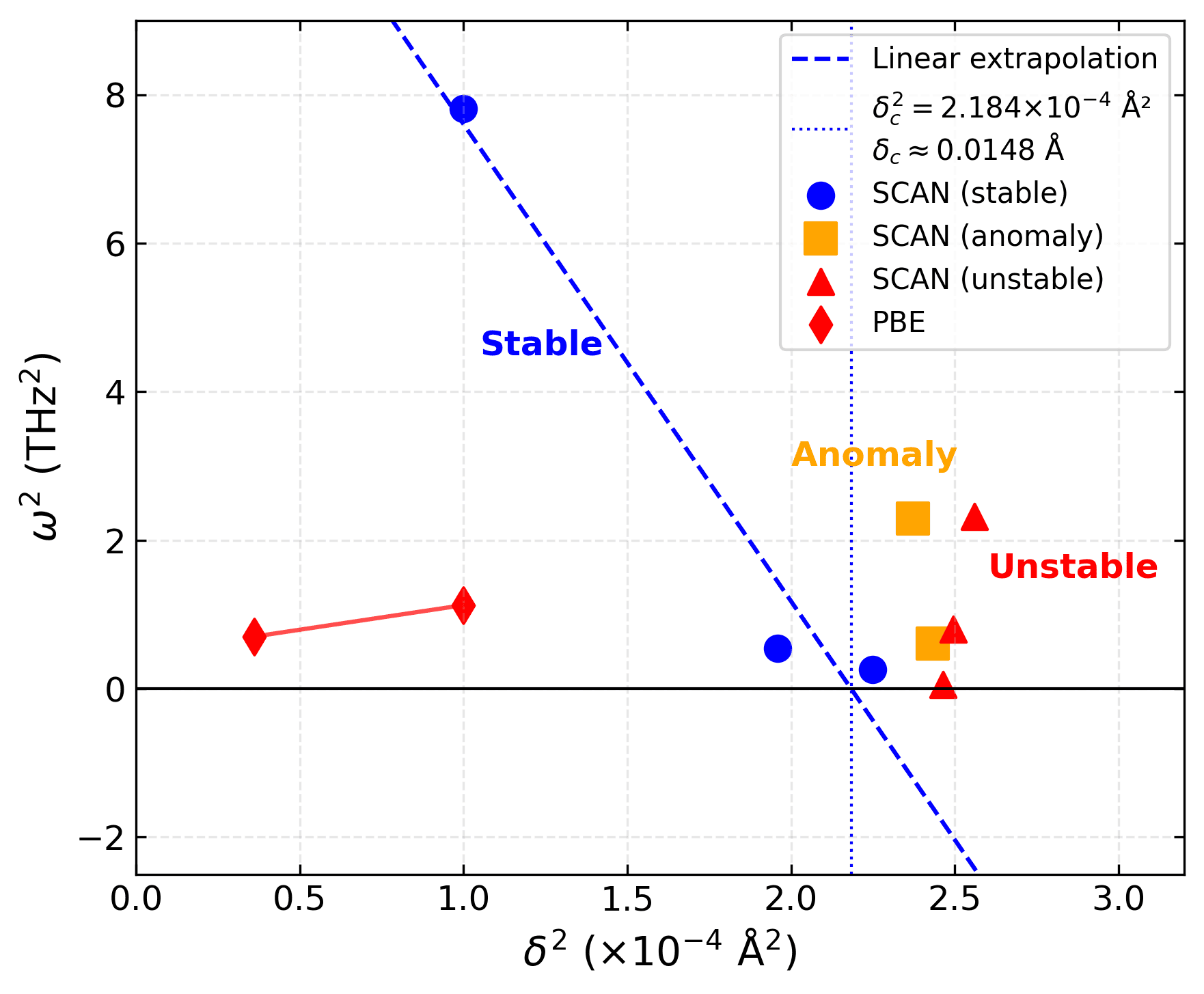}
    \caption{
        (Color online)  Squared frequency $\omega^2$ of the soft TA$_1$ mode as a function of squared displacement $\delta^2$ for SCAN  and PBE. 
The SCAN data show a non-monotonic precursor behavior with an anomaly at $\delta = 0.0154$--0.0156~\AA, followed by the onset of imaginary frequencies at $\delta = 0.0157$~\AA. 
A linear fit to the SCAN data in the stable region ($\delta \leq 0.015$~\AA) extrapolates to $\omega^2 = 0$ at $\delta_c^{\mathrm{fit}} \approx 0.0148$~\AA (dashed blue line), indicating the harmonic softening threshold. 
The PBE data exhibit a monotonic decrease with a much smaller critical displacement $\delta_c \approx 0.006$~\AA. 
The horizontal dashed line marks $\omega^2 = 0$. }
    \label{fig_omega_delta}
\end{figure}

To quantify the boundaries of the structural instability region, we analyze the evolution of the squared TA$_1$-mode frequency, $\omega^2(\delta^2)$. Within the harmonic approximation, $\omega^2$ is directly proportional to the effective force constant of the soft phonon mode, meaning that the onset of structural instability corresponds precisely to the zero-crossing point where $\omega^2 = 0$. 
Figure~\ref{fig_omega_delta} illustrates the $\omega^2(\delta^2)$ curves calculated using both the SCAN and PBE functionals with a 128-atom supercell. 
To ensure the robustness of our conclusions against finite-size effects, additional benchmark PBE calculations using 256-atom supercell are provided in the SM~\cite{SM} (see Sec. VI, Fig.~S13).

\begin{figure*}[htb!]
    \centering
    \includegraphics[width=\textwidth]{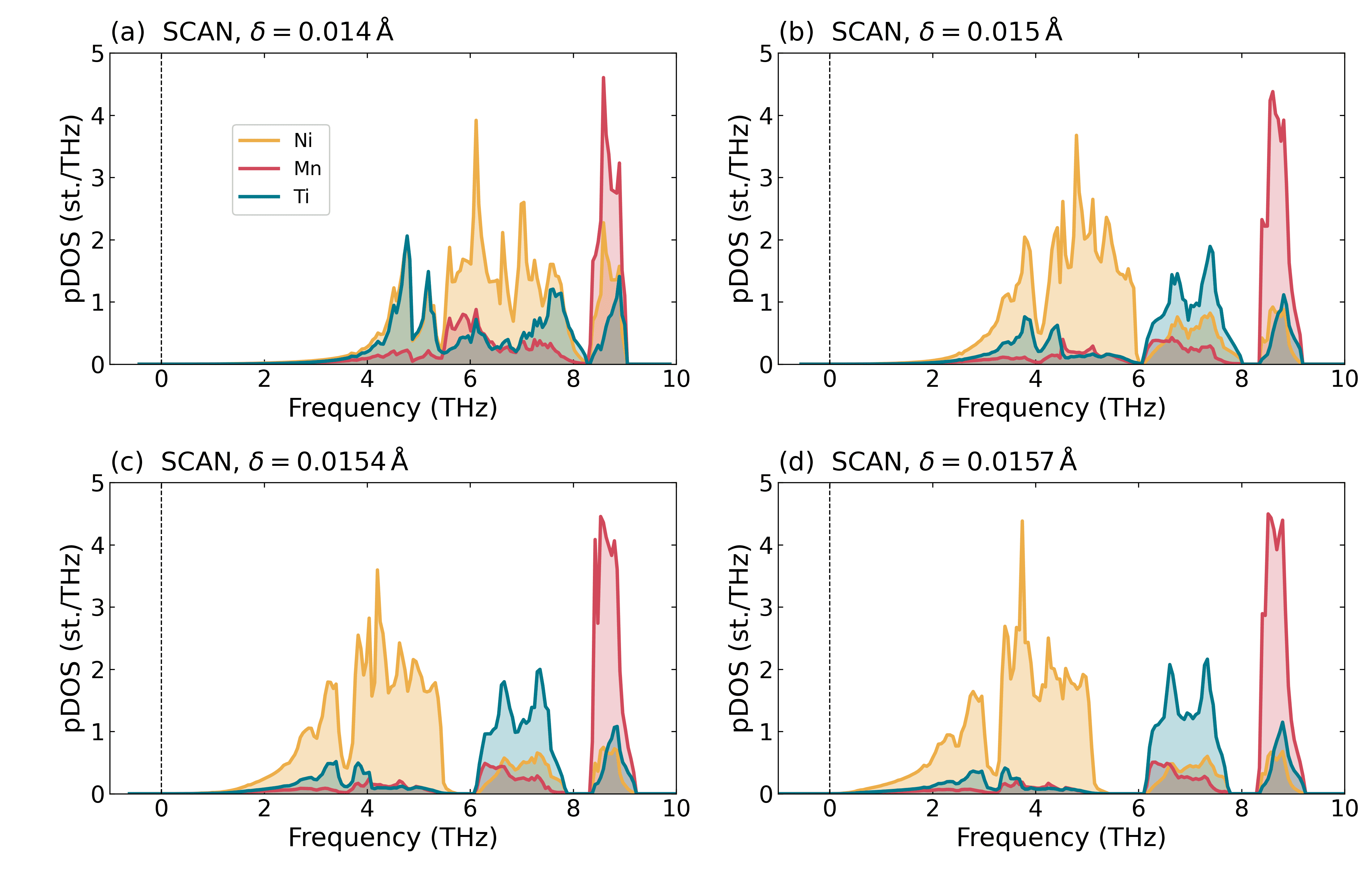}
    \caption{
        (Color online) SCAN pDOS profiles for the 128-atom supercell  of L$2_1$-Ni$_2$MnTi, calculated at varied $\delta$:  
        (a) $\delta = 0.014$~\AA; (b) $\delta = 0.015$~\AA; (c) $\delta = 0.0154$~\AA; (d) $\delta = 0.0157$~\AA.  }
    \label{fig_pDOS_SCAN}
\end{figure*}

In the case of SCAN, the data exhibit two distinct regimes. 
In the range $\delta \leq 0.015$~\AA, $\omega^2$ decreases monotonically with increasing $\delta^2$, following a nearly linear trend. 
A linear extrapolation of these points to $\omega^2 = 0$ yields $\delta_c^{\mathrm{fit}} \approx 0.0148$~\AA, indicating the displacement at which the mode would soften within the harmonic approximation. 
This behavior reveals a gradual softening of the TA$_1$ mode while the cubic structure remains dynamically stable. 
However, at $\delta = 0.0154$~\AA, an anomalous increase in $\omega^2$ is observed, followed by a sharp decrease at $\delta = 0.0156$~\AA. 

This non-monotonic behavior suggests a change in the character of the soft mode, likely a reorientation of the eigenvector or mode mixing, which precedes the actual dynamical instability. 
For the indicated values of $\delta$, the TA$_1$ branch begins to undergo softening due to the emergence of a downward curvature in the function $\omega(\textbf{k})$ along the K--$\Gamma$ path, while the frequency $\omega_{\rm sm}$ remains positive.
The true onset of instability, i.e., the appearance of imaginary frequencies, occurs at $\delta = 0.0157$~\AA, where $\omega^2$ becomes negative ($\omega_{\rm sm} = -0.24$ THz). 
Upon further increasing $\delta$ to 0.0158 and 0.0160~\AA, $\omega_{\rm sm}$ becomes increasingly negative, reaching -0.893 and -1.523~THz, correspondingly.

In addition, as shown in Fig.~\ref{fig_omega_delta}, the PBE functional yields a positive slope for the $\omega^2(\delta^2)$ curve at small lattice distortions of 128-atom supercell. 
This anomalous behavior arises because the system exhibits imaginary phonon frequencies at $\delta = 0.006$ and $0.010$~\AA, preventing a straightforward linear extrapolation from the weakly distorted state. 
In contrast, the PBE calculations performed for the larger 256-atom supercell successfully resolve this issue and closely reproduce the linear trend observed in the SCAN results. 
Specifically, the 256-atom PBE framework exhibits a strictly linear dependence of $\omega^2(\delta^2)$ across the entire range, albeit with a narrower stability window characterized by a critical displacement of $\delta_c^{\mathrm{fit}} \approx 0.0134$~\AA\ (see Sec. VI, Fig.~S13 in the SM~\cite{SM}).

The partial phonon density of states (pDOS) provides insight into the atomic origin of the observed dynamical stability. 
In addition, Fig.~\ref{fig_phonons_PBE_SCAN_0.010} displays the pDOS for the SCAN and PBE functionals at $\delta = 0.010$~\AA. Remarkably, the two functionals yield qualitatively different distributions of vibrational states among the constituent atoms.

In the case of the PBE approach (Fig.~\ref{fig_phonons_PBE_SCAN_0.010}(a)), 
Ni atoms contribute substantially to both low- and mid-frequency regions, while the high-frequency optical modes arise from comparable contributions of Mn and Ti. 
In contrast, SCAN exhibits the opposite trend (Fig.~\ref{fig_phonons_PBE_SCAN_0.010}(b)): Ni atoms contribute negligibly to the low- and mid-frequency regions (below 8 THz), where the vibrational spectrum is predominantly governed by Mn (low frequencies) and Ti (mid-frequencies). Instead, Ni contributes almost exclusively to the high-frequency optical branches above 8 THz.
 This striking difference suggests that the presence of Ni in the low-frequency region is closely related to the lattice instability predicted by PBE.

The correlation between Ni participation in low-frequency vibrations and dynamical instability can be understood as follows.
In the PBE description, the Ni atoms are effectively "softer" and participate in low-energy acoustic modes, which is consistent with the overestimation of tetragonal distortions (deep energy minimum, Sec.~\ref{sec:level3_1}).
This softening of Ni-related modes lowers the overall stiffness of the lattice, promoting the appearance of imaginary acoustic branches.
In the SCAN description, the Ni atoms remain "stiffer" and are confined to high-frequency optical branches, leaving the acoustic region to Mn and Ti, which preserves the dynamical stability of the cubic phase.

This interpretation is further supported by the systematic analysis of SCAN pDOS profiles for a set values of $\delta$ (see Fig.~\ref{fig_pDOS_SCAN} and the SM~\cite{SM}, Sec. VI, Fig. S11). 
As $\delta$ approaches the critical value $\delta_c \approx 0.0155$~\AA, a clear redistribution of vibrational states occurs: Ni atoms progressively migrate from the high-frequency optical region (at $\delta = 0.010$~\AA) into the low- and mid-frequency acoustic region, while Mn atoms shift toward higher frequencies. 
Specifically, at $\delta = 0.014$~\AA, the low-frequency region (below 5~THz) shows comparable contributions from Ni and Ti, the mid-frequency region (5~--~8 THz) is dominated by Ni, and the high-frequency region (8~--~9 THz) is predominantly governed by Mn. 
At $\delta = 0.015$~\AA, Ni becomes the dominant contributor to the low-frequency region, Ti dominates the mid-frequency region, and Mn continues to dominate the high-frequency region. 
This trend intensifies at $\delta = 0.0154$~\AA, where two distinct optical windows appear near 6 and 8 THz. 
At $\delta = 0.0157$~\AA, just above the instability threshold, the pDOS profile is similar to that of PBE at $\delta = 0.010$~\AA: Ni strongly dominates the low- and mid-frequency regions, while Mn dominates the high-frequency region, with Ti showing minor contributions.

Thus, the SCAN pDOS profile evolution with increasing $\delta$ reveals a continuous transition from a dynamically stable state (Ni confined to optical branches) to an unstable state (Ni populating acoustic branches), mirroring the PBE behavior at a much smaller $\delta$. 
This observation demonstrates that PBE effectively "pre-softens" the Ni sublattice, driving the system toward instability, while SCAN preserves the correct stiffness of the Ni atoms and only allows softening at substantially larger $\delta$. 

Importantly, this reflects a characteristic feature of the true stability of the cubic phase, which may also be related to the lattice constant variation.  
SCAN underestimates the cubic lattice constant ($a_0^{\mathrm{SCAN}} = 5.84657$~\AA) compared to PBE ($a_0^{\mathrm{PBE}} = 5.90347$~\AA), which is consistent with the general tendency of SCAN to yield smaller lattice parameters and improved bonding description~\cite{sokolovskiy2023meta}. 
The larger PBE lattice constant weakens the interatomic interactions, particularly those involving Ni, leading to the observed softening of Ni-related phonon modes and the subsequent lattice instability.

The fact that the SCAN phonon spectrum remains stable up to $\delta \approx 0.0155$~\AA~ is particularly significant in the context of the experimentally observed SGS~\cite{ren2025observation}. 
These atomic displacements suggest that the cubic phase can accommodate substantial local lattice distortions without undergoing a macroscopic martensitic transformation.
The softening of the TA$_1$ branch at larger $\delta$ indicates that the system is close to a structural instability, which is precisely the condition for the formation of SGS: the system is on the verge of instability, yet it remains globally stable, which allows for the emergence of nanoscale martensitic domains.

Furthermore, the sensitivity of the PBE phonon spectrum to the supercell size and displacement magnitude highlights the importance of careful convergence testing. 
The stability observed for the 256-atom PBE supercell at $\delta = 0.010$~\AA~ is likely an artifact of the finite \textit{q}-point sampling and displacement approximation, as evidenced by the rapid onset of instability at slightly larger displacements ($\delta \geq 0.014$~\AA). 
This underscores the necessity of using meta-GGA functionals like SCAN for a reliable description of lattice dynamics in frustrated Heusler systems.

\subsection{\label{sec:level3_6}Origin of the functional dependence of tetragonal stability}

The preceding results reveal a substantial dependence of the relative phase stability of Ni$_2$MnTi on the choice of XC functional. While PBE predicts a pronounced energetic preference for the L1$_0^a$-FM state, SCAN and $r^2$SCAN considerably reduce this preference. The main difference between these predictions is therefore the relative stability of the tetragonal minimum. Understanding its origin requires examining how the XC approximation affects both the energetic description of a given electronic state and its self-consistent response to lattice distortion.

To investigate these effects, we introduce a continuous interpolation between the SCAN and PBE functionals, controlled by a mixing parameter $\lambda$. We consider the energy difference between the tetragonal L$1_0^a$ structure ($c/a=1.4$) and the cubic L$2_1^a$ structure ($c/a=1.0$) at the same volume, thereby eliminating common energy contributions unrelated to tetragonal distortion. The lattice parameters are taken from the PBE calculations and kept fixed throughout the interpolation, since their precise values are not essential for the present analysis. This approach allows us to trace the evolution of the cubic--tetragonal energy difference $D$ and examine the contributions of individual energy components. 
The mixing parameter affects the total energy through the explicit dependence of the XC functional on $\lambda$ and through changes in the self-consistent electronic state. 
By analyzing the linear and nonlinear parts of the energy dependence $E(\lambda)$, we can assess how these effects contribute to the different structural preferences predicted by PBE and SCAN.

\begin{figure*}[t!]
    \centering
    \includegraphics[width=\textwidth]{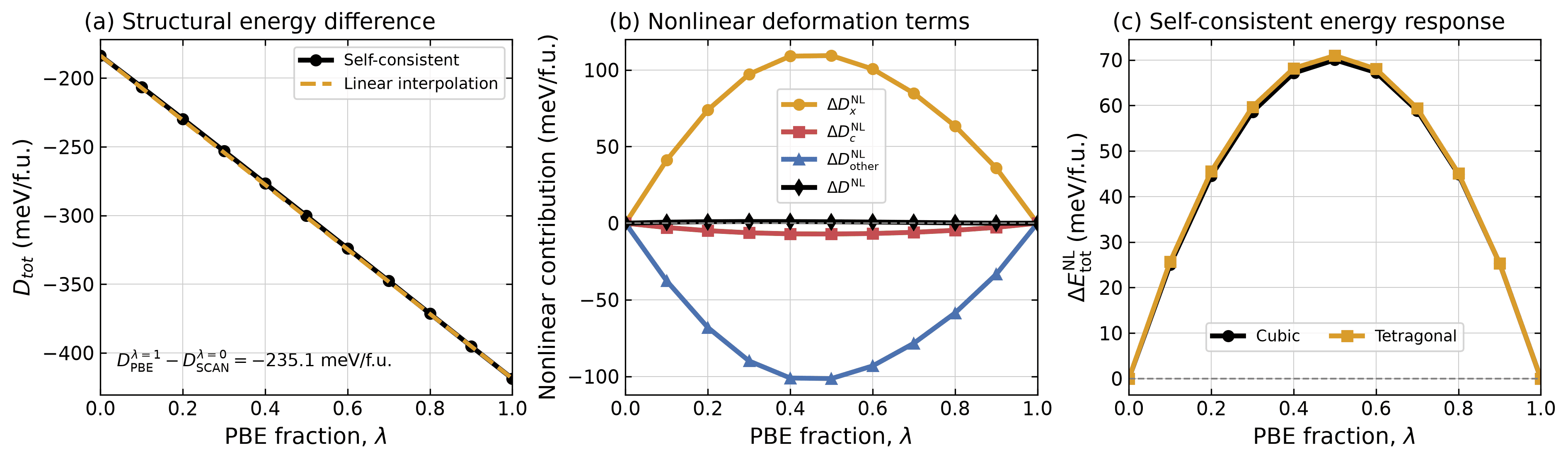}
    \caption{
        (Color online) Total-energy differences and nonlinear energy contributions for cubic ($c/a=1.0$) and tetragonal ($c/a=1.4$) Ni$_2$MnTi structures as functions of the PBE mixing parameter $\lambda$.
        (a) Total-energy difference $D(\lambda)=E_{\mathrm{tet}}(\lambda)-E_{\mathrm{cub}}(\lambda)$ and its linear interpolation between SCAN ($\lambda=0$) and PBE ($\lambda=1$).
        (b) Nonlinear contributions of exchange, correlation, and remaining energy terms to the deformation energy.
        (c) Nonlinear deviations of the self-consistent total energies of the cubic and tetragonal structures from linear interpolation.
    }
    \label{fig:energy_decomposition}
\end{figure*}

To separate these contributions, we decompose the total energy into exchange $E_{xc}$ and all remaining terms $E_{\rm other}$:
\begin{equation}
 E_{\mathrm{tot}}(\Psi, Q;\lambda)
 =E_{\mathrm{other}}(\Psi, Q)
 +E_{xc}(\Psi, Q;\lambda),
 \label{eq:decomposition}
\end{equation}
where $Q$ and $\Psi=\{\psi_i\}$ denote the crystal geometry and the electronic state with occupations understood, respectively. 
The term $E_{\mathrm{other}}$ contains the non-XC contributions in a consistent PAW energy decomposition; it has no explicit dependence on $\lambda$ when $Q$ and $\Psi$ are fixed.

We construct the mixed XC functional which can be decomposed into exchange ($E_x$) and correlation parts ($E_c$) as
\begin{align}
 E_{xc}^{\lambda}[\Psi;Q]
 &=\lambda\bigl[E_x^{\mathrm{PBE}}(\Psi;Q)
                   +E_c^{\mathrm{PBE}}(\Psi;Q)\bigr]
 \notag\\
 &\quad +(1-\lambda)\bigl[E_x^{\mathrm{SCAN}}(\Psi;Q)
                   +E_c^{\mathrm{SCAN}}(\Psi;Q)\bigr].
 \label{eq:mixing}
\end{align}
Thus, $\lambda=0$ corresponds to SCAN and $\lambda=1$ corresponds to PBE.

Consider two geometries: a reference structure $Q_a$ (austenite) and a distorted structure $Q_m$ (martensite). 
For each $\lambda$, we define an energy difference for each component $i\in\{\mathrm{tot},x,c,\mathrm{other}\}$ as
\begin{equation}
 D_i(\lambda)=E_i(Q_m,\lambda)-E_i(Q_a,\lambda),
  \label{eq:energy-difference}
\end{equation}
Consequently,
\begin{equation}
D_{\mathrm{tot}}(\lambda)
 =D_x(\lambda)+D_c(\lambda)
 +D_{\mathrm{other}}(\lambda).
\end{equation}

We can further separate the energy difference into its linear and nonlinear parts as a function of $\lambda$. Changing the XC functional alters the XC energy, including the corresponding PAW one-center terms, and also changes the self-consistent orbitals and electron density.

If the electronic state $\Psi$ was held fixed, Eq.~\eqref{eq:mixing} would give an exactly linear dependence of the total energy on $\lambda$. Any nonlinearity of the converged energy therefore reflects the response of the electronic state, provided the geometry and numerical settings are fixed and the calculations are converged.

For any component $i\in\{\mathrm{tot},x,c,\mathrm{other}\}$, nonlinear of $D_{tot}(\lambda)$ part is defined as
\begin{equation}
 D_i^{\mathrm{NL}}(\lambda)
 =D_i(\lambda)-\bigl[(1-\lambda)D_i(0)+\lambda D_i(1)\bigr],
 \label{eq:nonlinear}
\end{equation}
where $D_i(0)$ and $D_i(1)$ correspond to SCAN and PBE pure functional energy difference between tetragonal state $Q_m$ and $Q_a$.

Figure~\ref{fig:energy_decomposition}(a) shows the total energy difference between the tetragonal ($c/a=1.4$) and cubic ($c/a=1.0$) geometries (see Eq.~\ref{eq:energy-difference} with $i$="tot"),
together with the linear interpolation between the SCAN and PBE limits. The total-energy difference displays nearly linear behavior with $\lambda$. The difference between the PBE and SCAN deformation energies is approximately
\begin{equation}
 D_{\mathrm{PBE}}-D_{\mathrm{SCAN}}
 \approx -235 \quad \text{meV/f.u.}
\end{equation}
Thus, at these two fixed geometries, PBE stabilizes the tetragonal structure relative to the cubic structure more strongly than SCAN does.

Figure~\ref{fig:energy_decomposition}(b) presents the nonlinear contributions of the individual energy components to the deformation energy. The nonlinear exchange contribution reaches approximately $109$~meV/f.u. near $\lambda=0.5$. This contribution is almost entirely compensated by the nonlinear changes in the remaining energy terms, resulting in a total nonlinear deviation of approximately $0.94$~meV/f.u.
The compensation shows that the individual energy components respond substantially to the change in $\lambda$, even though their sum is nearly linear. By itself, however, the decomposition does not quantify the changes in the Kohn--Sham orbitals.

Figure~\ref{fig:energy_decomposition}(c) shows the nonlinear deviations of the self-consistent total energies for the cubic and tetragonal geometries separately. Both structures exhibit appreciable nonlinearities, reaching approximately $70$~meV/f.u. at $\lambda=0.5$. The similar deviations for the two structures nearly cancel in the deformation energy. Thus, the difference between their responses is much smaller than either response taken separately.
The nonlinear correlation contribution in Fig.~\ref{fig:energy_decomposition}(b) is comparatively small, but $E_c$ is not strictly independent of $\lambda$ and should be retained in the decomposition.

The self-consistent electronic states are stationary with respect to admissible orbital variations. As shown in Appendix~\ref{app:energy-derivative}, the derivative of the deformation energy with respect to the mixing parameter is therefore determined by the explicit dependence of the exchange--correlation functional on $\lambda$:
\begin{equation}
 \frac{dD}{d\lambda}
 =\Bigl(E_{xc}^{\mathrm{PBE}}-E_{xc}^{\mathrm{SCAN}}\Bigr)_{\Psi_\lambda, Q_m}
 -\Bigl(E_{xc}^{\mathrm{PBE}}-E_{xc}^{\mathrm{SCAN}}\Bigr)_{\Psi_\lambda, Q_a}.
 \label{eq:deformation-derivative}
\end{equation}

The nearly linear dependence of the deformation energy on the mixing parameter suggests that the cubic and tetragonal structures exhibit similar nonlinear energetic responses to the change in the XC functional as shown at Fig.~\ref{fig:energy_decomposition}(a). This behavior is consistent with a substantial part of the electronic response being common to both geometries, while the difference in their relative stability arises from the distinct energetic descriptions of the electronic states by PBE and SCAN. In particular, the stronger stabilization of the cubic structure by SCAN may reflect a reduced energetic preference for the redistribution and hybridization of $d$ states induced by tetragonal distortion. However, identifying this microscopic mechanism requires a direct comparison of the electronic structures.

\begin{figure}[htb!]
    \centering
    \includegraphics[width=\columnwidth]{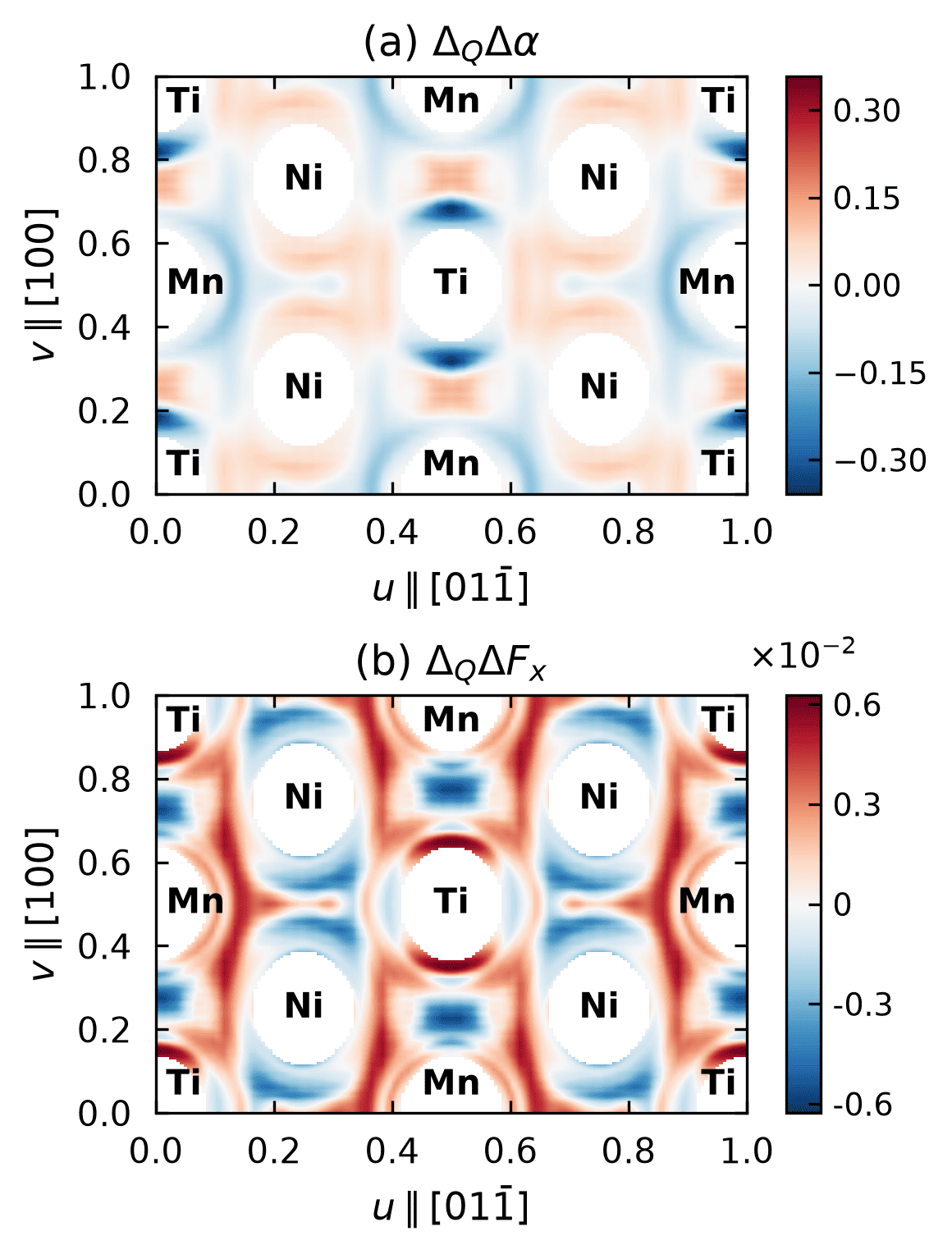}
    \caption{
        (Color online) Spatial distributions of the structural
        differences in the electronic response to switching from
        PBE to SCAN upon tetragonal distortion of Ni$_2$MnTi.
        The upper panel (a) shows the change in the iso-orbital
        indicator,
        $\Delta_Q\Delta\alpha =
        (\alpha_{\mathrm{SCAN}}-\alpha_{\mathrm{PBE}})_{\mathrm{tet}}
        -(\alpha_{\mathrm{SCAN}}-\alpha_{\mathrm{PBE}})_{\mathrm{cub}}$.
        The lower panel (b) shows the corresponding change in
        the exchange enhancement factor difference,
        $\Delta_Q\Delta F_x =
        (\Delta F_x^{\mathrm{SCAN}}-\Delta F_x^{\mathrm{PBE}})_{\mathrm{tet}}
        -(\Delta F_x^{\mathrm{SCAN}}-\Delta F_x^{\mathrm{PBE}})_{\mathrm{cub}}$,
        where $\Delta F_x^{\mathrm{SCAN}}$ and
        $\Delta F_x^{\mathrm{PBE}}$ denote the difference between
        the SCAN and PBE exchange enhancement factors evaluated
        at the self-consistent SCAN and PBE electronic states,
        respectively.
        The differences between the cubic ($c/a=1.0$) and
        tetragonal ($c/a=1.4$) structures are calculated at
        corresponding fractional coordinates in the (011) plane
        ($y/b+z/c=1$), with the in-plane directions
        $u\parallel[01\bar{1}]$ and $v\parallel[100]$.
        The atomic sites are labeled according to their chemical
        species in the cubic PBE structure.
        Regions within $0.7$~\AA{} of the atomic sites in either
        PBE structure are excluded to minimize artifacts associated
        with the approximate reconstruction of electronic quantities
        in the PAW formalism.
    }
    \label{fig:electronic_differences}
\end{figure}

To examine the electronic response to the change in the XC functional, we calculated the structural difference in the response of the iso-orbital indicator $\alpha=(\tau-\tau_W)/\tau_{\mathrm{unif}}$ to switching from PBE to SCAN, $\Delta_Q\Delta\alpha=(\alpha_{\mathrm{SCAN}}-\alpha_{\mathrm{PBE}})_{\mathrm{tet}}-(\alpha_{\mathrm{SCAN}}-\alpha_{\mathrm{PBE}})_{\mathrm{cub}}$. Figure~\ref{fig:electronic_differences}(a) shows its spatial distribution at corresponding fractional coordinates in the (011) plane. The differences are most pronounced in the regions surrounding the atomic sites, particularly in the vicinity of Ti, where pronounced negative regions are observed, while positive values also extend into the interatomic regions. This indicates that the response of $\alpha$ to the choice of XC functional depends on tetragonal distortion, particularly in regions associated with orbital overlap and hybridization. This observation is consistent with the substantial nonlinear contributions to the total energies of both structures shown in Fig.~\ref{fig:energy_decomposition}(c). Their nearly complete cancellation in the deformation energy indicates that the electronic responses of the two geometries contain a substantial common component, despite the local differences revealed by $\Delta_Q\Delta\alpha$.

To investigate the origin of the difference between the XC functionals, we further examined the exchange enhancement factors. Unlike PBE, where $F_x^{\mathrm{PBE}}$ depends only on the reduced density gradient $s$, SCAN introduces an additional dependence on the iso-orbital indicator $\alpha$, allowing it to distinguish different local orbital-overlap environments. To identify the regions most sensitive to tetragonal distortion, we calculated the difference in the structural response of $\Delta F_x=F_x^{\mathrm{SCAN}}-F_x^{\mathrm{PBE}}$ between the self-consistent SCAN and PBE electronic states, $\Delta_Q\Delta F_x=(\Delta F_x^{\mathrm{SCAN}}-\Delta F_x^{\mathrm{PBE}})_{\mathrm{tet}}-(\Delta F_x^{\mathrm{SCAN}}-\Delta F_x^{\mathrm{PBE}})_{\mathrm{cub}}$, where $\Delta F_x^{\mathrm{SCAN}}$ and $\Delta F_x^{\mathrm{PBE}}$ denote $\Delta F_x$ evaluated at the self-consistent SCAN and PBE electronic states, respectively, at corresponding fractional coordinates. Figure~\ref{fig:electronic_differences}(b) shows the spatial distribution of this quantity. The distortion produces pronounced local variations, with alternating positive and negative regions concentrated around the atomic sites and extending into the interatomic regions. Both positive and negative values form extended regions between neighboring atoms, with a pronounced anisotropy around the Ti sites. This indicates that the self-consistent electronic response produces a spatially heterogeneous change in the relative exchange enhancement, with its magnitude and sign depending on the local orbital environment.

These variations may be associated with the multi-orbital character of the transition-metal $d$ electrons and their spatial overlap. In Ni$_2$MnTi, hybridization of Ni, Mn, and Ti $d$ states creates local electronic environments that respond differently to tetragonal distortion. Two features distinguish the exchange enhancement in SCAN from that in PBE. First, SCAN recovers the smaller second-order gradient coefficient ($\mu=10/81 \approx 0.1235$~\cite{sun2015}, compared with $\mu\approx0.2195$~\cite{perdew1996} in PBE) in the slowly varying limit. Second, its explicit dependence on the iso-orbital indicator $\alpha$ allows SCAN to distinguish between different orbital-overlap environments, including regions with $\alpha>1$ associated with overlapping electronic shells. These features may contribute to the spatially heterogeneous positive and negative variations in $\Delta_Q\Delta F_x$ observed around the atomic site and in the interatomic regions in Fig.~\ref{fig:electronic_differences}(b).

Taken together, our results indicate that SCAN predicts a smaller energy lowering upon tetragonal distortion than PBE, despite the substantial nonlinear energetic response of both structures. According to Eq.~\ref{eq:deformation-derivative}, the derivative of the deformation energy with respect to the mixing parameter is determined by the structural difference between the PBE and SCAN XC energies evaluated at the corresponding self-consistent electronic states. The nearly linear dependence of the deformation energy therefore indicates that this structural XC-energy difference remains approximately constant along the interpolation. The spatially alternating positive and negative values of $\Delta_Q\Delta F_x$ shown in Fig.~\ref{fig:electronic_differences}(b) indicate that the self-consistent electronic response modifies the relative exchange enhancement upon tetragonal distortion, particularly in the interatomic regions. Nevertheless, the nearly linear deformation energy and the cancellation of nonlinear energetic contributions suggest that these local changes do not produce a substantial variation in the overall structural XC-energy difference along the interpolation. A possible microscopic origin of the stronger stabilization of the tetragonal phase in PBE is its larger exchange enhancement in regions where tetragonal distortion increases the reduced density gradient within the slowly varying regime. In SCAN, this energetic gain may be further modified by changes in the iso-orbital indicator associated with the rearrangement of overlapping transition-metal $d$ states. The anisotropic distributions of $\Delta_Q\Delta\alpha$ and $\Delta_Q\Delta F_x$ suggest that this modification is strongly dependent on the local electronic environment. Thus, the different structural preferences of PBE and SCAN may originate from their different energetic descriptions of the coupled changes in density inhomogeneity and orbital overlap induced by tetragonal distortion, rather than from differences in the nonlinear energetic response of the two structures.

\section{\label{sec:level4}Conclusions}

We have performed a systematic DFT study of the ground-state properties of Ni$_2$MnTi, comparing the semilocal GGA-PBE functional with the meta-GGA functionals SCAN and $r^2$SCAN, in order to resolve the discrepancy between the martensitic ground state predicted by  GGA-PBE and the experimentally observed absence of a martensitic transition.

PBE predicts features that imply a martensitic transition, such as  
a deep global energy minimum for the tetragonal L$1_0$ and L$1_0^a$ phases, 50~--~80~meV/atom below the cubic L$2_1$ structure, and a dynamical instability of the cubic phase. 
SCAN and $r^2$SCAN instead yield a nearly flat energy landscape in which tetragonally distorted, nanotwinned, and cubic motifs with different magnetic and atomic orderings exhibit competition within only 5~--~18~meV/atom.
This combination of structural and magnetic frustration, which persists over a wide range of deformations, provides an explanation for the absence of a martensitic transition, for the presence of nanodomains with varying degrees of lattice distortion, and for the cluster spin-glass behavior.

The same picture is supported by the atomic-ordering and phonon analyses. 
Local Mn~$\leftrightarrow$~Ti rearrangements stabilize a tetragonal L$1_0^a$ phase, but the energy barrier drops from $\approx 80$~meV/atom in PBE to $\approx 18$~meV/atom in SCAN and $\approx 5$~meV/atom in $r^2$SCAN, while nanotwinned $(n\overline{m})$ structures lie only 3~--~18~meV/atom below L$2_1$ in SCAN, close in energy to tetragonal phase. 
The cubic L$2_1$ phase remains dynamically stable up to displacements of $\approx 0.0155$~\AA~ within SCAN, with a non-monotonic precursor softening of the TA$_1$ mode and a displacement-driven redistribution of Ni vibrational weight from optical to acoustic branches, consistent with a cubic phase that accommodates local distortions without a macroscopic transformation.
The decomposition analysis shows that SCAN predicts Ni$_2$MnTi to be substantially more robust against segregation than PBE, with 103 and 105 stable decomposition reactions for the L$2_1$ and L$1_0^a$ phases, respectively, compared with 71 and 84 in PBE. 
SCAN also reveals a bimodal distribution of decomposition energies associated with a crossover between TiNi$_3$- and MnNi$_3$-dominated reaction products, whereas PBE yields a single broad TiNi$_3$-dominated peak.

Our results demonstrate that the experimentally observed strain-spin dual-glass state of Ni$_2$MnTi originates from an intrinsically flat energy landscape in which structural and magnetic orders compete on the scale of a few meV/atom. 
Semilocal functionals such as PBE artificially sharpen this landscape into a deep tetragonal minimum and therefore predict a martensitic transition that does not occur, whereas the meta-GGA approach captures the subtle balance between competing phases and provides a consistent \textit{ab initio} picture of the complex ground state. 
More generally, our findings establish that meta-GGA SCAN and $r^2$SCAN functionals are essential for the reliable prediction of ground-state properties, lattice dynamics, and thermodynamic stability in frustrated all-$d$-metal Heusler alloys, and suggest that the strain-spin dual-glass state is a general phenomenon in systems located near a critical point where structural order, magnetic order, and disorder compete equally.

The continuous interpolation between PBE and SCAN reveals that the difference in their structural preferences arises predominantly from the different energetic descriptions of the electronic states, while the nonlinear responses in the cubic and tetragonal structures nearly cancel in the deformation energy. The weaker stabilization of the tetragonal phase in SCAN may originate from the interplay between its smaller second-order gradient coefficient and its explicit dependence on the iso-orbital indicator $\alpha$, which modify the exchange energy gain associated with changes in density inhomogeneity and the multi-orbital character of the transition metals $d$ states induced by the tetragonal distortion.

\section*{Data Availability Statement}

The data that supports the findings of this article are available upon reasonable request from the authors.

\section*{Acknowledgments}

This work was supported by the Russian Science Foundation (project no. 25-12-20024, https://rscf.ru/project/25-12-20024/).

V.V.S.: Conceptualization (lead), Methodology (lead), Software (lead), Investigation (lead), Data curation (lead), Formal analysis (lead), Visualization (lead), Writing -- original draft (lead).
K.R.E.: Calculation (equal), Visualization (supporting).
D.R.B.: Conceptualization (equal), Methodology (supporting), Validation (lead), Writing -- review \& editing (lead), Visualization (supporting).
D.V.N.:  Calculation (equal), Visualization (supporting).
V.D.B.:  Conceptualization (equal), Data curation (equal).
O.N.M.:  Conceptualization (equal), Methodology (supporting), Validation (lead), Writing -- review \& editing (lead), Visualization (supporting).

\appendix

\section{Derivative of the self-consistent total energy with respect to the mixing parameter} \label{app:energy-derivative}

To distinguish the explicit dependence of the total energy on the mixing parameter $\lambda$ from the implicit dependence arising from self-consistent electronic relaxation, we derive the corresponding energy derivative using the stationarity of the electronic state.

Let
\begin{equation}
 \mathcal E(\lambda)=E_\lambda[\Psi_\lambda],
 \label{eq:optimized-energy}
\end{equation}
where $\Psi_\lambda$ is the stationary electronic state for the functional labeled by $\lambda$.

We change the mixing parameter by a small amount $h$. Assuming a differentiable branch of self-consistent solutions,
\begin{equation}
 \Psi_{\lambda+h}
 =\Psi_\lambda+h\frac{d\Psi_\lambda}{d\lambda}+O(h^2).
 \label{eq:orbital-taylor}
\end{equation}

We can write the change in the stationary total energy as
\begin{align}
 \mathcal E(\lambda+h)-\mathcal E(\lambda)
 &=E_{\lambda+h}[\Psi_\lambda]-E_\lambda[\Psi_\lambda]
 \notag\\
 &\quad+E_{\lambda+h}[\Psi_{\lambda+h}]
          -E_{\lambda+h}[\Psi_\lambda].
 \label{eq:exact-split}
\end{align}
This is an exact identity, obtained by adding and subtracting $E_{\lambda+h}[\Psi_\lambda]$.

The first difference comes from the explicit variation of the functional at fixed orbitals:
\begin{equation}
 E_{\lambda+h}[\Psi_\lambda]-E_\lambda[\Psi_\lambda]
 =h\left.\frac{\partial E_\lambda}{\partial\lambda}
    \right|_{\Psi_\lambda}+O(h^2).
 \label{eq:explicit-term}
\end{equation}

For the second difference, define the orbital displacement
\begin{equation}
 \eta=\Psi_{\lambda+h}-\Psi_\lambda
 =h\frac{d\Psi_\lambda}{d\lambda}+O(h^2).
\end{equation}
The first variation in a direction $\eta$ is defined by
\begin{equation}
 \delta E_\lambda[\Psi;\eta]
 =\left.\frac{d}{d\varepsilon}
 E_\lambda[\Psi+\varepsilon\eta]\right|_{\varepsilon=0}.
 \label{eq:first-variation}
\end{equation}
For a sufficiently smooth functional, this first variation is linear in $\eta$ and the functional Taylor expansion gives
\begin{equation}
 E_{\lambda+h}[\Psi_\lambda+\eta]
 =E_{\lambda+h}[\Psi_\lambda]
 +\delta E_{\lambda+h}[\Psi_\lambda;\eta]+O(\|\eta\|^2).
 \label{eq:functional-taylor}
\end{equation}
Since $\eta=O(h)$ and the first variation depends smoothly on $\lambda$,
\begin{align}
 E_{\lambda+h}[\Psi_{\lambda+h}]
 -E_{\lambda+h}[\Psi_\lambda]
 &=h\,\delta E_{\lambda+h}
 \left[\Psi_\lambda;\frac{d\Psi_\lambda}{d\lambda}\right]
 +O(h^2)\notag\\
 &=h\,\delta E_\lambda
 \left[\Psi_\lambda;\frac{d\Psi_\lambda}{d\lambda}\right]
 +O(h^2).
 \label{eq:implicit-term}
\end{align}

Combining Eqs.~\eqref{eq:explicit-term} and \eqref{eq:implicit-term}, we obtain
\begin{align}
 \mathcal E(\lambda+h)-\mathcal E(\lambda)
 &=h\left.\frac{\partial E_\lambda}{\partial\lambda}
          \right|_{\Psi_\lambda}
 \notag\\
 &\quad+h\,\delta E_\lambda
 \left[\Psi_\lambda;\frac{d\Psi_\lambda}{d\lambda}\right]
 +O(h^2).
\end{align}
Dividing by $h$ and taking $h\to0$ gives the functional chain rule:
\begin{equation}
 \frac{d\mathcal E}{d\lambda}
 =\left.\frac{\partial E_\lambda}{\partial\lambda}\right|_{\Psi_\lambda}
 +\delta E_\lambda
 \left[\Psi_\lambda;\frac{d\Psi_\lambda}{d\lambda}\right].
 \label{eq:chain-rule}
\end{equation}

At fixed geometry and $\lambda$, the self-consistent electronic state
is stationary with respect to admissible orbital variations:
\begin{equation}
 \delta E_\lambda[\Psi_\lambda;\delta\Psi]=0,
 \qquad
 \langle\psi_i\mid\psi_j\rangle=\delta_{ij}.
 \label{eq:stationary}
\end{equation}
Strictly, the variations must preserve orbital orthonormality to
first order; equivalently, stationarity is imposed on the energy
functional with Lagrange multipliers. At finite electronic smearing,
the relevant variational quantity is the electronic free energy.

The second term in Eq.~\eqref{eq:chain-rule} vanishes by the
stationary condition, because $d\Psi_\lambda/d\lambda$ is an
admissible tangent direction along the family of normalized,
mutually orthogonal orbitals. Therefore,
\begin{equation}
 \frac{d\mathcal E}{d\lambda}
 =\left.\frac{\partial E_\lambda}{\partial\lambda}\right|_{\Psi_\lambda}.
 \label{eq:envelope}
\end{equation}

Using the linear interpolation in Eq.~\eqref{eq:mixing}, we finally find
\begin{equation}
 \frac{d\mathcal E}{d\lambda}
 =E_{xc}^{\mathrm{PBE}}[\Psi_\lambda]
 -E_{xc}^{\mathrm{SCAN}}[\Psi_\lambda].
 \label{eq:xc-derivative}
\end{equation}
This is the envelope theorem applied to the self-consistent generalized Kohn--Sham energy.

Applying this result separately to the distorted and reference geometries
in Eq.~\eqref{eq:energy-difference} gives the deformation-energy derivative
reported in Eq.~\eqref{eq:deformation-derivative}.


\bibliography{literature}

\end{document}



\begin{center}
    {\textbf{Supplemental Materials for} }\\
\end{center} 

\title{Unveiling the strain-spin dual-glass state in all-d-metal Heusler Ni$_2$MnTi:%
    \newline A SCAN meta-GGA perspective}

\author{Vladimir~V.~Sokolovskiy}
\author{Ksenia~R.~Erager}
\author{Danil~R.~Baigutlin}
\author{Daniil~V.~Novokreshenov}
\author{Vasiliy~D.~Buchelnikov}

\affiliation{Faculty of Physics, Chelyabinsk State University, 454001 Chelyabinsk, Russian Federation}

\author{Olga~N.~Miroshkina}
\affiliation{University of Duisburg-Essen, 47057 Duisburg, Germany}

\maketitle

\section{Lattice geometry and magnetic order}

\begin{figure}[htb]
    \centering    \includegraphics[width=1.0\linewidth]{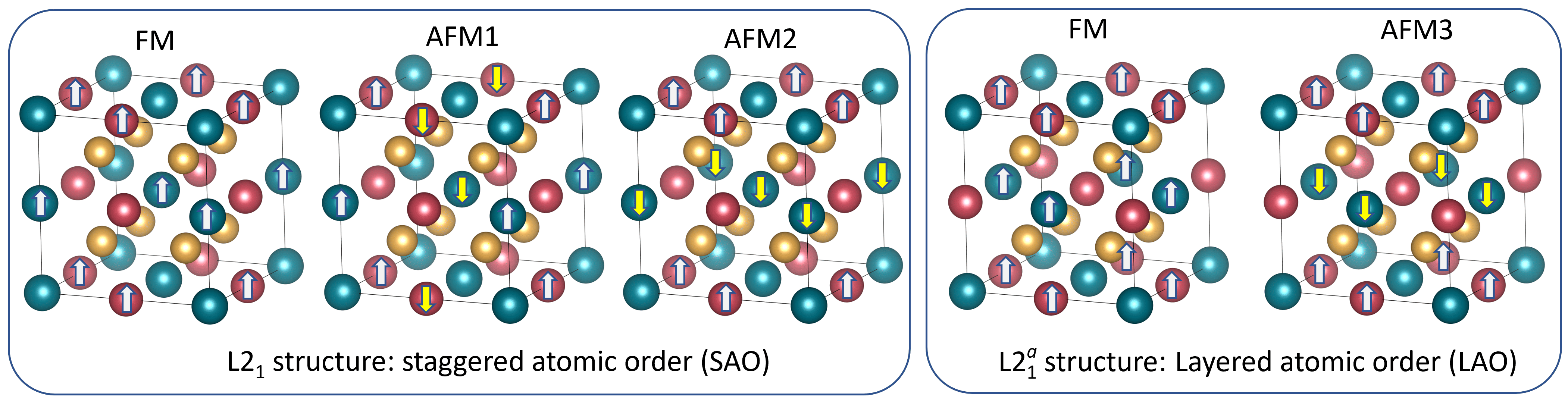}
    \caption{
       Magnetic configurations for L$2_1$-structure of Ni$_2$MnTi with the staggered and layered atomic orders of Mn and Ti on the $4b$ and $4a$ Wyckoff sites. Ni, Mn, and Ti atoms are shown in orange, red, and blue, respectively.
    }
    \label{fig_SM_mag_lattice}
\end{figure}

\begin{figure}[htb]
    \centering    \includegraphics[width=0.65\linewidth]{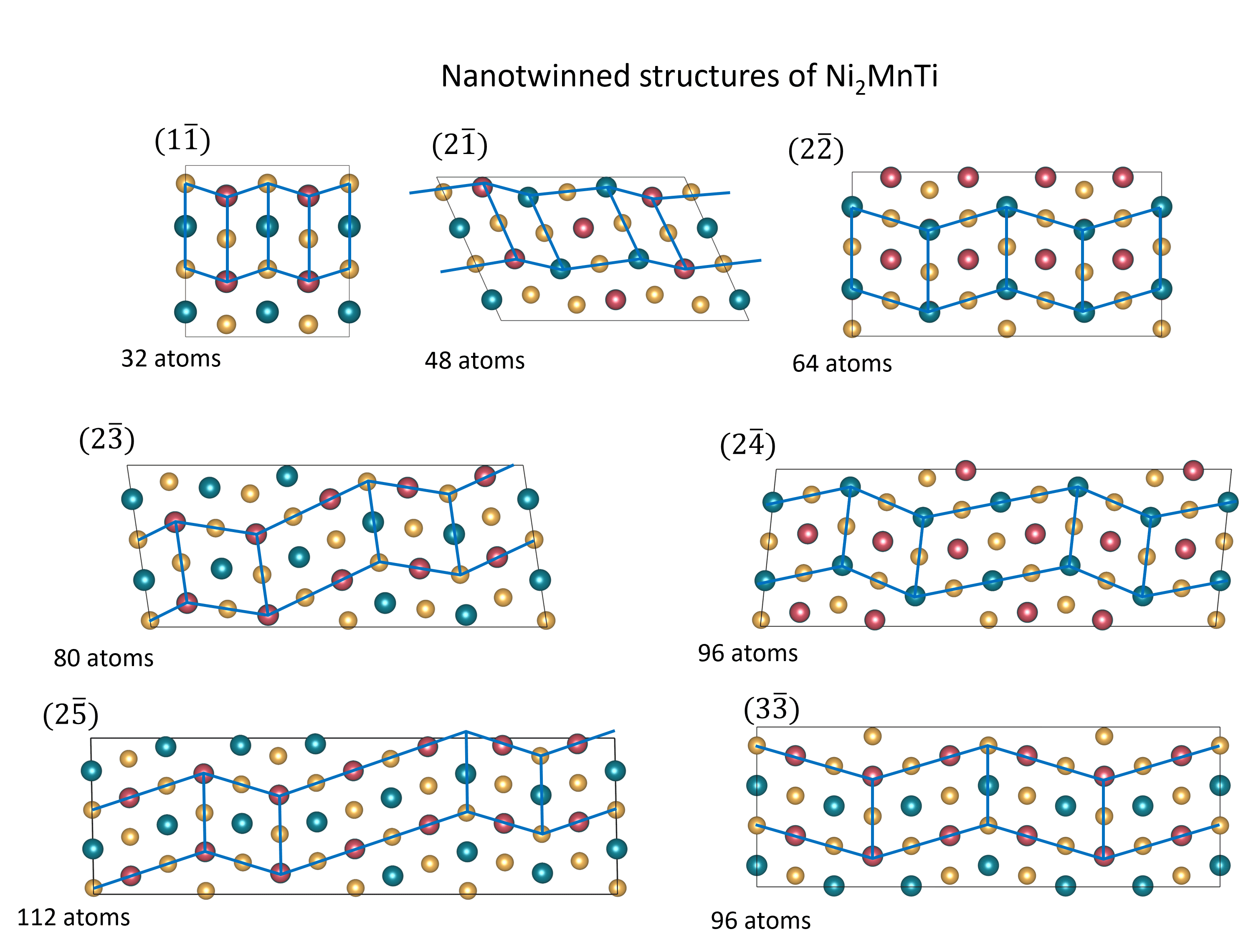}
    \caption{
       Nanotwinned structures ($n~\overline{m}$), consisting of alternating L$1_0$-type tetragonal blocks separated by (101) twin boundaries.
        Ni, Mn, and Ti atoms are shown in orange, red, and blue, respectively.
    }
    \label{fig_SM_twins}
\end{figure}

\section{Atomic ordering and ground state of binary NiMn}

\begin{figure}[htb]
    \centering    \includegraphics[width=1.0\linewidth]{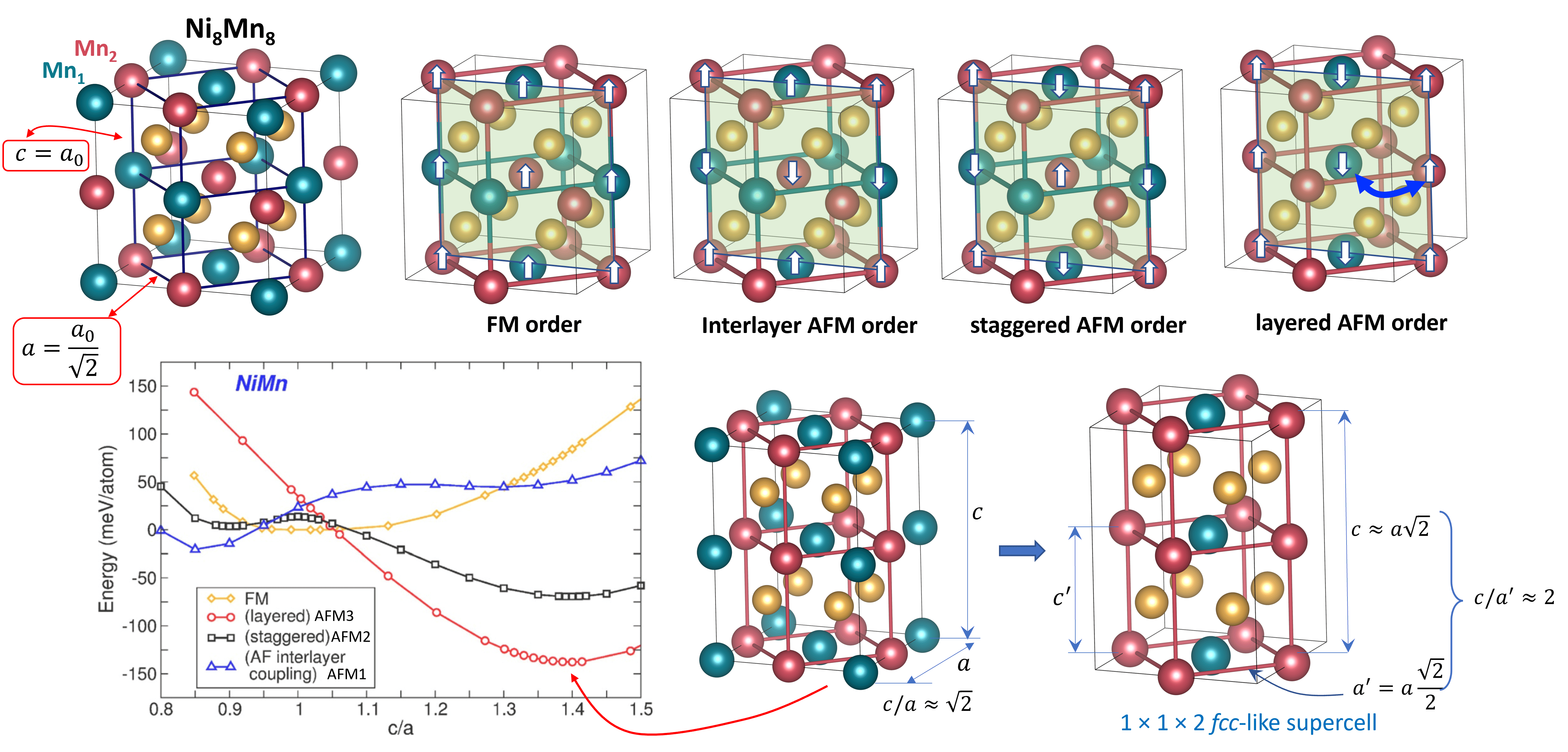}
    \caption{
      Energy difference $\Delta E$ as a function of tetragonal deformation $c/a$ for binary NiMn, obtained with the PBE functional. Results are shown for FM, interlayer AFM (AFM1), staggered AFM (AFM2),  and layered AFM (AFM3) orderings. The energy of each structure is given relative to the FM cubic phase ($c/a=1$).
      Ni, Mn$_1$, and Mn$_2$ atoms are shown in orange, red, and blue, respectively. The $E(c/a)$ curves are taken from Ref.~\cite{entel2018properties}.       
    }
    \label{fig_NiMn_energy}
\end{figure}

Let us  consider the impact of atomic ordering on the ground state of binary NiMn, which represents the end-point composition of the Ni--Mn--Ti phase diagram ($x=1$ in Ni$_2$Mn$_{1+x}$Ti$_{1-x}$). When Ti atoms are fully replaced by Mn, two types of Mn atoms occupying different sublattices emerge. From the 16-atom cubic cell, one can extract an eight-atom tetragonal cell with lattice constants $a$ and $c$ (see Fig.~\ref{fig_NiMn_energy}).
For the parent L$2_1$-derived structure, two antiferromagnetic configurations were examined: 
interlayer AFM coupling (AFM1) within the $ab$-plane, staggered AFM ordering (AFM2), and layered AFM ordering (AFM3) along the [001] direction. 
The corresponding energy profiles as a function of tetragonal deformation $c/a$ are shown in Fig.~\ref{fig_NiMn_energy}. 
The interlayer AFM1 solution is energetically unfavorable relative to the FM order, whereas the staggered AFM2 configuration exhibits a global energy minimum for the tetragonally distorted phase ($c/a \approx 1.41$).

If we swap one Mn--Mn pair in the eight-atom unit cell of the parent structure, a different type of ordering is obtained, allowing for layered AFM3 order along the [001] direction. 
This configuration reveals the largest energy difference between the FM cubic structure and the tetragonally distorted AFM3 structure ($\Delta E \approx 135$ meV/atom), as shown in Fig.~\ref{fig_NiMn_energy}. Notably, this AFM3 ordering is the most energetically favorable in binary NiMn.
The favorable tetragonal structure with $c/a \approx \sqrt{2}$ is shown in Fig.~\ref{fig_NiMn_energy}. 
A detailed analysis of the lattice constants reveals that this simple tetragonal structure can be described as a $1\times1\times2$ supercell, corresponding to the so-called \textit{fcc}-like phase ($c/a_{\mathrm{fcc}} \approx 1$). Thus, the DFT approach within the GGA-PBE approximation predicts the \textit{fcc}--\textit{bcc} phase transition in NiMn, which is consistent with experimental observations~\cite{adachi1985electron}.

\section{Results of the $r^2$SCAN functional}

In this section, we present the results obtained with the $r^2$SCAN functional and compare them with the SCAN results discussed in the main text. The $r^2$SCAN functional is a regularized-restored version of the original SCAN meta-GGA, which replaces the non-analytic switching function with smooth regular polynomials. This modification ensures stable numerical convergence while preserving 16 from 17 known exact constraints of the parent SCAN functional~\cite{furness2020}. Consequently, $r^2$SCAN is expected to provide results consistent with SCAN but with reduced sensitivity to the integration grid density.

\subsection{Tetragonality energy profiles}

\begin{figure}[htb]
    \centering
    \includegraphics[width=0.5\textwidth]{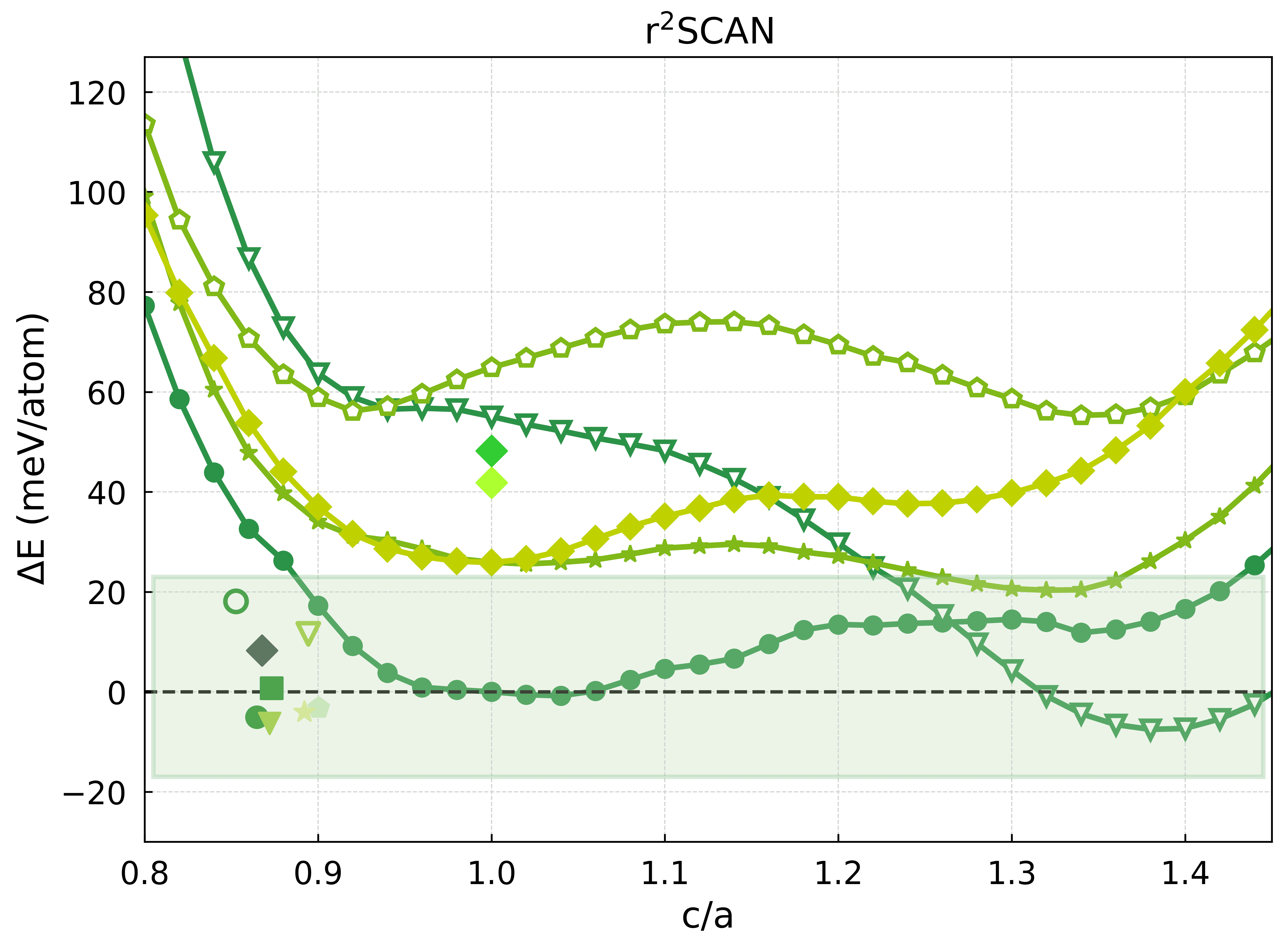}
    \caption{
        (Color online) Energy difference $\Delta E$ vs $c/a$ for Ni$_2$MnTi obtained with the $r^2$SCAN functional. Results include FM and AFM orderings in the L$2_1$ and L$2_1^a$ structures. Symbols represent nanotwinned $(n\overline{m})$ structures ($n=1,2,3$; $\overline{m}=1,2,3,4,5$) and the B2-SQS disordered structure with FM and AFM orderings. $\Delta E$ is referenced to the FM L$2_1$ phase. The results are qualitatively similar to those obtained with SCAN (see Sec. III A, Fig.~2(b) in the main text), but the energy profiles are smoother and the energy barrier for the L$2_1^a$ structure is smaller.
    }
    \label{fig_energy_r2scan}
\end{figure}

Figure~\ref{fig_energy_r2scan} shows the energy difference $\Delta E$ as a function of tetragonal deformation $c/a$ for the L$2_1$, L$2_1^a$, B2, and nanotwinned structures, calculated with the $r^2$SCAN functional. 
The results are qualitatively similar to those obtained with SCAN (Fig.~2b in the main text), but several quantitative differences are noteworthy.

\begin{itemize}

\item 
For the ideal L$2_1$ structure, $r^2$SCAN predicts an almost flat energy profile up to $c/a \approx 1.4$, similar to SCAN. The energy differences between the cubic and tetragonally distorted structures are small, typically in the range of 5--10~meV/atom. However, the $r^2$SCAN profiles appear smoother than those of SCAN, which is a direct consequence of the improved numerical stability of the regularized functional. This smoothness facilitates a more reliable identification of the energy minima and the assessment of the relative stability of competing phases.

\item
For the defective L$2_1^a$ structure, $r^2$SCAN predicts a tetragonal energy minimum at $c/a \approx 1.41$ (L$1_0^a$ phase), similar to SCAN. However, the energy barrier is significantly smaller: $\Delta E \approx 5$~meV/atom for $r^2$SCAN, compared to $\Delta E \approx 18$~meV/atom for SCAN. This reduction in the energy barrier further emphasizes the marginal stability of the cubic phase and the tendency toward tetragonal distortions in the defective structure.

\item
For the partially disordered B2 structure, $r^2$SCAN predicts an energy about 25~meV/atom higher than that of the cubic L$2_1$ structure, consistent with the SCAN result. This value is close to the thermal energy at room temperature ($\sim$25.8~meV/atom), which explains the experimental observation of the B2 structure under ambient conditions.

\item
For the nanotwinned structures, $r^2$SCAN predicts that all considered FM twins are energetically favorable, with $\Delta E$ relative to L$2_1$ ranging from $-18$ to $-3$~meV/atom, similar to SCAN. The energies of the twin structures are very close to that of the L$1_0^a$ structure, indicating clear competition between different structural motifs: nanotwins, L$2_1$, and L$1_0^a$.
\end{itemize}

\subsection{Comparison between SCAN and $r^2$SCAN}

Overall, the two functionals yield consistent results, with differences in $\Delta E$ of about 10~meV/atom. The most notable differences are:

\begin{itemize}
    \item The energy barrier between the L$2_1$ and L$1_0^{a}$ structures is smaller in $r^2$SCAN ($\Delta E \approx 5$~meV/atom) than in SCAN ($\Delta E \approx 18$~meV/atom).
    \item $r^2$SCAN yields slightly larger energy differences between the FM and AFM states in the L$2_1$ structure, as well as between the ordered FM L$2_1$ and the partially disordered FM B2 structures.
    \item The energy profiles obtained with $r^2$SCAN are smoother, reflecting the improved numerical stability of the regularized functional.
\end{itemize}

The observed differences between SCAN and $r^2$SCAN are small and do not alter the main conclusions of this work. 
The flat energy landscape predicted by both SCAN and $r^2$SCAN indicates that the system is poised at the verge of a structural instability, with multiple nearly degenerate states competing on the energy scale of a few meV/atom. 
This is precisely the condition required for the formation of strain glass, where nanoscale domains with different degrees of lattice distortion coexist.

The reduced energy barrier between the L$2_1$ and L$1_0^{a}$ structures predicted by $r^2$SCAN suggests that local tetragonal distortions can be easily stabilized by small variations in the local atomic environment, such as those present in the vicinity of antisite defects. 
This provides a natural mechanism for the formation of nanodomains with varying degrees of distortion, as observed experimentally by Ren \textit{et al.}~\cite{ren2025observation}.
Finally, the smoothness of the $r^2$SCAN energy profiles facilitates the identification of the competing structural motifs (nanotwins, L$2_1$, and L$1_0^a$) and their relative energies, which is essential for understanding the complex phase state of Ni$_2$MnTi.

\subsection{Magnetic moments from $r^2$SCAN}

\begin{figure}[b!]
    \centering
    \includegraphics[width=0.5\textwidth]{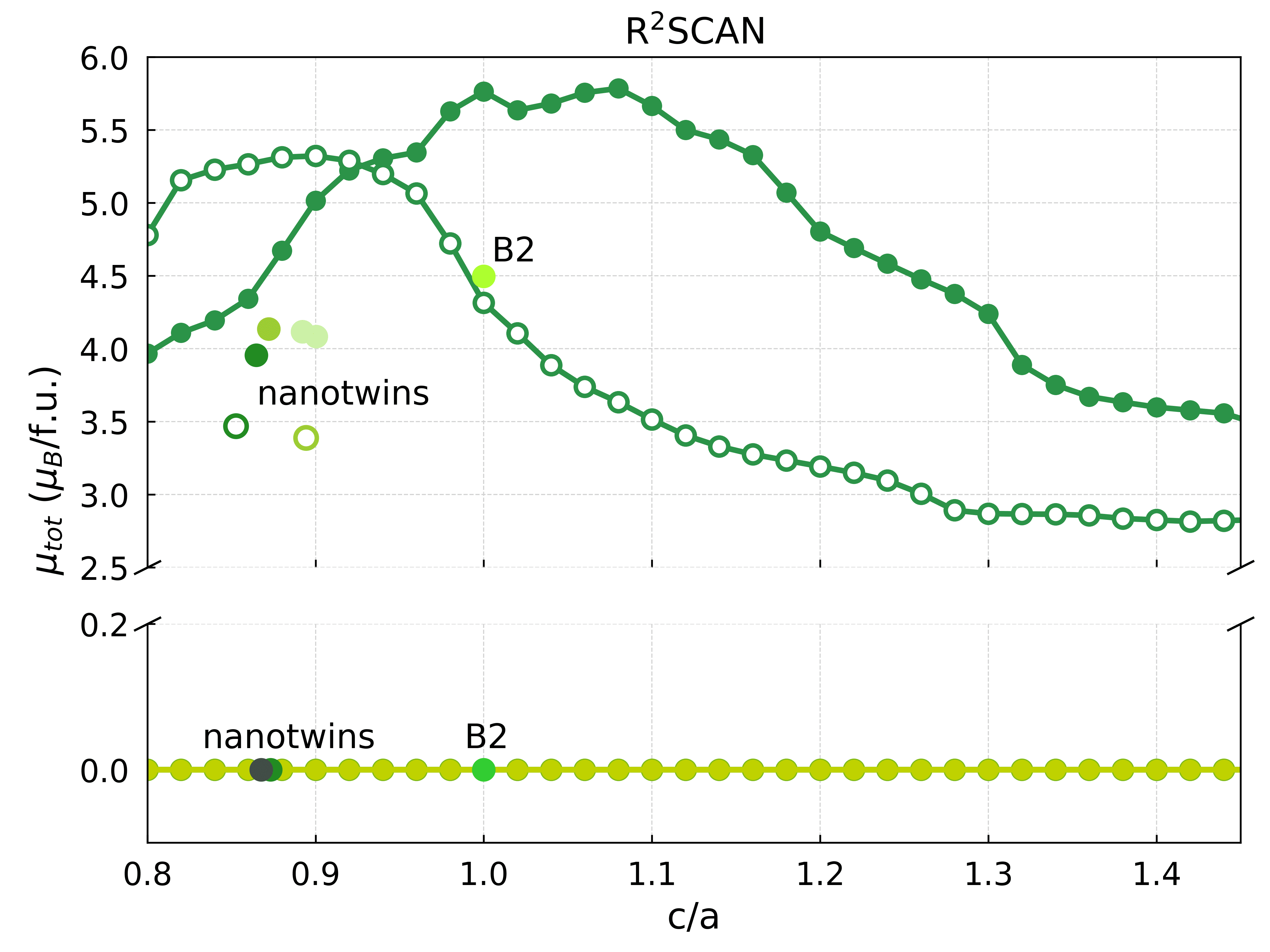}
    \caption{
      (Color online) Total magnetic moment $\mu_{\mathrm{tot}}$ as a function of tetragonal deformation $c/a$ of the cubic L$2_1$ structure calculated with $r^2$SCAN functional. 
        Symbols denote nanotwinned structures $(n\overline{m})$ and the partially disordered B2-type structure. 
        Results are shown for FM and different AFM orderings.
        }
    \label{fig_moments_r2scan}
\end{figure}

\begin{figure*}[b!]
    \centering
    \includegraphics[width=0.48\textwidth]{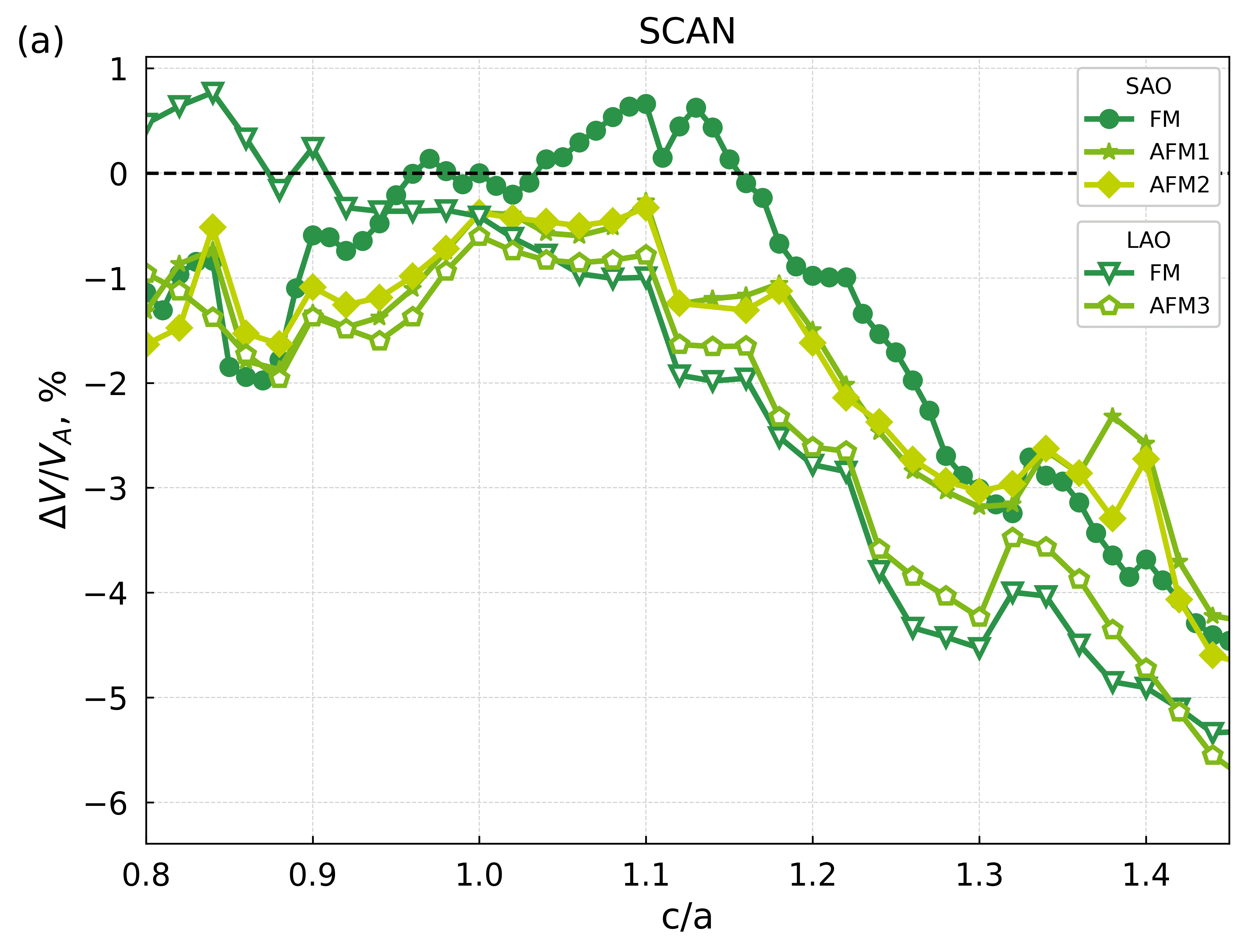}\hfill
    \includegraphics[width=0.48\textwidth]{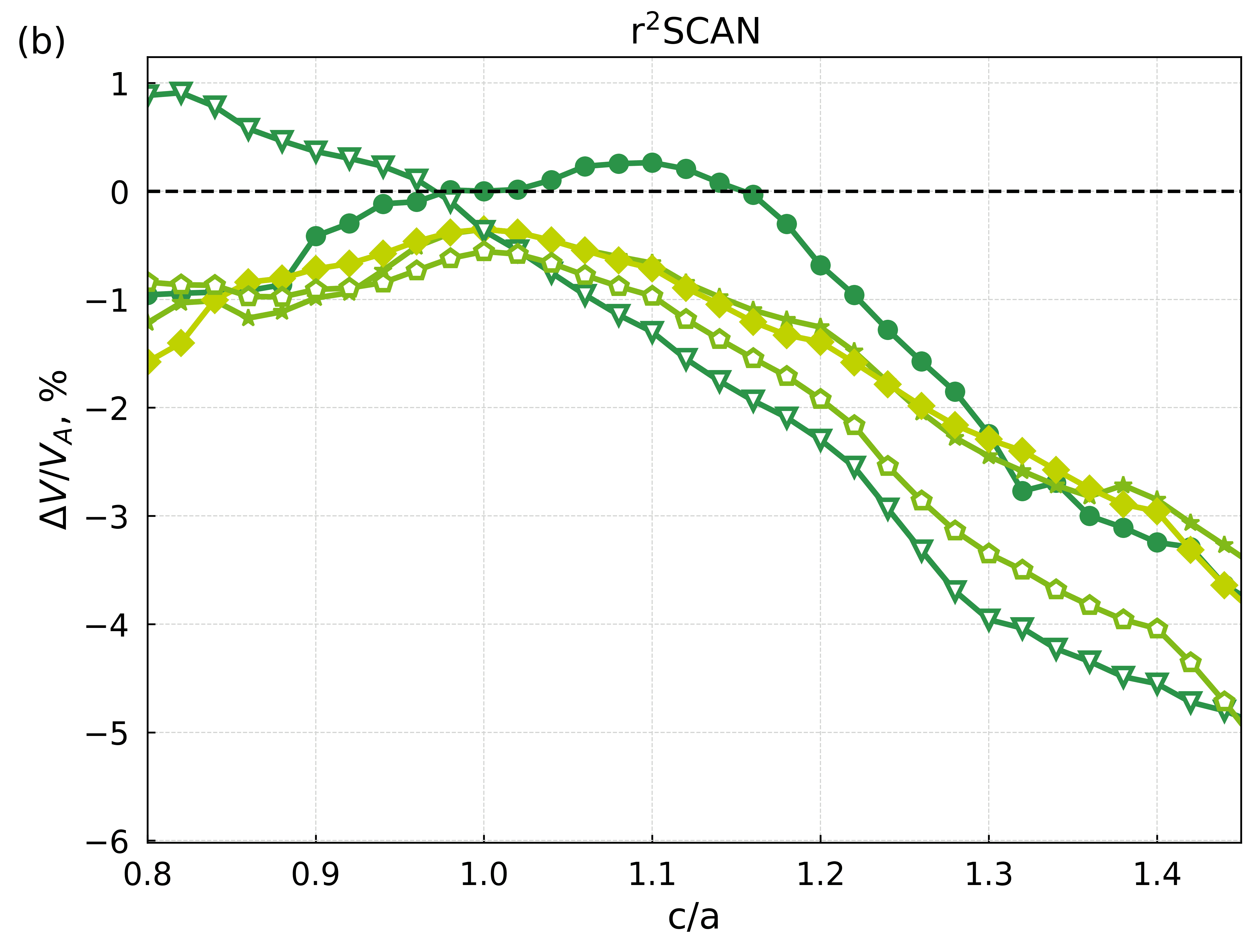}\\[0.5em]
    \includegraphics[width=0.48\textwidth]{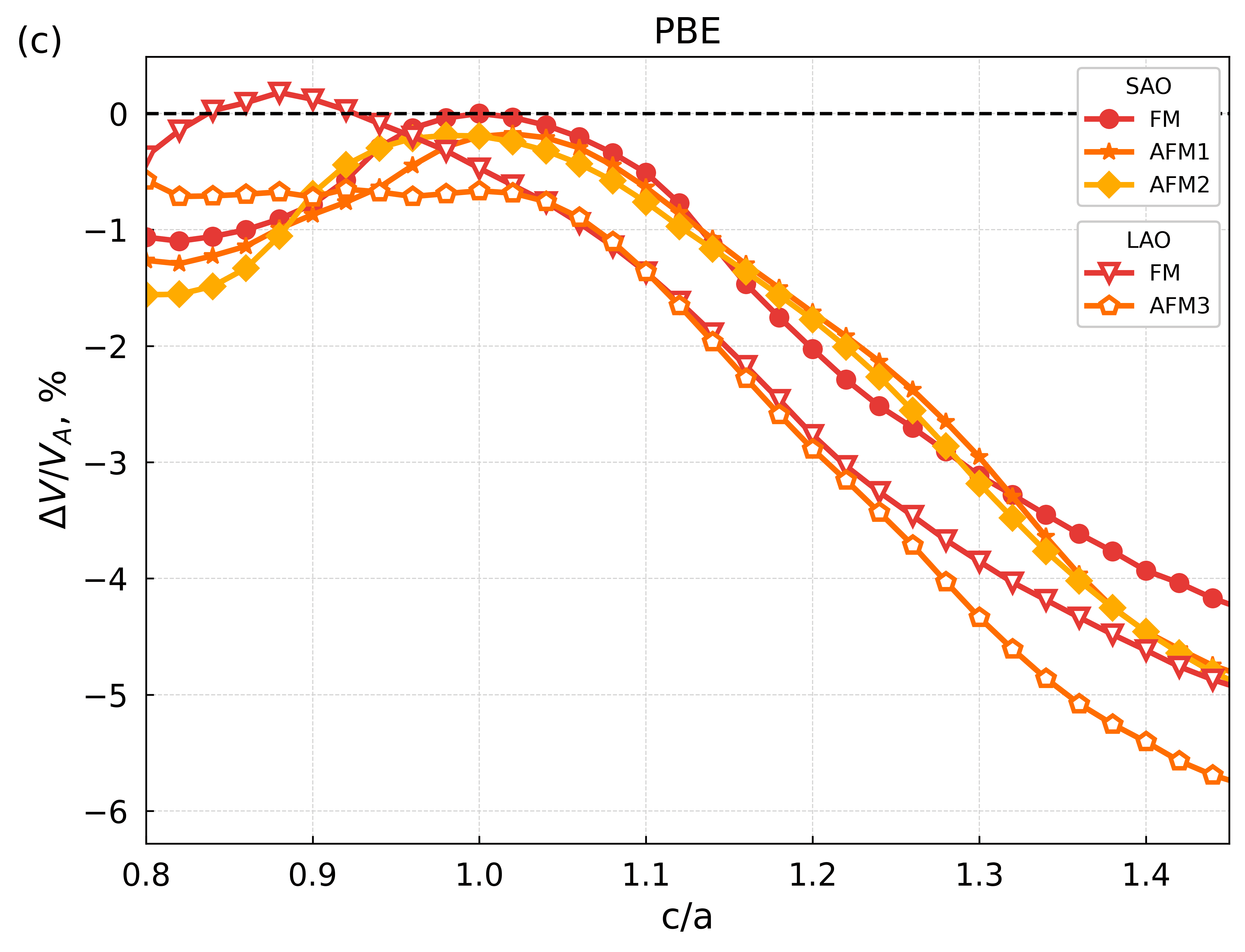}
    \caption{(Color online) Relative volume change $\Delta V/V_A$ as a function of
    tetragonal deformation $c/a$ for the cubic L$2_1$ structure of Ni$_2$MnTi.
    Results are shown for FM and AFM (AFM1 and AFM2) orderings in the L$2_1$
    and L$2_1^a$ structures, obtained with (a) SCAN, (b) $r^2$SCAN, and (c) PBE
    functionals. The horizontal dashed line marks $\Delta V/V_A = 0$.
    The vertical dashed line indicates the cubic phase $c/a = 1$.}
    \label{fig_volume_change}
\end{figure*}

Figure~\ref{fig_moments_r2scan} shows the total magnetic moment $\mu_{\mathrm{tot}}$ as a function of tetragonal deformation $c/a$ obtained with the $r^2$SCAN functional. 
The results are qualitatively similar to those of SCAN (see Sec. III A, Fig.~3 in the main text). 
In particular, $r^2$SCAN overestimates $\mu_{\mathrm{tot}}$ by approximately 1~--~1.5 $\mu_{\mathrm{B}}$ compared to PBE, consistent with the general tendency of meta-GGA functionals to enhance exchange splitting. 
The $\mu_{\mathrm{tot}}(c/a)$ profile is bell-shaped, with a maximum near $c/a = 1.0$--$1.1$ and a monotonic decrease for $c/a > 1.1$. 
The formation of nanotwins reduces $\mu_{\mathrm{tot}}$ by about 1 $\mu_{\mathrm{B}}$ relative to the FM L$2_1$ structure, similar to SCAN.

The corresponding relative volume change $\Delta V/V_A(c/a)$ is also shown in Fig.~\ref{fig_volume_change}. 
The $r^2$SCAN curves are smoother than those of SCAN, reflecting the improved numerical stability of the regularized functional~\cite{furness2020}. 
The peak value of $\Delta V/V_A$ is about $0.3\%$ at $c/a = 1.1$, slightly lower than the SCAN value ($0.6\%$). 
Overall, the $r^2$SCAN results confirm the main conclusions drawn from the SCAN calculations regarding the magnetic competition and its role in the formation of the cluster spin-glass state.

\section{Volume change as a function of tetragonal deformation}

In this section, we provide detailed data on the relative volume change $\Delta V/V_A$ as a function of tetragonal deformation $c/a$ for the cubic L$2_1$ structure of Ni$_2$MnTi.
Here, $V_A$ is the volume of the cubic austenitic phase ($c/a=1$), and $\Delta V = V_{c/a \neq 1} - V_A$ is the volume difference between the deformed and undeformed structures. 
These data complement the discussion of the magnetic moment evolution in the main text (see Sec.~III B).

Figure~\ref{fig_volume_change} presents $\Delta V/V_A(c/a)$ for the ferromagnetic (FM) and antiferromagnetic (AFM1, AFM2, and AFM3) configurations, obtained with (a) SCAN, (b) $r^2$SCAN, and (c) PBE functionals. 
For the SCAN functional [Fig.~\ref{fig_volume_change}(a)], the $\Delta V/V_A$ dependence is non-monotonic, characterized by a broad maximum.
Starting from approximately $-2\%$ at $c/a = 0.8$, $\Delta V/V_A$ increases, reaching a peak of about $0.6\%$ in the range $c/a = 1.05$--$1.15$, and then asymmetrically decreases to about $-4.5\%$ at $c/a = 1.4$. 
The $r^2$SCAN functional (Fig.~\ref{fig_volume_change}(b)) shows qualitatively similar behavior, except that the curves appear significantly smoother due to the numerical advantages of $r^2$SCAN over the original SCAN, which eliminates the non-analytic switching function responsible for numerical oscillations in total-energy calculations \cite{furness2020}. 
In both meta-GGA cases, the largest positive volume changes are observed for slightly tetragonally distorted structures ($1 < c/a < 1.14$), whose volumes exceed those of the cubic L$2_1$ phase. 
This correlates directly with the maximum values of the total magnetic moment $\mu_{\mathrm{tot}}$ observed in the same deformation range (see Sec. III D, Fig.~4 in the main text).
In contrast, the PBE functional (Fig.~\ref{fig_volume_change}(c)) demonstrates a smooth bell-shaped $\Delta V/V_A(c/a)$ profile. 
The volume of the FM austenitic phase ($c/a=1$) is maximal, and $\Delta V/V_A$ decreases monotonically with increasing tetragonal distortion. 
This behavior is consistent with the smooth bell-shaped $\mu_{\mathrm{tot}}(c/a)$ profile obtained with PBE (see Sec. III D, Fig.~4(c) in the main text).

It is worth noting that a key feature distinguishing meta-GGA from GGA is the non-monotonic volume behavior predicted by SCAN and $r^2$SCAN.
Specifically, a volume expansion observed in slightly distorted structures ($1 < c/a < 1.14$) is followed by a volume contraction at larger distortions. 
This behavior arises from the more accurate description of the exchange-correlation energy and its sensitivity to the electron density distribution under lattice deformation. 
The correlation between $\Delta V/V_A$ and $\mu_{\mathrm{tot}}$ provides further evidence that the magnetic and structural degrees of freedom are strongly coupled in Ni$_2$MnTi, which is ultimately responsible for the frustrated ground state and the emergence of the strain-spin dual-glass state.

\section{Decomposition energy calculations for Ni$_2$MnTi}

\begin{figure}[b!]
    \centering
    \includegraphics[width=0.48\textwidth]{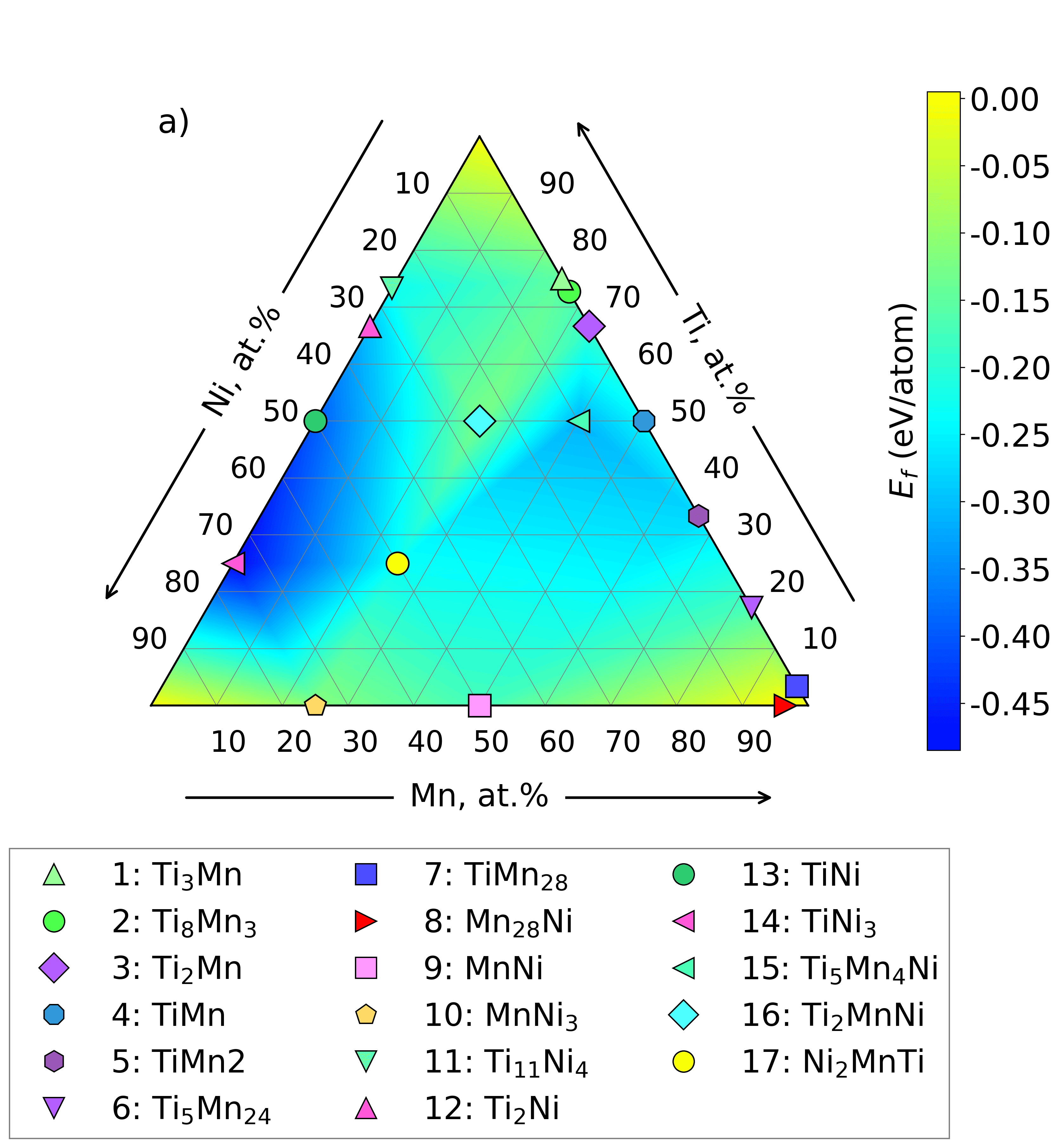}
     \includegraphics[width=0.48\textwidth]{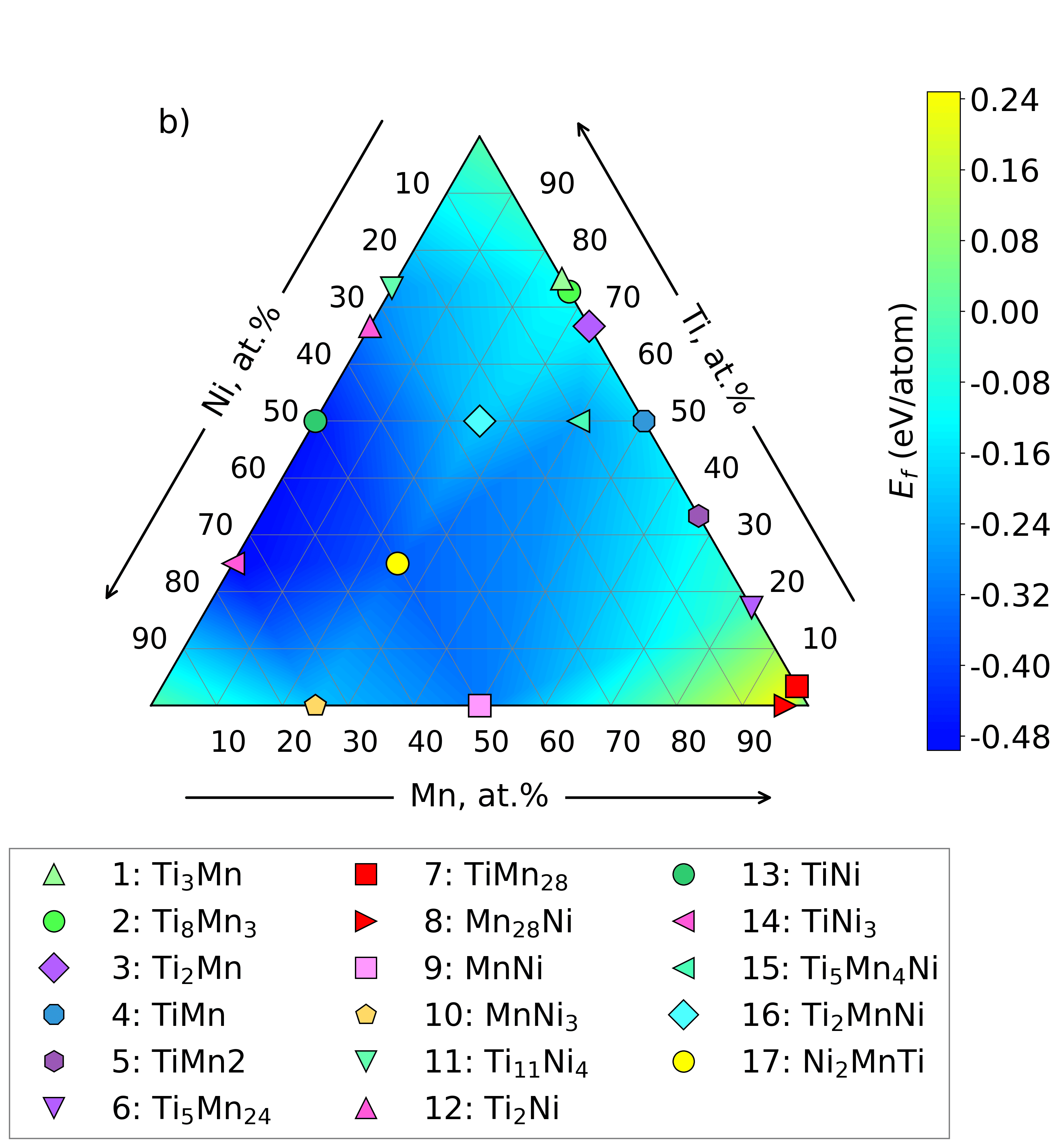}
    \caption{
        Ternary formation energy diagrams for the Ni--Mn--Ti system, calculated with (a) PBE and (b) SCAN functionals. 
        The diagrams show the formation energies $E_{\mathrm{f}}$ of 16 stable compounds (15 binary and 1 ternary intermetallic) taken from the Materials Project database~\cite{jain2013commentary}; only the crystal symmetries were adopted from the database, while all formation energies were recalculated in this work. 
        The formation energy of the cubic L$2_1$ Ni$_2$MnTi phase is additionally marked on each diagram. 
        Compositions with positive $E_{\mathrm{f}}$, i.e., thermodynamically unstable with respect to decomposition into pure elements at $T=0$~K, are highlighted in red. 
        For PBE (a), only Mn$_{28}$Ni exhibits a positive formation energy ($E_{\mathrm{f}} = 0.0252$~eV/atom). 
        For SCAN (b), two compounds exhibit positive formation energies: Mn$_{28}$Ni ($E_{\mathrm{f}} = 0.244$~eV/atom) and TiMn$_{28}$ ($E_{\mathrm{f}} = 0.217$~eV/atom). 
        These phases are therefore excluded from the subsequent decomposition analysis (Sec. III D in the main text).
    }
    \label{fig:ternary_formation_energy}
\end{figure}

To determine the relative stability of Ni$_2$MnTi over all possible phases, we calculated the decomposition energy $E_{\rm dec}$ for Ni$_2$MnTi with FM
L$2_1$ and L$1_0^a$ structures against the segregation into a mixture of two and three decomposed products. 
The referred products (15 binary and 1 ternary compounds) were taken from the Materials Project Database~\cite{jain2013commentary} in accordance with the ternary diagram for Ni-Mn-Ti system. For each compound, we calculated the total and formation energies using the PBE and SCAN functionals and found that two compounds (Mn$_{28}$Ni and Mn$_{28}$Ti) have positive (or small negative) formation energy and were omitted from the decomposition analysis. The referred products are listed in Tables~\ref{table_products}. 

To~investigate the decomposition trends,  all possible combinations of the stable reaction products (with $E_{\rm f} < 0$), including pure elements, were generated.  
The coefficients of the reaction components were obtained by a numerical solving an algebraic system of equations (reactions) with the positive stoichiometric coefficients. 
As a result, we found 111 possible decomposition reactions summarized in Table~\ref{table_reactions}.

\newpage

\begin{table}[h]
\caption{Calculated stable binary and ternary phases in the Ni--Mn--Ti system and their corresponding space groups, total energy $E_{\mathrm{tot}}$, and formation energy $E_{\mathrm{f}}$ (in eV/atom).
 All values of energy were calculated in this work using the PBE and SCAN functionals.
}
\centering
\begin{tabular}{lllcccc}
\hline \hline
\noalign{\vspace{0.2cm}} 
System & Formula & Space group & $E_{\rm tot}^{\rm PBE}$ & $E_{\rm f}^{\rm PBE}$ & $E_{\rm tot}^{\rm SCAN}$ & $E_{\rm f}^{\rm SCAN}$  \\
\noalign{\vspace{0.2cm}} 
\hline \hline
\noalign{\vspace{0.2cm}} 
\multirow{3}{*}{Pure elements} 
     & Ti              & $P6_3/mmc$ (No. 194)  &-7.81 &0 &-16.01 &0 \\
     & $\alpha$-Mn     & $I\bar{4}3m$ (No. 217) &-8.99 &0 &-18.44 &0 \\
  & Ni              & $Fm\bar{3}m$ (No. 225)  &-5.49 &0 &-16.19 &0 \\
  \midrule
\multirow{7}{*}{Ti--Mn} 
    & Ti$_3$Mn        & $P6_3/mmc$ (No. 194) &-8.25 &-0.15 &-16.73 &-0.11 \\
    & Ti$_8$Mn$_3$    & $P2_1/m$ (No. 11) &-8.29 &-0.16 &-16.79 &-0.12 \\
    & Ti$_2$Mn        & $Fd\bar{3}m$ (No. 227) &-8.39 &-0.19 &-16.95 &-0.13 \\
    & TiMn            & $P4/mmm$ (No. 123) &-8.65 &-0.25 &-17.41 &-0.18 \\
    & TiMn$_2$        & $P6_3/mmc$ (No. 194) &-8.87 &-0.28 &-17.75 &-0.12 \\
    & Ti$_5$Mn$_{24}$ & $I\bar{4}3m$ (No. 217) &-8.96 &-0.17 &-18.05 &-0.03 \\
    & TiMn$_{28}$     & $I\bar{4}3m$ (No. 217) &-9.01 & -0.06 &-18.14 &0.22 \\
\midrule
\multirow{3}{*}{Mn--Ni} 
    & Mn$_{28}$Ni     & $I\bar{4}3m$ (No. 217) &-8.87 &0.002 &-18.12 &0.24 \\
    & MnNi            & $P4/mmm$ (No. 123)   &-7.42 &-0.17 &-17.63 &-0.32 \\
    & MnNi$_3$        & $Pm\bar{3}m$ (No. 221)  &-6.48 &-0.11 &-16.97 &-0.22 \\
\midrule
\multirow{4}{*}{Ti--Ni} 
    & Ti$_{11}$Ni$_4$ & $Fd\bar{3}m$ (No. 227)  &-7.42 &-0.23 &-16.33 &-0.27 \\
    & Ti$_2$Ni        & $Fd\bar{3}m$ (No. 227)  &-7.34 &-0.30 &-16.38 &-0.31 \\
    & TiNi            & $Pm\bar{3}m$ (No. 221)  &-7.05 &-0.40 &-16.57 &-0.47 \\
    & TiNi$_3$        & $P6_3/mmc$ (No. 194)  &-6.55 &-0.48 &-16.64 &-0.49 \\
\midrule
\multirow{3}{*}{Ti--Mn--Ni}
         & Ti$_5$Mn$_4$Ni & $Fd\bar{3}m$ (No. 227)  &-8.36 & -0.31 &-17.27 &-0.26 \\
         & Ti$_2$MnNi & $Fm\bar{3}m$ (No. 225)  &-7.65 &-0.12 &-16.87 &-0.20 \\
         & Ni$_2$MnTi & $Fm\bar{3}m$ (No. 225)  &-7.18 &-0.23 &-17.07 &-0.36 \\ \hline
\bottomrule
\end{tabular}
\label{table_products}
\end{table}

\begin{longtable}{clclrrrr}
\caption{Possible decomposition reactions of FM cubic (L$2_1$) and tetragonal (L$1_0$) Ni$_2$MnTi into pure elements and stable binary and ternary compounds, together with the corresponding decomposition energies $E_{\mathrm{dec}}$ (meV/atom) calculated with the PBE and SCAN functionals. 
    Negative $E_{\mathrm{dec}}$ values indicate thermodynamic instability of Ni$_2$MnTi with respect to the given reaction channel.}
\label{tab:decomp}\\
\hline \hline
\noalign{\vspace{0.2cm}}
\multirow{2}{*}{\#} & \multirow{2}{*}{} & & \multirow{2}{*}{Reactions}
    & \multicolumn{2}{c}{$E_{\rm dec}^{\rm PBE}$} & \multicolumn{2}{c}{$E_{\rm dec}^{\rm SCAN}$} \\
\cmidrule(lr){5-6} \cmidrule(lr){7-8}
   & & & & L$2_1$-SAO & L$1_0$-LAO & L$2_1$-SAO & L$1_0$-LAO \\
\hline \hline
\noalign{\vspace{0.2cm}}
\endfirsthead

\hline \hline
\noalign{\vspace{0.2cm}}
\multirow{2}{*}{\#} & \multirow{2}{*}{} & & \multirow{2}{*}{Reactions}
    & \multicolumn{2}{c}{$E_{\rm dec}^{\rm PBE}$} & \multicolumn{2}{c}{$E_{\rm dec}^{\rm SCAN}$} \\
\cmidrule(lr){5-6} \cmidrule(lr){7-8}
   & & & & L$2_1$-SAO & L$1_0$-LAO & L$2_1$-SAO & L$1_0$-LAO \\
\hline \hline
\noalign{\vspace{0.2cm}}
\endhead

\midrule
\multicolumn{8}{r}{\small\itshape continued on next page}\\
\endfoot

\bottomrule
\endlastfoot
1	&	Ni$_2$MnTi & $\rightarrow$ & 2 Ni + TiMn	&	-110.05	&	-186.60	&	-262.22	&	-279.68	\\
2	&	Ni$_2$MnTi & $\rightarrow$ & NiMn + TiNi	&	53.81	&	-22.73	&	41.15	&	23.70	\\
3	&	2 Ni$_2$MnTi & $\rightarrow$ & MnNi$_3$ + Ti$_2$MnNi	&	-115.27	&	-191.81	&	-142.86	&	-160.31	\\
4	&	3 Ni$_2$MnTi & $\rightarrow$ & 2 MnNi$_3$ + Ti$_3$Mn	&	-108.75	&	-185.29	&	-170.82	&	-188.28	\\
5	&	Ni$_2$MnTi & $\rightarrow$ & Ti + Mn + 2 Ni	&	-233.67	&	-310.21	&	-351.86	&	-369.32	\\
6	&	3 Ni$_2$MnTi & $\rightarrow$ & 3 Ti + Mn + 2 MnNi$_3$	&	-158.82	&	-235.37	&	-208.34	&	-225.80	\\
7	&	3 Ni$_2$MnTi & $\rightarrow$ & Ti + 3 Mn + 2 TiNi$_3$	&	87.70	&	11.15	&	-23.01	&	-40.46	\\
8	&	Ni$_2$MnTi & $\rightarrow$ & Ti + Ni + NiMn	&	-146.43	&	-222.98	&	-193.77	&	-211.23	\\
9	&	2 Ni$_2$MnTi & $\rightarrow$ & Ti + 4 Ni + Mn$_2$Ti	&	-129.62	&	-206.17	&	-306.64	&	-324.09	\\
10	&	24 Ni$_2$MnTi & $\rightarrow$ & 19 Ti + 48 Ni + Ti$_5$Mn$_{24}$	&	-182.08	&	-258.62	&	-343.10	&	-360.56	\\
11	&	2 Ni$_2$MnTi & $\rightarrow$ & 2 Ti + NiMn + MnNi$_3$	&	-133.91	&	-210.46	&	-165.18	&	-182.64	\\
12	&	3 Ni$_2$MnTi & $\rightarrow$ & 2 Ti + 3 NiMn + TiNi$_3$	&	14.25	&	-62.29	&	-29.35	&	-46.80	\\
13	&	6 Ni$_2$MnTi & $\rightarrow$ & 5 Ti + 4 MnNi$_3$ + Mn$_2$Ti	&	-124.14	&	-200.68	&	-193.27	&	-210.73	\\
14	&	3 Ni$_2$MnTi & $\rightarrow$ & Ti + 2 MnNi$_3$ + Ti$_2$Mn	&	-112.06	&	-188.61	&	-175.42	&	-192.87	\\
15	&	11 Ni$_2$MnTi & $\rightarrow$ & 6 Ti + 7 MnNi$_3$ + Ti$_5$Mn$_4$Ni	&	-91.55	&	-168.10	&	-154.86	&	-172.32	\\
16	&	72 Ni$_2$MnTi & $\rightarrow$ & 67 Ti + 48 MnNi$_3$ +  Ti$_5$Mn$_{24}$	&	-141.62	&	-218.17	&	-205.42	&	-222.88	\\
17	&	9 Ni$_2$MnTi & $\rightarrow$ & Ti + 6 MnNi$_3$ + Ti$_8$Mn$_3$	&	-110.34	&	-186.89	&	-172.97	&	-190.43	\\
18	&	3 Ni$_2$MnTi & $\rightarrow$ & 2 Ti + 2 MnNi$_3$ + TiMn	&	-117.61	&	-194.16	&	-178.46	&	-195.92	\\
19	&	24 Ni$_2$MnTi & $\rightarrow$ & 3 Ti +  Ti$_5$Mn$_{24}$ + 16 TiNi$_3$	&	139.29	&	62.74	&	-14.25	&	-31.71	\\
20	&	2 Ni$_2$MnTi & $\rightarrow$ & Mn + 4 Ni + Ti$_2$Mn	&	-163.53	&	-240.07	&	-302.47	&	-319.93	\\
21	&	2 Ni$_2$MnTi & $\rightarrow$ & Mn + 3 Ni + Ti$_2$MnNi	&	-171.40	&	-247.95	&	-250.49	&	-267.95	\\
22	&	2 Ni$_2$MnTi & $\rightarrow$ & 2 Mn + 3 Ni + Ti$_2$Ni	&	-121.42	&	-197.97	&	-234.56	&	-252.01	\\
23	&	5 Ni$_2$MnTi & $\rightarrow$ & Mn + 9 Ni + Ti$_5$Mn$_4$Ni	&	-78.19	&	-154.74	&	-219.84	&	-237.30	\\
24	&	8 Ni$_2$MnTi & $\rightarrow$ & 5 Mn + 16 Ni + Ti$_8$Mn$_3$	&	-179.12	&	-255.67	&	-312.07	&	-329.53	\\
25	&	11 Ni$_2$MnTi & $\rightarrow$ & 11 Mn + 18 Ni + Ti$_{11}$Ni$_4$	&	-154.89	&	-231.44	&	-258.93	&	-276.38	\\
26	&	Ni$_2$MnTi & $\rightarrow$ & Mn + Ni + TiNi	&	-33.42	&	-109.97	&	-116.93	&	-134.39	\\
27	&	3 Ni$_2$MnTi & $\rightarrow$ & 2 Mn + 6 Ni + Ti$_3$Mn	&	-183.59	&	-260.14	&	-314.34	&	-331.79	\\
28	&	2 Ni$_2$MnTi & $\rightarrow$ & Mn + MnNi$_3$ + Ti$_2$Ni	&	-65.29	&	-141.83	&	-126.92	&	-144.37	\\
29	&	11 Ni$_2$MnTi & $\rightarrow$ & 5 Mn + 6 MnNi$_3$ + Ti$_{11}$Ni$_4$	&	-93.65	&	-170.20	&	-141.50	&	-158.96	\\
30	&	3 Ni$_2$MnTi & $\rightarrow$ & 2 Mn + MnNi$_3$ + 3 TiNi	&	4.00	&	-72.55	&	-45.17	&	-62.63	\\
31	&	3 Ni$_2$MnTi & $\rightarrow$ & Mn + Mn$_2$Ti + 2 TiNi$_3$	&	157.06	&	80.52	&	7.14	&	-10.31	\\
32	&	6 Ni$_2$MnTi & $\rightarrow$ & 5 Mn + Ti$_2$Mn + 4 TiNi$_3$	&	111.08	&	34.53	&	-6.54	&	-24.00	\\
33	&	5 Ni$_2$MnTi & $\rightarrow$ & 4 Mn + Ti$_2$MnNi + 3 TiNi$_3$	&	80.47	&	3.92	&	-15.35	&	-32.80	\\
34	&	5 Ni$_2$MnTi & $\rightarrow$ & 5 Mn + Ti$_2$Ni + 3 TiNi$_3$	&	100.46	&	23.92	&	-8.97	&	-26.43	\\
35	&	14 Ni$_2$MnTi & $\rightarrow$ & 10 Mn + Ti$_5$Mn$_4$Ni + 9 TiNi$_3$	&	131.75	&	55.20	&	12.40	&	-5.06	\\
36	&	24 Ni$_2$MnTi & $\rightarrow$ & 21 Mn + Ti$_8$Mn$_3$ + 16 TiNi$_3$	&	105.88	&	29.33	&	-9.74	&	-27.20	\\
37	&	29 Ni$_2$MnTi & $\rightarrow$ & 29 Mn + Ti$_{11}$Ni$_4$ + 18 TiNi$_3$	&	95.42	&	18.87	&	-10.44	&	-27.89	\\
38	&	3 Ni$_2$MnTi & $\rightarrow$ & 2 Mn + TiMn + 2 TiNi$_3$	&	128.91	&	52.36	&	6.87	&	-10.58	\\
39	&	2 Ni$_2$MnTi & $\rightarrow$ & 2 Mn + TiNi + TiNi$_3$	&	107.48	&	30.93	&	12.24	&	-5.21	\\
40	&	9 Ni$_2$MnTi & $\rightarrow$ & 8 Mn + 6 TiNi$_3$ + Ti$_3$Mn	&	104.39	&	27.84	&	-10.50	&	-27.96	\\
41	&	2 Ni$_2$MnTi & $\rightarrow$ & 3 Ni + NiMn + Ti$_2$Mn	&	-119.91	&	-196.46	&	-223.43	&	-240.89	\\
42	&	2 Ni$_2$MnTi & $\rightarrow$ & 2 Ni + NiMn + Ti$_2$MnNi	&	-127.78	&	-204.33	&	-171.45	&	-188.91	\\
43	&	2 Ni$_2$MnTi & $\rightarrow$ & Ni + 2 NiMn + Ti$_2$Ni	&	-34.18	&	-110.73	&	-76.47	&	-93.93	\\
44	&	5 Ni$_2$MnTi & $\rightarrow$ & 8 Ni + NiMn + Ti$_5$Mn$_4$Ni	&	-60.74	&	-137.29	&	-188.23	&	-205.68	\\
45	&	8 Ni$_2$MnTi & $\rightarrow$ & 11 Ni + 5 NiMn + Ti$_8$Mn$_3$	&	-124.60	&	-201.15	&	-213.27	&	-230.72	\\
46	&	11 Ni$_2$MnTi & $\rightarrow$ & 7 Ni + 11 NiMn + Ti$_{11}$Ni$_4$	&	-67.65	&	-144.20	&	-100.84	&	-118.30	\\
47	&	3 Ni$_2$MnTi & $\rightarrow$ & 4 Ni + 2 NiMn + Ti$_3$Mn	&	-125.43	&	-201.98	&	-208.95	&	-226.40	\\
48	&	2 Ni$_2$MnTi & $\rightarrow$ & Ni + MnNi$_3$ + Ti$_2$Mn	&	-107.39	&	-183.94	&	-194.83	&	-212.29	\\
49	&	5 Ni$_2$MnTi & $\rightarrow$ & 6 Ni + MnNi$_3$ + Ti$_5$Mn$_4$Ni	&	-55.74	&	-132.28	&	-176.79	&	-194.25	\\
50	&	8 Ni$_2$MnTi & $\rightarrow$ & Ni + 5 MnNi$_3$ + Ti$_8$Mn$_3$	&	-108.96	&	-185.50	&	-177.52	&	-194.98	\\
51	&	3 Ni$_2$MnTi & $\rightarrow$ & 6 Ni + Mn$_2$Ti + Ti$_2$Mn	&	-117.54	&	-194.09	&	-288.79	&	-306.24	\\
52	&	3 Ni$_2$MnTi & $\rightarrow$ & 5 Ni + Mn$_2$Ti + Ti$_2$MnNi	&	-122.79	&	-199.34	&	-254.13	&	-271.59	\\
53	&	4 Ni$_2$MnTi & $\rightarrow$ & 7 Ni + 2 Mn$_2$Ti + Ti$_2$Ni	&	-73.50	&	-150.04	&	-247.98	&	-265.44	\\
54	&	6 Ni$_2$MnTi & $\rightarrow$ & 11 Ni + Mn$_2$Ti + Ti$_5$Mn$_4$Ni	&	-69.42	&	-145.97	&	-226.77	&	-244.23	\\
55	&	13 Ni$_2$MnTi & $\rightarrow$ & 26 Ni + 5 Mn$_2$Ti + Ti$_8$Mn$_3$	&	-120.07	&	-196.61	&	-292.59	&	-310.04	\\
56	&	22 Ni$_2$MnTi & $\rightarrow$ & 40 Ni + 11 Mn$_2$Ti + Ti$_{11}$Ni$_4$	&	-90.23	&	-166.78	&	-260.17	&	-277.63	\\
57	&	2 Ni$_2$MnTi & $\rightarrow$ & 3 Ni + Mn$_2$Ti + TiNi	&	-29.50	&	-106.05	&	-189.17	&	-206.63	\\
58	&	2 Ni$_2$MnTi & $\rightarrow$ & Ni + Mn$_2$Ti + TiNi$_3$	&	111.40	&	34.86	&	-59.99	&	-77.45	\\
59	&	5 Ni$_2$MnTi & $\rightarrow$ & 10 Ni + 2 Mn$_2$Ti + Ti$_3$Mn	&	-120.38	&	-196.93	&	-293.17	&	-310.62	\\
60	&	43 Ni$_2$MnTi & $\rightarrow$ & 86 Ni + 19 Ti$_2$Mn +  Ti$_5$Mn$_{24}$	&	-142.89	&	-219.44	&	-303.33	&	-320.78	\\
61	&	43 Ni$_2$MnTi & $\rightarrow$ & 67 Ni + 19 Ti$_2$MnNi +  Ti$_5$Mn$_{24}$	&	-149.85	&	-226.40	&	-257.39	&	-274.85	\\
62	&	48 Ni$_2$MnTi & $\rightarrow$ & 77 Ni + 19 Ti$_2$Ni + 2  Ti$_5$Mn$_{24}$	&	-93.22	&	-169.76	&	-250.24	&	-267.69	\\
63	&	100 Ni$_2$MnTi & $\rightarrow$ & 181 Ni + 19 Ti$_5$Mn$_4$Ni +  Ti$_5$Mn$_{24}$	&	-73.58	&	-150.13	&	-224.34	&	-241.80	\\
64	&	177 Ni$_2$MnTi & $\rightarrow$ & 354 Ni + 5  Ti$_5$Mn$_{24}$ + 19 Ti$_8$Mn$_3$	&	-151.85	&	-228.40	&	-311.75	&	-329.21	\\
65	&	264 Ni$_2$MnTi & $\rightarrow$ & 452 Ni +  11 Ti$_5$Mn$_{24}$ + 19 Ti$_{11}$Ni$_4$	&	-119.71	&	-196.26	&	-269.53	&	-286.99	\\
66	&	24 Ni$_2$MnTi & $\rightarrow$ & 29 Ni +  Ti$_5$Mn$_{24}$ + 19 TiNi	&	-23.55	&	-100.10	&	-157.12	&	-174.57	\\
67	&	67 Ni$_2$MnTi & $\rightarrow$ & 134 Ni + 2  Ti$_5$Mn$_{24}$ + 19 Ti$_3$Mn	&	-154.11	&	-230.65	&	-313.66	&	-331.12	\\
68	&	4 Ni$_2$MnTi & $\rightarrow$ & 3 NiMn + MnNi$_3$ + 2 Ti$_2$Ni	&	-27.92	&	-104.47	&	-62.17	&	-79.63	\\
69	&	22 Ni$_2$MnTi & $\rightarrow$ & 15 NiMn + 7 MnNi$_3$ + 2 Ti$_{11}$Ni$_4$	&	-59.69	&	-136.24	&	-82.64	&	-100.10	\\
70	&	5 Ni$_2$MnTi & $\rightarrow$ & NiMn + 2 Mn$_2$Ti + 3 TiNi$_3$	&	156.25	&	79.70	&	11.91	&	-5.55	\\
71	&	7 Ni$_2$MnTi & $\rightarrow$ & 5 NiMn + 2 Ti$_2$Mn + 3 TiNi$_3$	&	75.32	&	-1.23	&	0.69	&	-16.77	\\
72	&	3 Ni$_2$MnTi & $\rightarrow$ & 2 NiMn + Ti$_2$MnNi + TiNi$_3$	&	26.68	&	-49.86	&	-14.46	&	-31.92	\\
73	&	5 Ni$_2$MnTi & $\rightarrow$ & 5 NiMn + 2 Ti$_2$Ni + TiNi$_3$	&	39.78	&	-36.77	&	-1.27	&	-18.73	\\
74	&	9 Ni$_2$MnTi & $\rightarrow$ & 5 NiMn + Ti$_5$Mn$_4$Ni + 4 TiNi$_3$	&	115.42	&	38.87	&	28.54	&	11.09	\\
75	&	27 Ni$_2$MnTi & $\rightarrow$ & 2NiMn + 2 Ti$_8$Mn$_3$ + 11 TiNi$_3$	&	62.90	&	-13.65	&	-4.36	&	-21.81	\\
76	&	29 Ni$_2$MnTi & $\rightarrow$ & 29 NiMn + 2 Ti$_{11}$Ni$_4$ + 7 TiNi$_3$	&	29.69	&	-46.86	&	-4.20	&	-21.66	\\
77	&	2 Ni$_2$MnTi & $\rightarrow$ & NiMn + TiMn + TiNi$_3$	&	112.79	&	36.24	&	18.64	&	1.19	\\
78	&	5 Ni$_2$MnTi & $\rightarrow$ & 4 NiMn + 2 TiNi$_3$ + Ti$_3$Mn	&	58.99	&	-17.56	&	-5.56	&	-23.02	\\
79	&	13 Ni$_2$MnTi & $\rightarrow$ & 7 MnNi$_3$ + 3 Mn$_2$Ti + 5 Ti$_2$Ni	&	-38.85	&	-115.40	&	-124.84	&	-142.29	\\
80	&	14 Ni$_2$MnTi & $\rightarrow$ & 8 MnNi$_3$ + 3 Mn$_2$Ti + Ti$_{11}$Ni$_4$	&	-63.03	&	-139.57	&	-136.44	&	-153.90	\\
81	&	7 Ni$_2$MnTi & $\rightarrow$ & 3 MnNi$_3$ + 2 Mn$_2$Ti + 5 TiNi	&	16.93	&	-59.61	&	-65.95	&	-83.41	\\
82	&	9 Ni$_2$MnTi & $\rightarrow$ & MnNi$_3$ + 4 Mn$_2$Ti + 5 TiNi$_3$	&	139.10	&	62.55	&	-13.70	&	-31.15	\\
83	&	8 Ni$_2$MnTi & $\rightarrow$ & 5 MnNi$_3$ + 3 Ti$_2$Mn + Ti$_2$Ni	&	-82.83	&	-159.38	&	-150.95	&	-168.40	\\
84	&	4Ni$_2$MnTi & $\rightarrow$ & 26 MnNi$_3$ + 15 Ti$_2$Mn + Ti$_{11}$Ni$_4$	&	-90.02	&	-166.56	&	-154.27	&	-171.73	\\
85	&	5 Ni$_2$MnTi & $\rightarrow$ & 3 MnNi$_3$ + 2 Ti$_2$Mn + TiNi	&	-70.15	&	-146.69	&	-136.20	&	-153.66	\\
86	&	9 Ni$_2$MnTi & $\rightarrow$ & 5 MnNi$_3$ + 4 Ti$_2$Mn + TiNi$_3$	&	-55.39	&	-131.93	&	-133.55	&	-151.01	\\
87	&	9 Ni$_2$MnTi & $\rightarrow$ & 5 MnNi$_3$ + 2 Ti$_2$Ni + Ti$_5$Mn$_4$Ni	&	-35.03	&	-111.58	&	-106.78	&	-124.24	\\
88	&	149 Ni$_2$MnTi & $\rightarrow$ & 77 MnNi$_3$ + 67 Ti$_2$Ni + 3  Ti$_5$Mn$_{24}$	&	-49.77	&	-126.32	&	-130.88	&	-148.34	\\
89	&	26 Ni$_2$MnTi & $\rightarrow$ & 17 MnNi$_3$ + Ti$_2$Ni + 3 Ti$_8$Mn$_3$	&	-101.28	&	-177.83	&	-165.35	&	-182.81	\\
90	&	7 Ni$_2$MnTi & $\rightarrow$ & 4 MnNi$_3$ + 2 Ti$_2$Ni + 3 TiMn	&	-52.39	&	-128.94	&	-123.40	&	-140.85	\\
91	&	47 Ni$_2$MnTi & $\rightarrow$ & 27 MnNi$_3$ + 5 Ti$_5$Mn$_4$Ni + 2 Ti$_{11}$Ni$_4$	&	-49.60	&	-126.14	&	-114.47	&	-131.93	\\
92	&	8 Ni$_2$MnTi & $\rightarrow$ & 4 MnNi$_3$ + Ti$_5$Mn$_4$Ni + 3 TiNi	&	-5.27	&	-81.81	&	-73.61	&	-91.07	\\
93	&	13 Ni$_2$MnTi & $\rightarrow$ & 5 MnNi$_3$ + 2 Ti$_5$Mn$_4$Ni + 3 TiNi$_3$	&	40.35	&	-36.19	&	-53.68	&	-71.13	\\
94	&	812 Ni$_2$MnTi & $\rightarrow$ & 452 MnNi$_3$ + 15  Ti$_5$Mn$_{24}$ + 67 Ti$_{11}$Ni$_4$	&	-76.80	&	-153.35	&	-143.79	&	-161.25	\\
95	&	77 Ni$_2$MnTi & $\rightarrow$ & 29 MnNi$_3$ + 2  Ti$_5$Mn$_{24}$ + 67 TiNi	&	15.01	&	-61.53	&	-60.91	&	-78.36	\\
96	&	131 Ni$_2$MnTi & $\rightarrow$ & 86 MnNi$_3$ + 15 Ti$_8$Mn$_3$ + Ti$_{11}$Ni$_4$	&	-103.39	&	-179.93	&	-166.28	&	-183.74	\\
97	&	17 Ni$_2$MnTi & $\rightarrow$ & 11 MnNi$_3$ + 2 Ti$_8$Mn$_3$ + TiNi	&	-97.91	&	-174.46	&	-161.29	&	-178.75	\\
98	&	33 Ni$_2$MnTi & $\rightarrow$ & 21 MnNi$_3$ + 4 Ti$_8$Mn$_3$ + TiNi$_3$	&	-94.73	&	-171.27	&	-161.33	&	-178.79	\\
99	&	37 Ni$_2$MnTi & $\rightarrow$ & 22 MnNi$_3$ + 2 Ti$_{11}$Ni$_4$ + 15 TiMn	&	-69.96	&	-146.50	&	-132.26	&	-149.72	\\
100	&	2 Ni$_2$MnTi & $\rightarrow$ & MnNi$_3$ + TiMn + TiNi	&	-15.60	&	-92.15	&	-81.94	&	-99.40	\\
101	&	3 Ni$_2$MnTi & $\rightarrow$ & MnNi$_3$ + 2 TiMn + TiNi$_3$	&	46.85	&	-29.70	&	-55.91	&	-73.37	\\
102	&	42 Ni$_2$MnTi & $\rightarrow$ & 9 Mn$_2$Ti +  Ti$_5$Mn$_{24}$ + 28 TiNi$_3$	&	161.77	&	85.22	&	1.38	&	-16.08	\\
103	&	129 Ni$_2$MnTi & $\rightarrow$ & 9 Ti$_2$Mn + 5  Ti$_5$Mn$_{24}$ + 86 TiNi$_3$	&	145.48	&	68.93	&	-7.97	&	-25.42	\\
104	&	105 Ni$_2$MnTi & $\rightarrow$ & 9 Ti$_2$MnNi + 4  Ti$_5$Mn$_{24}$ + 67 TiNi$_3$	&	131.77	&	55.22	&	-11.72	&	-29.17	\\
105	&	120 Ni$_2$MnTi & $\rightarrow$ & 9 Ti$_2$Ni + 5  Ti$_5$Mn$_{24}$ + 77 TiNi$_3$	&	144.07	&	67.53	&	-8.98	&	-26.44	\\
106	&	276 Ni$_2$MnTi & $\rightarrow$ & 9 Ti$_5$Mn$_4$Ni + 10  Ti$_5$Mn$_{24}$ + 181 TiNi$_3$	&	152.67	&	76.12	&	0.77	&	-16.68	\\
107	&	177 Ni$_2$MnTi & $\rightarrow$ & 7  Ti$_5$Mn$_{24}$ + 3 Ti$_8$Mn$_3$ + 118 TiNi$_3$	&	144.06	&	67.51	&	-9.30	&	-26.76	\\
108	&	696 Ni$_2$MnTi & $\rightarrow$ & 29  Ti$_5$Mn$_{24}$ + 9 Ti$_{11}$Ni$_4$ + 452 TiNi$_3$	&	142.18	&	65.63	&	-9.53	&	-26.99	\\
109	&	57 Ni$_2$MnTi & $\rightarrow$ & 2  Ti$_5$Mn$_{24}$ + 9 TiMn + 38 TiNi$_3$	&	150.66	&	74.11	&	-1.48	&	-18.93	\\
110	&	48 Ni$_2$MnTi & $\rightarrow$ & 2  Ti$_5$Mn$_{24}$ + 9 TiNi + 29 TiNi$_3$	&	146.70	&	70.16	&	-1.03	&	-18.49	\\
111	&	201 Ni$_2$MnTi & $\rightarrow$ & 8  Ti$_5$Mn$_{24}$ + 134 TiNi$_3$ + 9 Ti$_3$Mn	&	143.70	&	67.16	&	-9.60	&	-27.06	\\
   \label{table_reactions}
\end{longtable}

\section{Phonon stability and dynamic evidence}

\vspace{-0.8cm}
\begin{figure*}[h!]
    \centering
\includegraphics[width=0.53\textwidth]{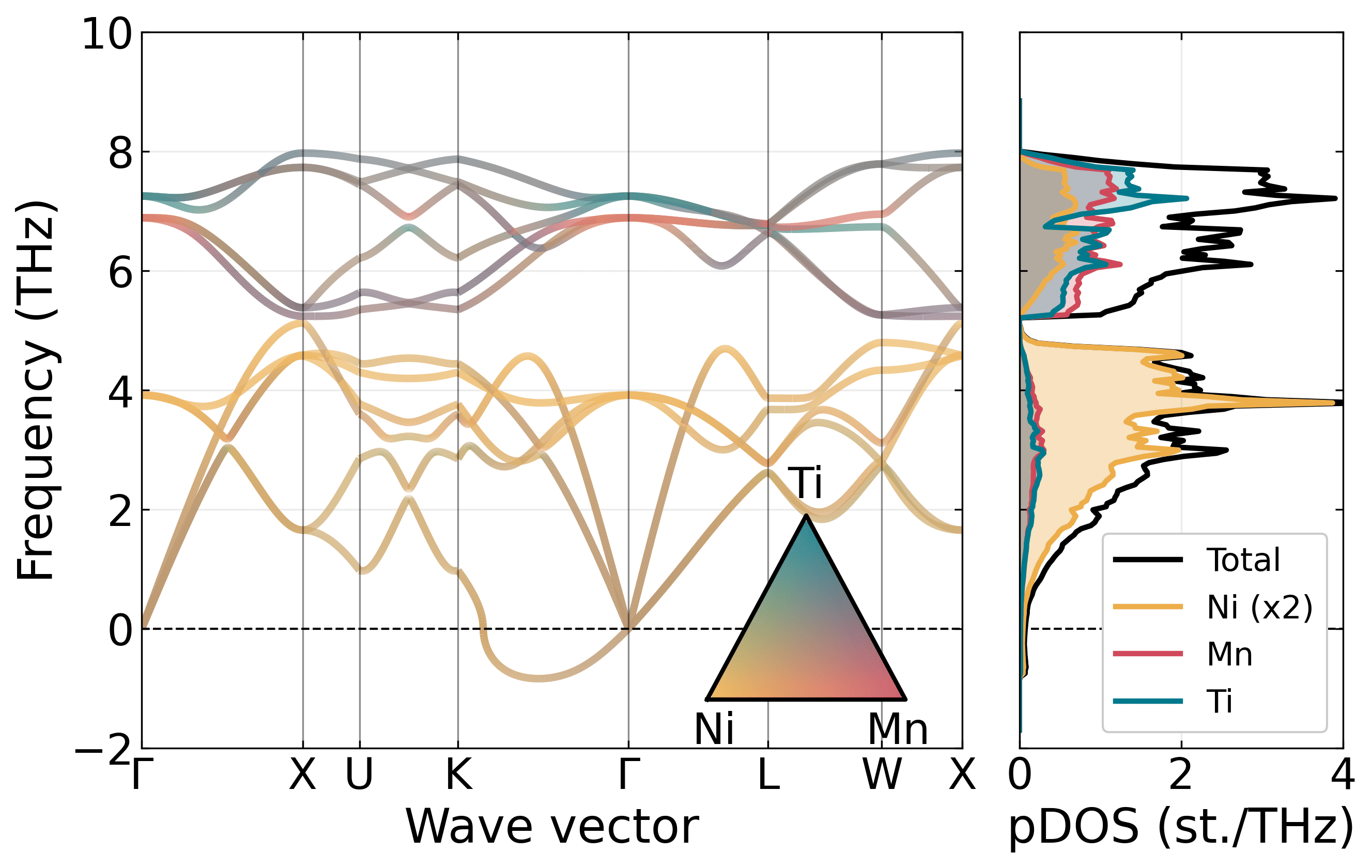}
    \caption{
        (Color online) PBE Phonon spectrum and pDOS of the cubic L$2_1$ phase of Ni$_2$MnTi, calculated for the 128-atom supercell at $\delta = 0.006$~\AA, revealing imaginary frequencies in the TA$_1$ branch along K--$\Gamma$. }
    \label{fig_phonons_PBE_SCAN_0.010}
\end{figure*}

\begin{figure*}[h!]
    \centering
\includegraphics[width=\textwidth]{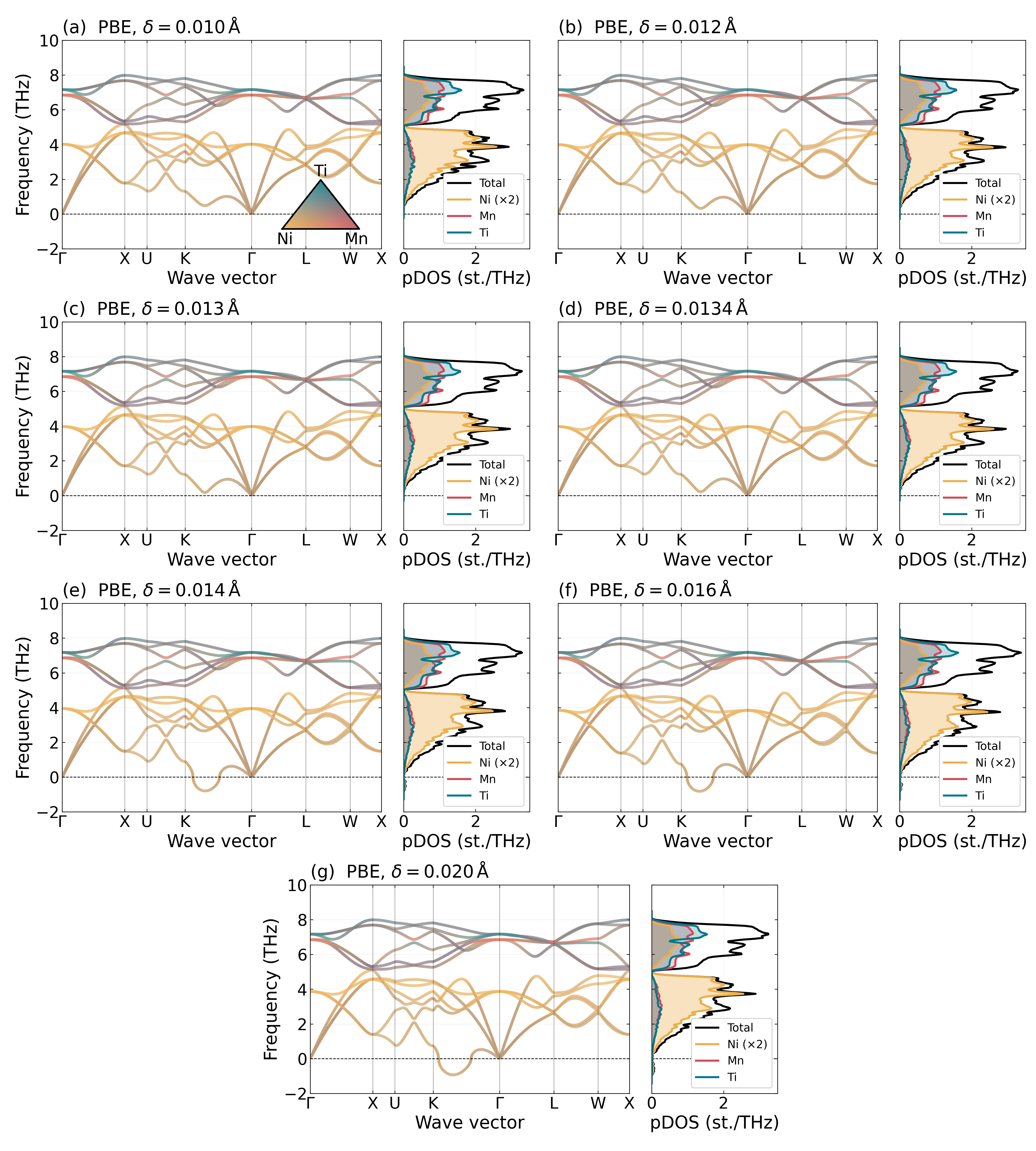}
    \caption{
        (Color online) PBE Phonon spectrum and pDOS of the cubic L$2_1$ phase of Ni$_2$MnTi, calculated for the 256-atom supercell at varied $\delta$: (a) $\delta = 0.010$~\AA; (b) $\delta = 0.012$~\AA; (c) $\delta = 0.013$~\AA; (d) $\delta = 0.0134$~\AA; (e) $\delta = 0.014$~\AA; (f) $\delta = 0.016$~\AA; (g) $\delta = 0.020$~\AA. }
    \label{fig_phonons_PBE_256_delta}
\end{figure*}

\begin{figure*}[h!]
    \centering
\includegraphics[width=0.49\textwidth]{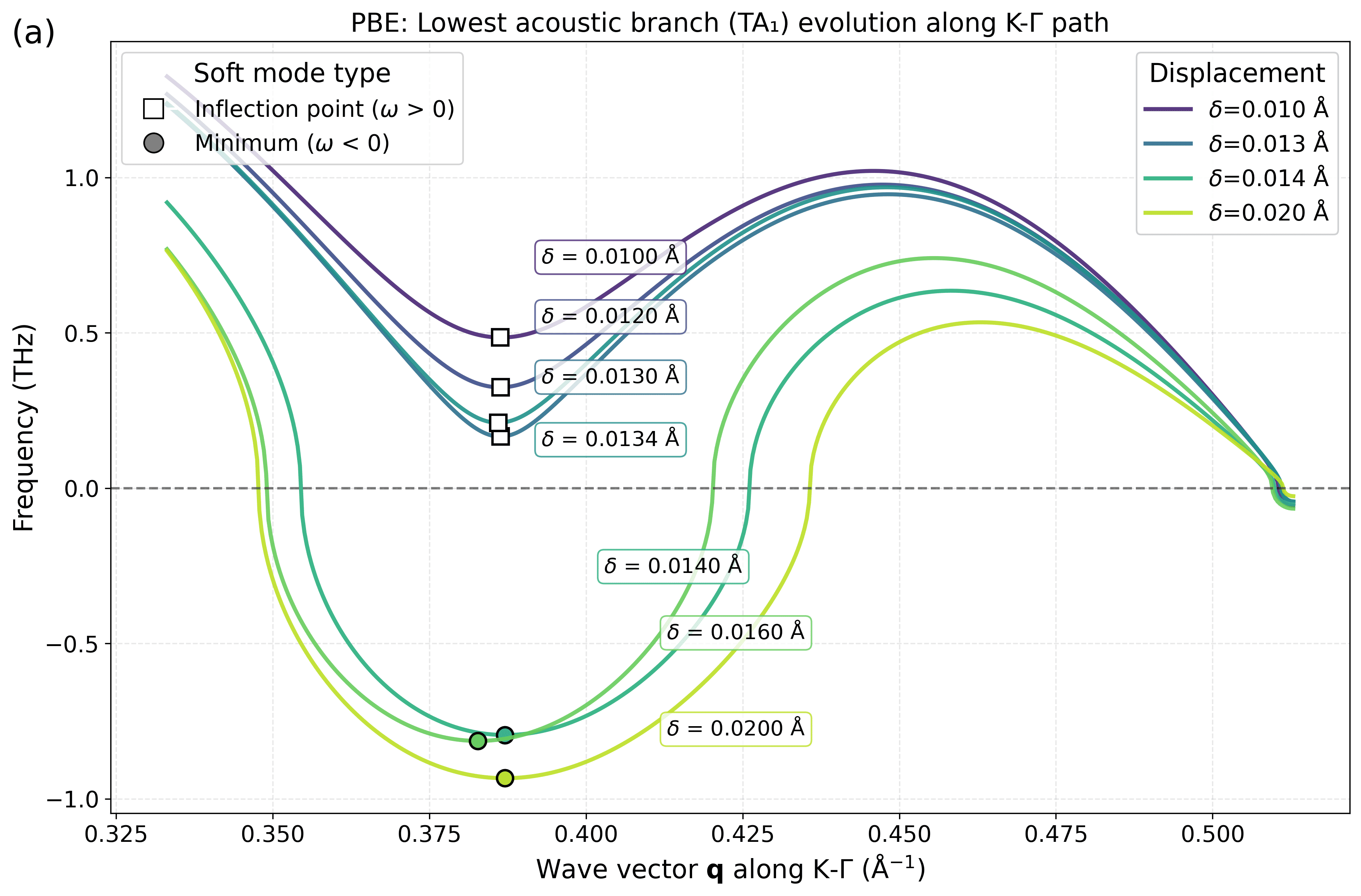}
    \centering
\includegraphics[width=0.49\textwidth]{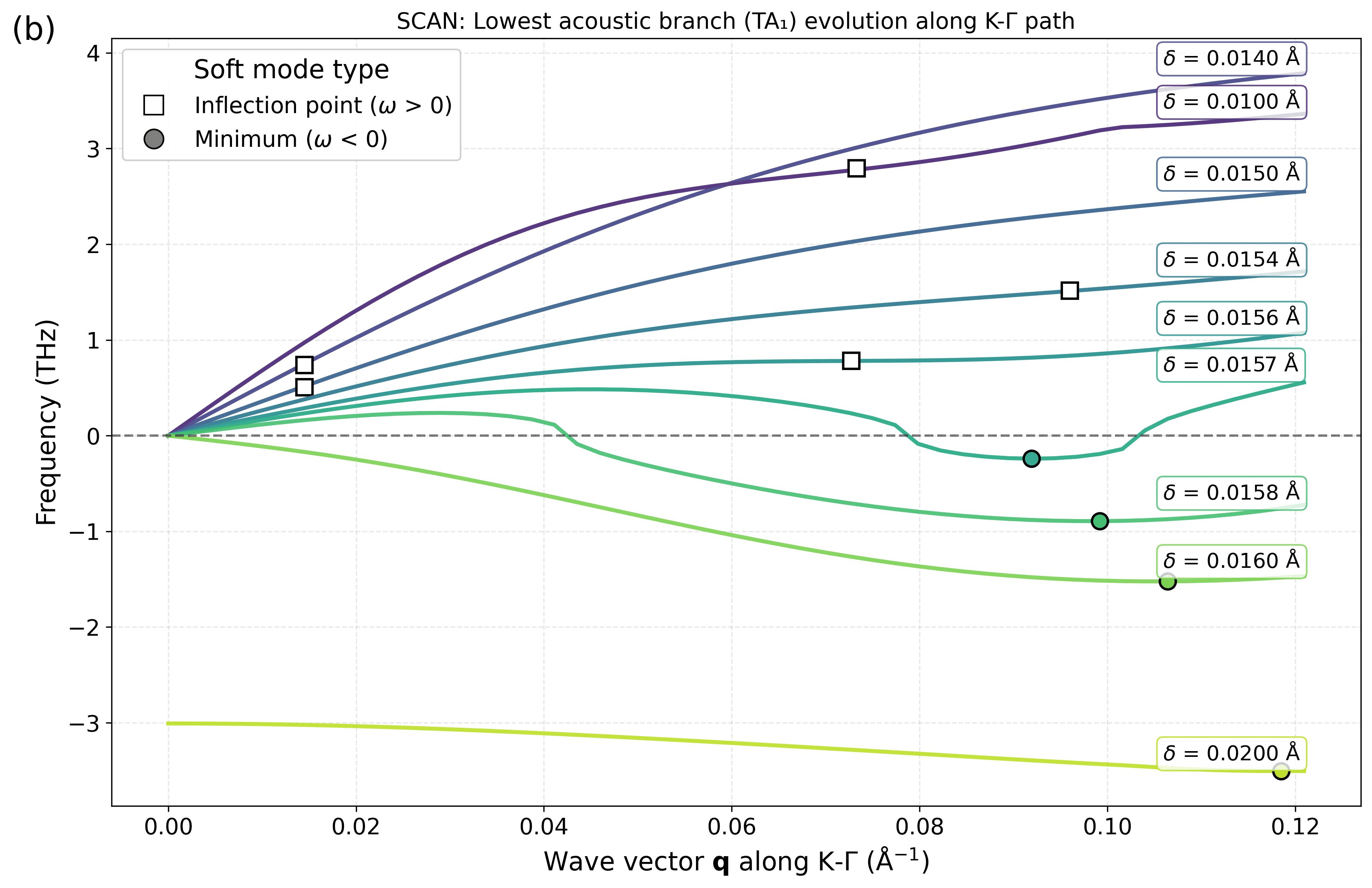}
    \caption{
        (Color online) 
         Evolution of the TA$_1$ phonon branch along the K--$\Gamma$ direction for (a) PBE and (b) SCAN functionals at selected atomic displacements $\delta$. 
        The branch gradually softens with increasing $\delta$, exhibiting an inflection point at $\delta = 0.0134$~\AA~ for PBE ($\delta = 0.0156$~\AA~ for SCAN)  
        and becoming imaginary at $\delta = 0.014$~\AA~for PBE ($\delta = 0.0157$~\AA~ for SCAN), as marked by negative frequencies. }
    \label{fig_phonons_PBE_SCAN_0.010}
\end{figure*}

\begin{figure*}[h!]
    \centering
\includegraphics[width=\textwidth]{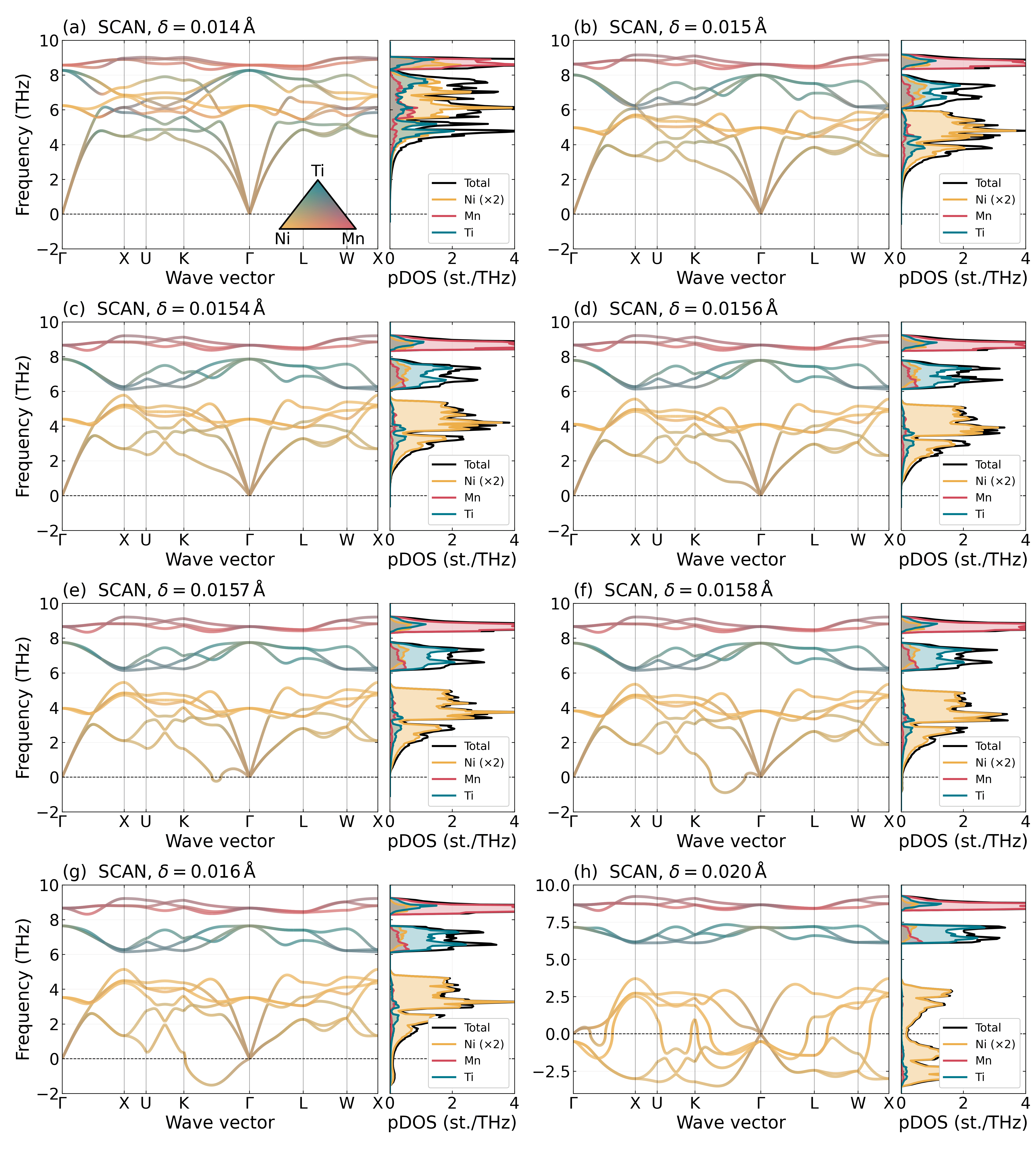}
    \caption{
        (Color online) SCAN Phonon spectrum and pDOS of the cubic L$2_1$ phase of Ni$_2$MnTi, calculated for the 128-atom supercell at varied $\delta$: (a) $\delta = 0.014$~\AA; (b) $\delta = 0.015$~\AA; (c) $\delta = 0.0154$~\AA; (d) $\delta = 0.0156$~\AA; (e) $\delta = 0.0157$~\AA; (f) $\delta = 0.0158$~\AA; (g) $\delta = 0.016$~\AA; (h) $\delta = 0.020$~\AA. }
    \label{fig_phonons_SCAN_128}
\end{figure*}

\begin{figure*}[h!]
    \centering
\includegraphics[width=0.52\textwidth]{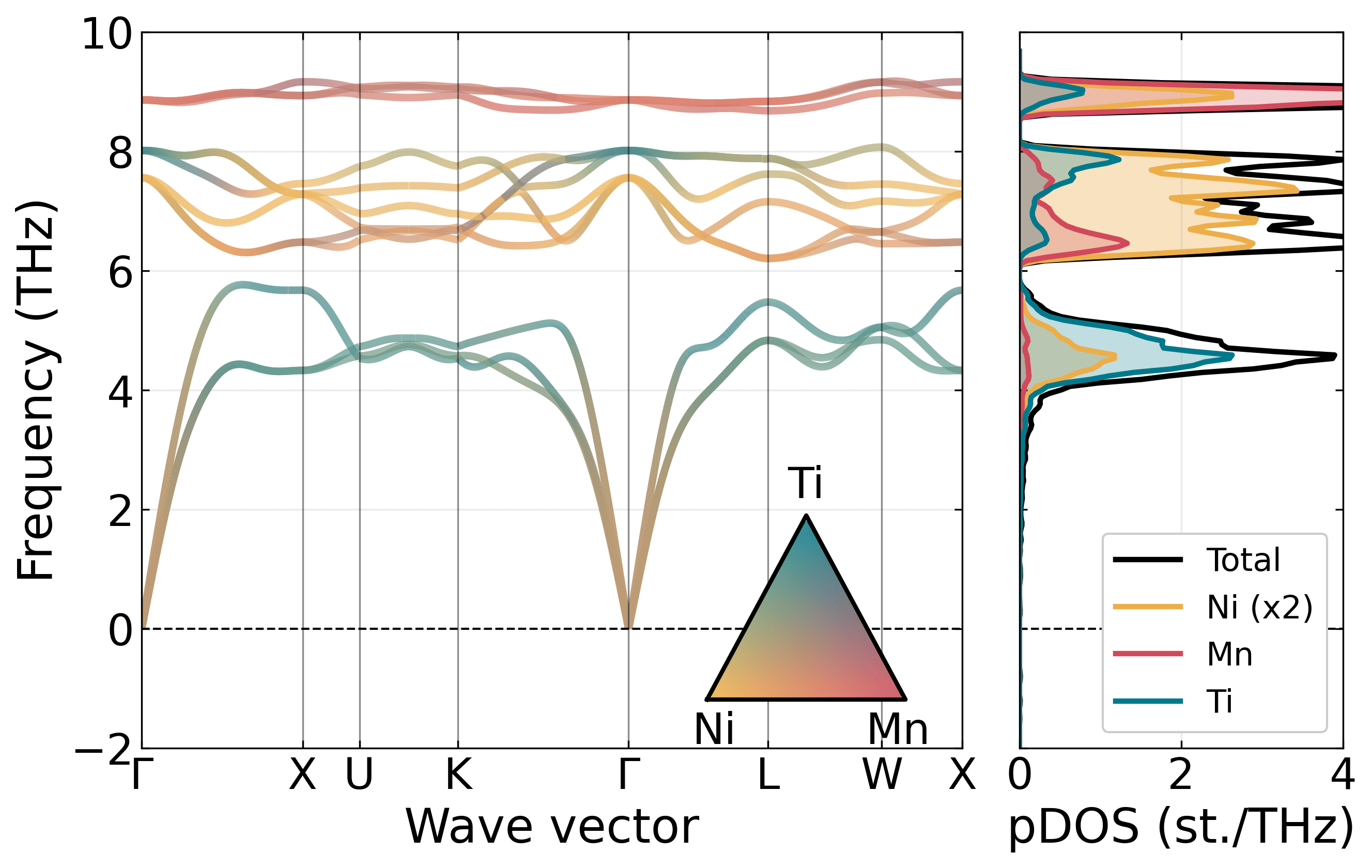}
    \caption{
        (Color online) SCAN Phonon spectrum and pDOS of the cubic L$2_1$ phase of Ni$_2$MnTi, calculated for the 256-atom supercell at $\delta = 0.010$~\AA, revealing the dynamical stability. }
    \label{fig_phonons_SCAN_0.010}
\end{figure*}

\begin{figure}[h!]
    \centering
\includegraphics[width=0.52\textwidth]{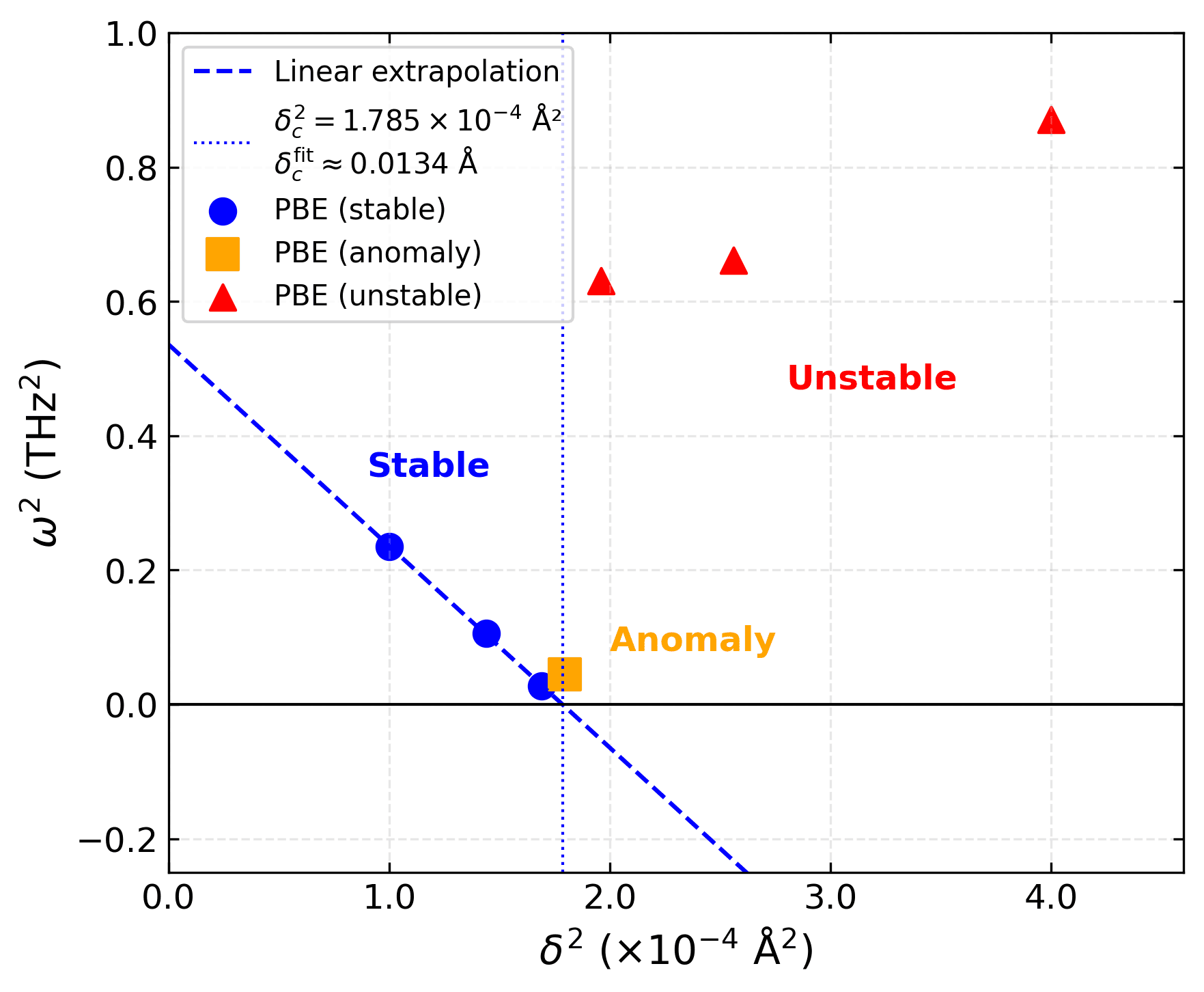}
    \caption{
        (Color online)  Squared frequency $\omega^2$ of the soft TA$_1$ mode as a function of squared displacement $\delta^2$ for PBE.
A linear fit to the data in the stable region ($\delta \leq 0.014$~\AA) extrapolates to $\omega^2 = 0$ at $\delta_c^{\mathrm{fit}} \approx 0.0134$~\AA (dashed blue line), indicating the harmonic softening threshold. 
The horizontal dashed line marks $\omega^2 = 0$. }
    \label{fig_omega_delta}
\end{figure}

\clearpage
\bibliography{literature}